\documentclass{article} 
\usepackage{iclr2027_conference,times}

\usepackage{amsmath,amsfonts,bm}

\def\eqref#1{equation~\ref{#1}}

\def\1{\bm{1}}

\DeclareMathAlphabet{\mathsfit}{\encodingdefault}{\sfdefault}{m}{sl}
\SetMathAlphabet{\mathsfit}{bold}{\encodingdefault}{\sfdefault}{bx}{n}

\usepackage{wrapfig}
\usepackage{xcolor}
\usepackage{microtype}
\usepackage{placeins}
\usepackage{needspace}
\usepackage{pifont}

\usepackage{graphicx}
\usepackage{booktabs}
\usepackage{multirow}
\usepackage{svg} 
\usepackage{array}
\usepackage{tabularx}
\usepackage{colortbl}
\usepackage{float}
\usepackage{capt-of}
\usepackage{tcolorbox}
\tcbuselibrary{breakable}
\usepackage{algorithm}
\usepackage{amsmath,amssymb,amsthm}

\floatstyle{ruled}
\restylefloat{algorithm}

\newtheorem{corollary}{Corollary}
\newtheorem{proposition}{Proposition}
\theoremstyle{remark}
\newtheorem{remark}{Remark}
\theoremstyle{plain}

\newcommand{\methodname}{\textsc{Remedy-RAG}}

\providecommand{\cmark}{\ding{51}}
\providecommand{\xmark}{\ding{55}}
 
\definecolor{caseRed}{HTML}{B64040}
\definecolor{caseRedBG}{HTML}{FFF4F3}
\definecolor{caseBlue}{HTML}{2F6FA3}
\definecolor{caseBlueBG}{HTML}{F1F6FB}
\definecolor{caseBlueHL}{HTML}{BFDDF5}
\definecolor{caseGreen}{HTML}{2F7D4A}
\definecolor{caseGreenBG}{HTML}{EAF5ED}
\definecolor{caseGreenHL}{HTML}{BFE7C8}
\definecolor{caseRedHL}{HTML}{F7C2BD}
\definecolor{caseAmber}{HTML}{A96818}
\definecolor{caseAmberBG}{HTML}{FFF5E4}
\definecolor{caseGray}{HTML}{5F6872}
\newtcolorbox{designimplication}{
  title=Design implication,
  colback=caseBlueBG,
  colframe=caseBlue,
  colbacktitle=caseBlue,
  coltitle=white,
  fonttitle=\bfseries,
  boxrule=0.6pt,
  arc=1.5mm,
  left=5pt,
  right=5pt,
  top=4pt,
  bottom=4pt,
  before skip=8pt,
  after skip=8pt
}
\newtcolorbox{experimenttakeaway}{
  colback=caseBlue!4,
  colframe=caseBlue!32,
  boxrule=0.4pt,
  arc=1mm,
  left=5pt,
  right=5pt,
  top=4pt,
  bottom=4pt,
  before skip=6pt,
  after skip=8pt,
  fontupper=\small
}
\newtcolorbox[auto counter]{experimentprompt}[1]{
  breakable,
  title={Prompt~\thetcbcounter: #1},
  colback=caseBlue!3,
  colframe=caseBlue!55,
  colbacktitle=caseBlue!12,
  coltitle=black,
  fonttitle=\bfseries\small,
  fontupper=\small\ttfamily,
  boxrule=0.5pt,
  arc=1mm,
  left=6pt,
  right=6pt,
  top=5pt,
  bottom=5pt,
  before skip=6pt,
  after skip=8pt
}
\newcommand{\casehighlight}[2]{  \begingroup\setlength{\fboxsep}{0.7pt}  \colorbox{#1}{\strut\bfseries\color{black}#2}  \endgroup}
\newcommand{\casegood}[1]{\casehighlight{caseGreenHL}{#1}}
\newcommand{\casebad}[1]{\casehighlight{caseRedHL}{#1}}
\newcommand{\caseroute}[1]{\casehighlight{caseBlueHL}{#1}}
\newcommand{\caseop}[1]{\text{\textsc{#1}}}

\newcolumntype{Y}{>{\raggedright\arraybackslash}X}
\newcommand{\appcontentssection}[2]{  \begingroup
  \setlength{\fboxsep}{3.5pt}  \noindent\colorbox{caseBlue!11}{    \parbox{\dimexpr\linewidth-2\fboxsep\relax}{      \bfseries\hyperref[#2]{#1}\hfill
      \hyperref[#2]{\textcolor{caseGray}{p.~\pageref*{#2}}}}}  \par\endgroup\vspace{1.5pt}}
\newcommand{\appcontentsline}[2]{  \noindent\begin{tabularx}{\linewidth}{@{}>{\raggedright\arraybackslash}X@{\hspace{4pt}}r@{}}
    \hyperref[#2]{\textcolor{caseGray}{\ref*{#2}}\enspace #1} &
    \hyperref[#2]{\textcolor{caseGray}{\pageref*{#2}}}
  \end{tabularx}\vspace{-1pt}}

\providecommand{\doi}[1]{doi: \href{https://doi.org/#1}{\nolinkurl{#1}}}

\usepackage{hyperref}
\usepackage{url}

\title{Not Every Workflow Helps: Discover, Verify, and Assemble Workflows for Agentic RAG}

\author{Hua Ye$^{1}$\thanks{Equal contribution.\quad\textsuperscript{$\dagger$}Corresponding author.}\quad
Yuqin Dai$^{2}$\footnotemark[1]\quad
Canran Xiao$^{3}$\quad
Jun Xiao$^{1}$\quad
Yongliang Shen$^{1}$\textsuperscript{$\dagger$} \\
\small $^{1}$Zhejiang University, $^{2}$Tsinghua University, $^{3}$Sun Yat-sen University \\
\small\texttt{522024150103@smail.nju.edu.cn}\quad
\texttt{daiyq25@mails.tsinghua.edu.cn} \\
\small\texttt{syl@zju.edu.cn} \\
}

\iclrfinalcopy 
\begin{document}

\maketitle
\lhead{Under review as a conference paper at ICLR 2027}
\raggedbottom

\begin{abstract}
Agentic retrieval-augmented generation (RAG) uses workflows to retrieve and process evidence.
However, training RAG policies is computationally expensive, while handcrafting workflows requires repeated case review and validation.
Reusing past workflows offers an alternative, but previously effective workflows may become counterproductive under new conditions.
We investigate failure modes in RAG workflow reuse and identify three phenomena: \emph{Workflow Reversal}, \emph{Success Mismatch}, and \emph{Noise Amplification Loop}.
These findings motivate verifying whether a workflow provides a benefit under the evidence conditions in which it is applied.
To avoid ineffective reuse, we propose REMEDY-RAG with three stages: Discover, Verify, and Assemble.
It extracts workflows from past executions, learns evidence-conditioned assignments from paired gains over no intervention, and independently verifies these assignments.
An external workflow map selects a verified workflow or no intervention based on the initial evidence state.
With the same verified workflow, evidence-conditioned admission raises macro F1 from 47.0 to 50.3 across three QA benchmarks.
Across five benchmarks, REMEDY-RAG with a frozen Qwen3-8B executor reaches 50.8 macro F1, surpassing the strongest baseline while using 80.1\% less offline adaptation compute.
The map complements policy training and improves the performance of Qwen3-32B and GPT-5.4 without target-side rediscovery, reverification, or tuning.
These results highlight the value of learning and verifying when past experience improves agentic RAG.
The code is publicly available at \url{https://github.com/ZJU-REAL/Remedy-RAG}.
\end{abstract}

\section{Introduction}
\label{sec:intro}

Agentic retrieval-augmented generation (RAG) extends traditional single-shot retrieval into multi-step workflows that search for, repair, and integrate evidence~\citep{ircot,search_r1,search_p1}. {Here, a workflow provides reusable guidance and an allowed action set, while the executor chooses the action order and stopping point.} These workflows are typically handcrafted~\citep{yan2024corrective,seakr} or encoded into executor parameters through reinforcement learning~\citep{search_r1,deeprag,search_p1,cw_grpo}. {Handcrafted workflows require repeated engineering as the corpus or executor changes; policy training is costly and requires an executor that can be fine-tuned.} Meanwhile, deployed agents continually accumulate successful and failed execution trajectories. Distilling these trajectories into reusable experience and skills offers a lighter-weight path to constructing interpretable and transferable workflows~\citep{expel,awm,skillgen,procmem}. Yet shifts in task distribution can make direct reuse of previously effective workflows counterproductive. This raises a deployment question beyond skill discovery and retrieval: when should a discovered workflow be used?

Prior works on agentic RAG have shown that a uniform retrieval
procedure cannot adapt well to different questions~\citep{adaptive_rag}.
Some methods select retrieval strategies according to question
complexity, whereas others adjust subsequent behavior using model
uncertainty or search feedback~\citep{seakr,coverage_illusion,ye2026seeing}.
Together, these studies point to a more general fact: whether a
workflow is useful depends on the evidence conditions that arise
after retrieval~\citep{yan2024corrective,dai2025evinote,joren2025sufficient}.
When key facts are missing, continued retrieval or multi-hop
completion can often expand evidence coverage; when the evidence
is already sufficient or dominated by noise, the same operations
may increase cost and introduce interference.
{We call this sign change in a fixed workflow's expected
utility gain over no intervention \textbf{Workflow Reversal}: the workflow
helps under one post-retrieval evidence condition but harms under another.}
Therefore, historical workflow reuse cannot rely solely on
aggregate performance, query similarity, or executor confidence.
It must also identify the specific deficiencies in the current
evidence after retrieval and select an appropriate intervention
accordingly.

Recent skill-reuse methods seek to provide task-appropriate procedural guidance~\citep{skillgen,sapo,anything2skill}.
In RAG, however, retrieved evidence affects both workflow selection
and the final outcome, raising two questions for reliable deployment. First, how can the system diagnose specific deficiencies in the
retrieved evidence and determine the appropriate repair?
Our analyses show that the tested executor-derived signals do not
reliably distinguish evidence conditions requiring opposing repairs.
When allowed to choose from the workflow library, the executor may
continue retrieving after an unresolved initial retrieval to fill
missing evidence.
In noise-dominated states, this can amplify noise and prolong the
deficiency while consuming the remaining budget, forming a
\textbf{Noise Amplification Loop}. Second, does a successful trajectory reflect a workflow's contribution
or merely an already favorable evidence state?
{Our paired audits reveal \textbf{Success Mismatch}: high trajectory success rates can coexist with small or negative incremental workflow gains.} These findings motivate a deployment principle: diagnose post-retrieval evidence states and verify a workflow's net utility under the corresponding evidence conditions.
\begin{figure}[!t]
\centering
\includegraphics[width=\linewidth]{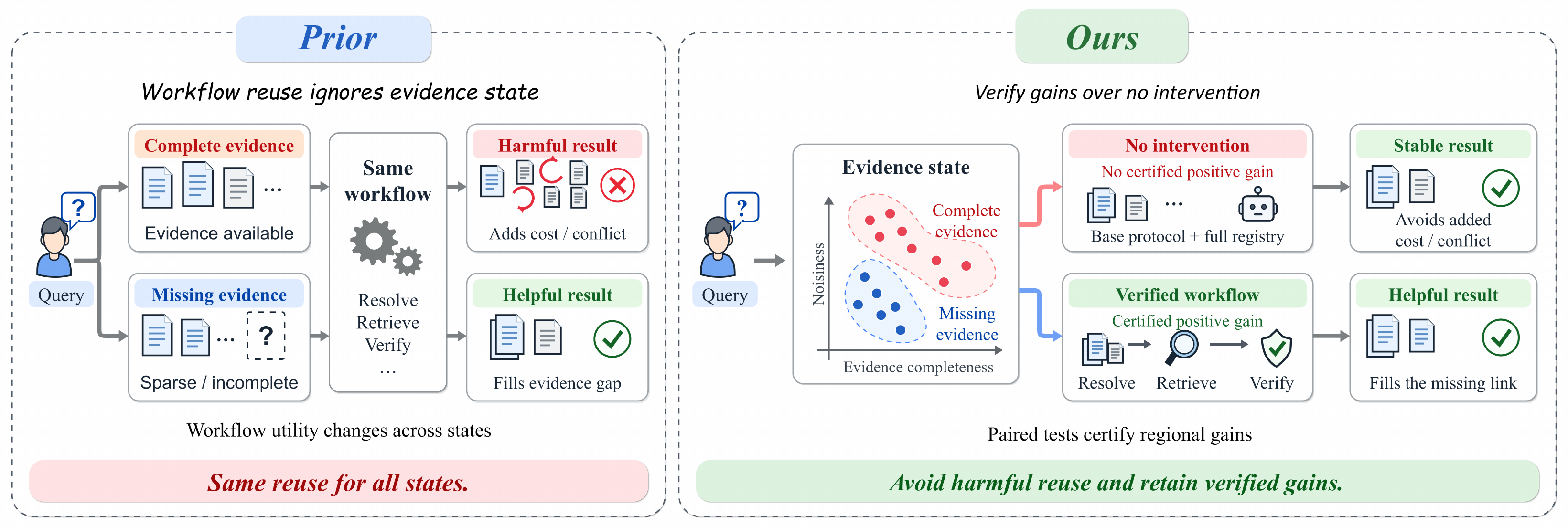}
\caption{\textbf{Overview of evidence-conditioned workflow reuse.}
A workflow may help or harm as evidence changes.
\textsc{\methodname{}} deploys it only when its regional gain over no
intervention is independently certified, while keeping the executor frozen.}
\label{fig:teaser}
\end{figure}

To this end, we introduce REMEDY-RAG, a three-stage framework that deploys workflows based
on verified incremental utility over no intervention. Discover extracts operational recommendations
from past trajectories, omitting question-specific entities, answers, and retrieved facts. It groups
them into executor-compatible candidate workflows. Verify estimates incremental workflow utility
through {paired runs that use the same question, initial evidence, executor, and budget in both arms}, against a {no-guidance full-registry control that uses default instructions and exposes all available actions}. It partitions the post-retrieval evidence-state space and independently certifies
each provisional region--workflow assignment, {which links one evidence-state region to one candidate workflow}. Assemble stores assignments with positive
simultaneous 95\% lower confidence bounds on regional expected gain, {providing approximate joint 95\% one-sided coverage across assignments}. Discovery and verification
occur offline; at test time, one probe and one lookup select a verified workflow or no intervention.

\Needspace{7\baselineskip}
\paragraph{Contributions.}
\begin{itemize}
    \item We characterize evidence-dependent workflow utility through
    \emph{Workflow Reversal}, \emph{Noise Amplification Loop}, and \emph{Success Mismatch}.
    These findings support a deployment principle: diagnose evidence states and verify workflow gains and conditions under which they hold.

    \item We introduce \textsc{REMEDY-RAG}, which discovers workflows from historical trajectories and learns evidence regions and workflow assignments from paired utility gains over no intervention. It then certifies the fixed assignments on independent data. The resulting map retains only assignments with positive simultaneous lower confidence bounds on regional mean gain and returns no intervention otherwise.

    \item We improve accuracy and efficiency over the compared RAG baselines under matched budgets. The 8B-constructed map also benefits larger executors and unseen domains.
\end{itemize}

\section{Related work}
\label{sec:related}

\par\vspace{2mm}\noindent
\textbf{Evidence-aware and learned control in agentic RAG.}
Beyond single-shot RAG~\citep{lewis2020rag}, adaptive systems condition
retrieval and evidence processing on query complexity, document quality,
or model uncertainty
~\citep{flare,selfrag,adaptive_rag,yan2024corrective,dragin,seakr,ye2026seeing}.
Post-retrieval routing considers needs revealed by retrieved
evidence, but uses a fixed empty-result rule~\citep{coverage_illusion}.
Agentic search interleaves reasoning and retrieval or learns multi-step policies through
outcome or process supervision during training
~\citep{ircot,corag,search_r1,reasonrag,rag_gym}.
These methods primarily control individual evidence operations or
optimize trajectory policies, leaving the incremental utility of
reusable workflow specifications less explicitly characterized.

\noindent\textbf{Self-evolving Agents.}
ExpeL distills trajectory insights, while AWM induces reusable workflows~\citep{expel,awm}.
SkillRL and ProcMEM develop evolving skill libraries~\citep{skillrl,procmem}.
SkillGen verifies net benefit through paired executions, while SAPO validates generated skills~\citep{skillgen,sapo}; Anything2Skill specifies invocation contracts~\citep{anything2skill}.
{REMEDY-RAG focuses on the evidence conditions under which a
learned workflow provides positive incremental value. This makes the
conditions for reuse part of what is learned from experience. We estimate
these gains through paired runs against the bare protocol and use independent
certification to deploy workflows only in regions with a positive lower
confidence bound on mean utility gain.}
\section{Why Workflows Need Evidence-Conditioned Deployment}
\label{sec:motivation}

In agentic RAG, the evidence state becomes observable only after retrieval.
We test whether executor signals distinguish deficiencies requiring opposite
repairs (\S\ref{sec:aliasing}), whether retrieval choices adapt and improve
evidence (\S\ref{sec:noise-amplification-loop}), and whether trajectory
success reflects incremental workflow gain (\S\ref{sec:credit}).
Sections~\ref{sec:aliasing}--\ref{sec:noise-amplification-loop} examine
how to diagnose the evidence state and why diagnosis is necessary for workflow deployment;
Section~\ref{sec:credit} explains why success rates alone cannot justify
workflow deployment within an evidence region.

\begin{figure}[!htbp]
\centering
\includegraphics[width=\linewidth]
{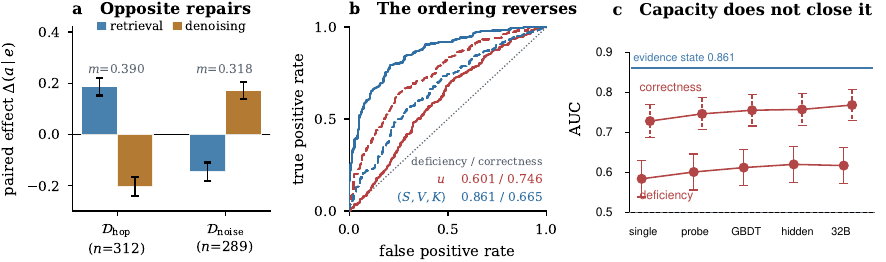}\par
\caption{\textbf{Deficiency collapse.}
$(\mathrm{SNR},\mathrm{Cov},\mathrm{Con})$:
retrieval relevance percentile, coverage, contradiction.
In (c), bars show Hanley--McNeil normal-approximation 95\% intervals
(AUC $\pm1.96\,\mathrm{SE}$).
In (a), $m$ is the absolute difference between the two repairs'
mean effects within each deficiency class.}
\label{fig:aliasing}
\end{figure}

\paragraph{Experimental setup.}
Each comparison branches the same post-retrieval context $x_0=(q,D_0)$
into paired arms with matched executor, retriever, evidence, budget, and
decoding seeds. We define operation- and workflow-level gains as
\[
\Delta(a\mid e)=\mathbb E[Y_a-Y_\varnothing\mid e],
\qquad
G(w\mid e)=
\mathbb E[U(\tau^{w})-U(\tau^{\varnothing})\mid e].
\]
$U(\tau)$ denotes trajectory utility (Sec.~\ref{sec:verify}).
A workflow $w$ supplies guidance and restricts available actions;
$\varnothing$ uses default instructions with all eight actions.
We analyze two annotated deficiencies: $\mathcal D_{\mathrm{hop}}$ lacks a
required relation; in $\mathcal D_{\mathrm{noise}}$, an answer-bearing passage
is outranked by same-pattern passages about another entity.
The vector $u$ comprises answer confidence, predictive entropy,
verbalized confidence, sufficiency self-report, and a hidden-state score.
The measured evidence state is
$e=(\mathrm{SNR},\mathrm{Cov},\mathrm{Con},\mathrm{Conf})$.
Labels serve analysis only, not pointwise workflow selection.

\subsection{\texorpdfstring{Workflow Reversal and Ambiguous Executor Signals}{Workflow Reversal and Ambiguous Executor Signals}}
\label{sec:aliasing}

{\textbf{Workflow Reversal.}
A fixed workflow's gain changes sign across evidence states:
$G(w\mid e_+)>0>G(w\mid e_-)$
(Appendix Figure~\ref{fig:strategy-signflip}a).
Analogously, the operation-level audit finds retrieval gains
of $+0.186$ on $\mathcal D_{\mathrm{hop}}$ and $-0.147$ on
$\mathcal D_{\mathrm{noise}}$; denoising reverses both signs
(Figure~\ref{fig:aliasing}a). Both repairs incur costs outside their
beneficial classes (Appendix~\ref{app:motivation-details}).}

{Deficiency AUC is $0.601$ for $u$ versus $0.861$ for
$(\mathrm{SNR},\mathrm{Cov},\mathrm{Con})$ (Figure~\ref{fig:aliasing}b);
correctness AUC with the same probe and folds instead favors $u$
($0.746$ versus $0.665$). Larger probes, hidden-state access, and Qwen3-32B
improve prediction but leave deficiency discrimination weak
(Figure~\ref{fig:aliasing}c). These rankings argue against uniformly weak
probing: predicting correctness need not identify repair needs, and
ambiguous signals can reduce deployment utility
(Appendices~\ref{app:internal-signals} and~\ref{app:aliasing-proof}).}

\subsection{Similar Retrieval Choices Despite Different Repair Needs}
\label{sec:noise-amplification-loop}

Given the discovered workflow library, the executor selects retrieval at
$67.2\%$ of decision steps, with no detectable difference between deficiency
subsets. Only retrieval adds evidence; other operations reweight, compress,
or verify it. Treating low confidence as a need for new evidence therefore
favors retrieval without distinguishing repair needs.

For this loop diagnostic, low-coverage means
$\mathrm{Cov}_0\leq t_0$ ($R_2$--$R_5$), while noise-dominated means
$\mathrm{Cov}_0>t_0$, $\mathrm{Con}_0>t_4$, and
$\mathrm{SNR}_0\leq t_6$ ($R_6$).
Recomputing states after each operation shows that retrieval improves
coverage in low-coverage states but lowers SNR and raises contradiction in
noise-dominated states (Appendix Figure~\ref{fig:loop}a).
Noise-dominated states have a first-opportunity same-region re-entry rate of $68.4\%$, versus
$31.2\%$ for low-coverage states.
In this \emph{Noise Amplification Loop}, retrieval amplifies noise while
execution repeatedly returns to the same deficient region.

\begin{proposition}[Expected exit cost under a retrieval budget]
\label{prop:noise-amplification}
Under a homogeneous two-state Markov model with fixed retrieval cost
$\chi>0$ and regional re-entry probability $p<1$,
the expected exit cost is $\chi/(1-p)$.
It exceeds the remaining budget $B>0$ if and only if $p>1-\chi/B$.
\end{proposition}

With three retrievals remaining after the initial probe, $p>2/3$ is narrowly
exceeded by the noise-dominated point estimate, but not the low-coverage estimate.
The finite-budget model predicts $1.47$ re-entries before exit or budget
exhaustion, below the observed mean of $1.9$.
Without diagnosing the repair need, repeated retrieval may worsen the evidence
and trap execution in a loop that exhausts the budget without resolving the
deficiency. This motivates diagnosis before further evidence operations.

\subsection{Trajectory Success and Workflow Credit}
\label{sec:credit}

Procedural-memory systems retain guidance using episode outcomes or
rewards~\citep{expel,awm,skillrl}, but success alone does not establish
workflow contribution.
Across discovered workflow--region pairs, \textit{Success Mismatch} appears
as a weak Spearman correlation between success and paired gain:
$0.02$ (95\% interval $[-0.34,0.59]$; Appendix Figure~\ref{fig:loop}c).
Success correlates more strongly with regional base success
(Spearman correlation $0.67$; Appendix Figure~\ref{fig:loop}d).
Ranking by outcome can therefore favor workflows in easier regions despite
small or negative incremental gains. A hand-designed library shows the same
dissociation (Appendix~\ref{app:credit-details}).
These results suggest that success poorly reflects
incremental workflow utility in the audited settings.

\begin{designimplication}
Average gain can obscure evidence-dependent variation, and trajectory success
does not establish workflow contribution. Reliable reuse requires verifying
incremental gain under the evidence conditions in which a workflow is applied.
\end{designimplication}

\newcommand{\DVARAGAlgorithm}{%
\begin{wrapfigure}[19]{r}{0.60\textwidth}
\vspace{-\baselineskip}
\refstepcounter{algorithm}
\label{alg:dvarag}
\begingroup

\fontsize{8}{8.4}\selectfont
\setlength{\tabcolsep}{2pt}
\renewcommand{\arraystretch}{0.90}

\begin{minipage}[t]{\linewidth}
\hrule height 0.5pt
\vspace{1pt}
\noindent\textbf{Algorithm \thealgorithm}\ \textsc{\methodname{}}\par
\vspace{0.5pt}
\hrule height 0.4pt
\vspace{3pt}

{\noindent
\textbf{Require:} past traces
$\mathcal D_{\mathrm{hist}}$; disjoint tree-growing and certification
question sets $\mathcal Q_{\mathrm{grow}}$ and $\mathcal Q_{\mathrm{cert}}$;
frozen executor $\pi_\theta$; continuations per arm $N_{\mathrm{roll}}$.\par
}
\vspace{3pt}

\noindent
\begin{tabularx}{\linewidth}{@{}r>{\raggedright\arraybackslash}X@{}}

1: & \cellcolor{caseBlueBG}
$\mathcal W\gets\textsc{Discover}(\mathcal D_{\mathrm{hist}})$
\tabularnewline

2: & \cellcolor{caseRedBG}
\textbf{for each} $q_i\in\mathcal Q_{\mathrm{grow}}$ \textbf{do}
\tabularnewline

3: & \cellcolor{caseRedBG}
\hspace{0.7em}$D_{0,i}\gets\textsc{Retrieve}(q_i)$;
$e_i\gets\operatorname{State}(q_i,D_{0,i})$
\tabularnewline

4: & \cellcolor{caseRedBG}
\hspace{0.7em}$w_i\sim\operatorname{Uniform}(\mathcal W)$
\tabularnewline

5: & \cellcolor{caseRedBG}
\hspace{0.7em}$\widehat G(w_i\mid e_i)\gets
\textsc{PairedGain}(q_i,D_{0,i},w_i,N_{\mathrm{roll}})$
\tabularnewline

6: & \cellcolor{caseRedBG}
\textbf{end for};
$T\gets\textsc{FitPolicyTree}
(\{(e_i,w_i,\widehat G(w_i\mid e_i))\}_i)$
\tabularnewline

7: & \cellcolor{caseRedBG}
\textbf{for each} $\ell\in\operatorname{Leaves}(T)$ \textbf{do}
\tabularnewline

8: & \cellcolor{caseRedBG}
\hspace{0.7em}$w_\ell\gets
\arg\max_{w\in\mathcal W\cup\{\varnothing\}}\overline G_\ell(w)$
\tabularnewline

9: & \cellcolor{caseRedBG}
\textbf{end for};
$\{\mathrm{LCB}_\ell\}_\ell\gets
\textsc{Certify}(T,\{w_\ell\}_\ell,\mathcal Q_{\mathrm{cert}})$
\tabularnewline

10: & \cellcolor{caseRedBG}
\textbf{for each} $\ell\in\operatorname{Leaves}(T)$ \textbf{do}
\tabularnewline

11: & \cellcolor{caseRedBG}
\hspace{0.7em}\textbf{if} $\mathrm{LCB}_\ell\leq0$
\textbf{then} $w_\ell\gets\varnothing$
\tabularnewline

12: & \cellcolor{caseRedBG}
\textbf{end for}
\tabularnewline

13: & \cellcolor{caseGreenBG}
$M\gets\textsc{Assemble}(T,\{w_\ell\}_\ell)$;
\textbf{return} $M$
\tabularnewline

\end{tabularx}\par
\vspace{1pt}

{\noindent
$i$ indexes questions; $D_{0,i}$ is initial evidence;
$e_i$ its state; $w_i$ the sampled workflow.
\textsc{PairedGain} computes mean paired utility difference.
$T$: policy tree; $\ell$: leaf.
$\overline G_\ell(w)$ estimates growing-fold gain, with
$\overline G_\ell(\varnothing)=0$ and ties favoring $\varnothing$.
\textsc{Certify} jointly checks frozen choices
(Sec.~\ref{sec:verify}); $\mathrm{LCB}_\ell$ is the simultaneous lower bound,
set to $0$ for skipped or insufficiently supported leaves.
\textsc{Assemble} stores retained leaf choices in $M$.\par
}

\vspace{0.5pt}
\hrule height 0.5pt
\end{minipage}
\endgroup
\end{wrapfigure}}

\section{Method}
\label{sec:method}

To turn past RAG executions into useful guidance for new questions,
\textsc{\methodname{}} learns when a workflow improves on running without
intervention. The initial retrieval may return missing, conflicting, or
already sufficient evidence. These conditions call for different responses,
so a workflow is admitted only after its benefit has been tested under the
corresponding evidence conditions.

\subsection{Setup and Overview}
\label{sec:formulation}
\label{sec:method-overview}

Given a question $q$, the executor $\pi_\theta$ first retrieves
passages $D_0$. The fixed function $\operatorname{State}$ represents
the question and retrieved passages as a four-dimensional evidence state:
\begin{equation}
e_0 = \operatorname{State}(q,D_0)
= \bigl(\mathrm{SNR}_0,\mathrm{Cov}_0,\mathrm{Con}_0,\mathrm{Conf}_0\bigr).
\label{eq:method-state}
\end{equation}
SNR measures retrieval relevance; Cov and Con estimate evidence coverage
and contradiction; Conf measures closed-book
confidence. Scores lie in $[0,1]$ without reference answers.

\Needspace{21\baselineskip}
\DVARAGAlgorithm
Let $\mathcal W$ denote the candidate workflow set.
Each workflow $w$ provides guidance and specifies permitted operations
(e.g., retrieval, rewriting, or verification), while leaving their
order to the executor.
$\varnothing$ runs the bare protocol: default instructions, eight operations,
no workflow guidance or masking.

\textsc{\methodname{}} constructs a workflow map $M$ stored outside
the executor parameters, selecting a workflow from $\mathcal W$
or returning $\varnothing$ based on $e_0$.
Discover (Sec.~\ref{sec:discover}) extracts candidate workflows
from past executions to build $\mathcal W$.
Verify (Sec.~\ref{sec:verify}) identifies regional gains under
the corresponding evidence conditions through paired runs
and independently certifies region--workflow assignments.
Assemble (Sec.~\ref{sec:online}) stores assignments with certified
positive gains in $M$ for deployment without executor retraining.
Optional post-training optimizes the executor under the fixed map.

\begin{figure}[!t]
\centering
\includegraphics[width=\linewidth]{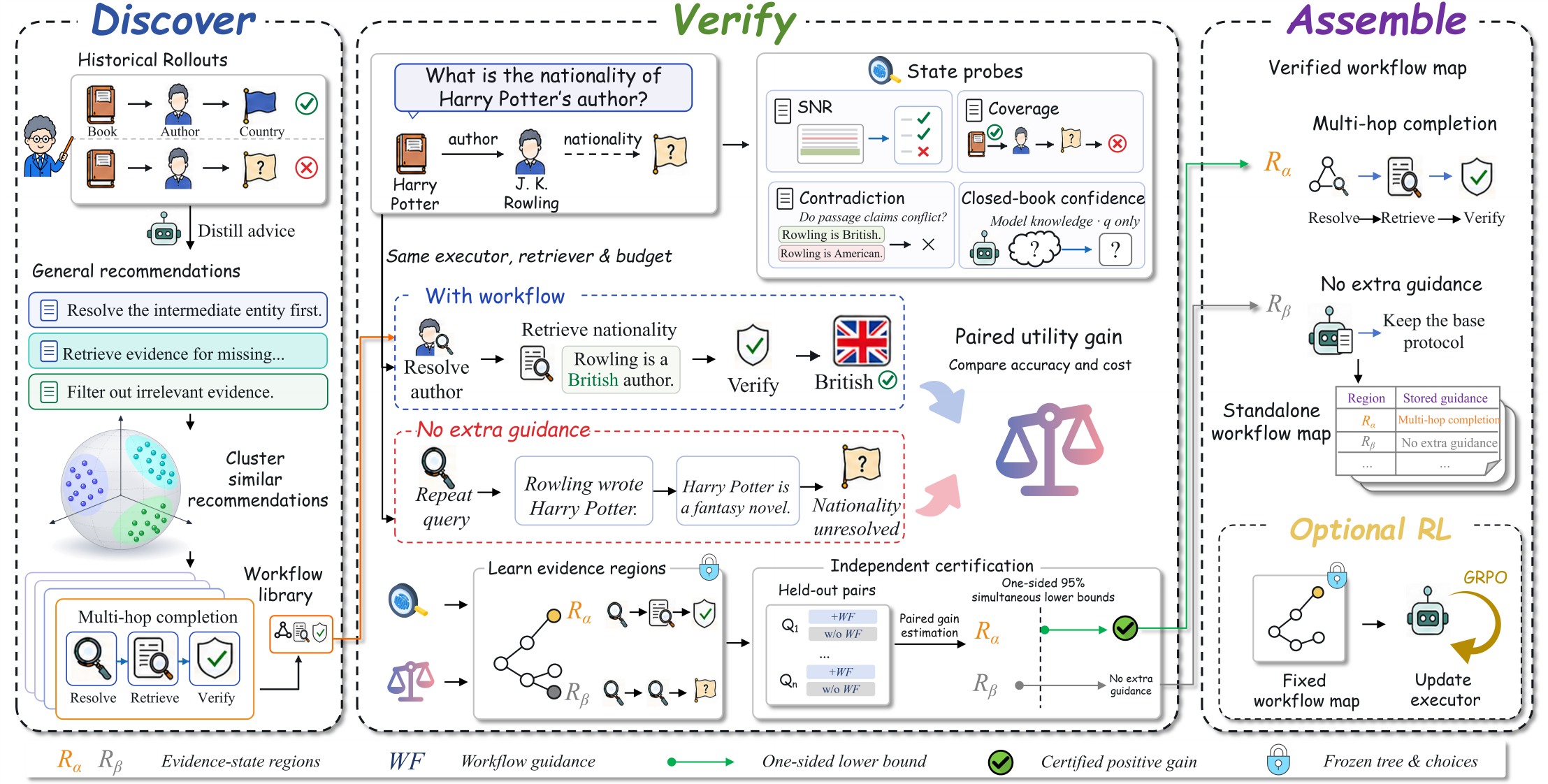}\par
\caption{{Overview of \textsc{\methodname{}}. Discover reads historical
RAG executions and extracts, clusters, and formats general recommendations
as candidate workflows. Verify compares each candidate with no intervention
for the same question and initial evidence, retaining only assignments with
reliably positive gain. Assemble stores assignments in the workflow map.
For a new question, a single initial retrieval produces the evidence state
used to look up a workflow or no intervention.}}
\label{fig:overview}
\end{figure}

\WFclear
\subsection{Discover}
\label{sec:discover}
Discover uses the same frozen Qwen3-8B checkpoint as the executor.
It reads successful and failed bare-protocol traces, reference answers,
and evaluation feedback, then writes reusable operational recommendations.
Question-specific entities, answers, and retrieved facts are removed from
this advice before workflow construction.\par

We embed the recommendations with a frozen encoder and cluster similar
recommendations. For each cluster, it writes guidance,
selects the permitted operations, and explains how they should be used.
A deterministic formatter attaches the selected operations' definitions and
interfaces. The resulting workflow set $\mathcal W$ is passed to Verify.
The proposed use conditions are part of the advice; they do not yet determine
deployment. Appendix~\ref{app:prompts} provides the prompts and format.\par

\WFclear

\subsection{Verify}
\label{sec:verify}

Verify pairs each candidate with $\varnothing$ using the same frozen Qwen3-8B
executor, question, initial passages, retriever, operations, decoding, and budget.
The workflow arm uses its guidance and selected operations; the control
uses the bare instructions and full registry.

\textbf{Measuring workflow gain.}
We define trace utility as
$U(\tau)=\mathrm{Acc}(\tau)-\lambda C(\tau)$,
where $\mathrm{Acc}(\tau),C(\tau)\in[0,1]$ denote token-level F1 and
normalized generation and retrieval cost, and $\lambda$ weights cost.
The expected workflow gain at evidence state $e$ is
\begin{equation}
    G(w \mid e)
    =
    \mathbb{E}\!\left[
        U(\tau^{w})-U(\tau^{\varnothing})
        \mid e
    \right].
\end{equation}
Here, $\tau^{w}$ and $\tau^{\varnothing}$ denote matched workflow and
control runs; the expectation is over questions and stochastic
continuations conditional on $e$.

\textbf{Estimating gain from paired runs.}
For each tree-growing question $i$, we sample $w_i$ uniformly from
$\mathcal{W}$ and run $N_{\mathrm{roll}}$ paired continuations from
the same initial passages.
The mean paired utility difference estimates
$\widehat{G}(w_i \mid e_i)$ for tree construction;
certification uses a disjoint question set.

\textbf{Grouping states with similar gains.}
A shallow policy tree $\mathcal{T}$ partitions questions by evidence
scores to maximize sample-weighted positive regional gain~\citep{zhou2023policytree}:
\begin{equation}
    \sum_{\ell \in \operatorname{Leaves}(\mathcal{T})}
    N_{\ell}
    \max\left\{
        0,\,
        \max_{w \in \mathcal{W}} \bar{G}_{\ell}(w)
    \right\}.
\end{equation}
Each leaf $\ell$ has $N_{\ell}$ growing questions and estimated
workflow gain $\bar{G}_{\ell}(w)$.
We enforce a maximum depth and minimum leaf size.
Each leaf provisionally selects its highest-gain workflow $w_{\ell}$
if the mean is positive, or $\varnothing$ otherwise.

\textbf{Checking choices on unused questions.}
We freeze the tree and provisional choices, then compare each selected
workflow with $\varnothing$ on certification questions routed to its leaf.
{
Within each leaf, we average paired continuation differences within questions
before computing the certification mean $\widehat G_\ell^{\mathrm{cert}}$
and question-level standard error $s_\ell$. We use
\begin{equation}
\label{eq:certification-lcb}
\mathrm{LCB}_\ell=\widehat G_\ell^{\mathrm{cert}}-2.49\,s_\ell
\end{equation}
for eight frozen assignments. The one-sided \v{S}id\'ak critical value gives
approximate simultaneous 95\% coverage under independent, normally
approximated leaf estimates. Leaves with fewer than 120 paired questions
return $\varnothing$; certification never reselects workflows.}
Appendices~\ref{app:exp-details} and~\ref{app:verify-protocol} specify
the rollout, cost, tree, and calibration settings.

\subsection{Assemble}
\label{sec:online}

Assemble stores verified assignments in map $M$, returning the assigned
workflow for leaves with sufficient certification support and
$\mathrm{LCB}_\ell>0$, and $\varnothing$ otherwise.
At deployment, the system retrieves once, computes $e_0$, and keeps
$M(e_0)$ fixed until execution ends. Offline certification applies to this
policy under the audited executor and task distribution. Cross-executor
experiments evaluate reuse of the frozen map; source bounds do not certify
target-executor gains.

Optionally, we train $\pi_\theta$ with group relative policy optimization
(GRPO) under the fixed map $M$.
All rollouts for a question share its initial evidence and assigned
workflow. GRPO normalizes $U(\tau)$ using the group mean and standard
deviation; paired gains used to construct $M$ are not training rewards.

{
\paragraph{Running example.}
The following example illustrates this three-stage pipeline.
Consider the question, ``Who is the father of the director of \emph{Red 2 (Film)}?''
The initial retrieval identifies Dean Parisot as the director but misses the father relation,
leaving the evidence incomplete.
Discover extracts an entity-conditioned missing-hop workflow from historical traces.
Verify compares this workflow with the bare protocol on matched questions, and independent
certification retains the region--workflow assignment when its lower confidence bound is positive.
At deployment, the initial evidence selects this certified workflow, which rewrites the query to
``Who is Dean Parisot's father?'' and retrieves support for Aldo Parisot.
This question illustrates the pipeline. Certification uses disjoint questions.
}

\newcommand{\MainResultsTable}{%
\begin{table}[!t]
\centering
\setlength{\belowcaptionskip}{6pt}

\caption{\textbf{Results.}
Appendix~\ref{app:numerical-ledger} lists the correct-answer counts.
The first five benchmarks share the Wikipedia retrieval setting; Macro Avg. is
their unweighted mean. OTT-QA and MedHop change the evidence interface and the
domain. RL marks policy optimization;
\textsc{\methodname{}} is frozen and \textsc{\methodname{}}+RL is optimized. Best and
second-best results per column are bold and underlined, respectively.
Scores use the first evaluation run; our rows use the first independently
constructed workflow map. Significance and stability analyses appear in
{Appendices~\ref{app:statistical-analysis} and~\ref{app:ported-baselines}}.
Macro averages are calculated before rounding dataset scores.}
\label{tab:main-results}

\begingroup
\footnotesize
\setlength{\tabcolsep}{1.45pt}
\renewcommand{\arraystretch}{1.08}
\newcommand{\tabyes}{\textcolor{caseGreen}{\cmark}}
\newcommand{\tabno}{\textcolor{caseRed}{\xmark}}

\resizebox{\textwidth}{!}{%
\begin{tabular}{
  l
  @{\hspace{2.5pt}\vrule width 0.35pt\hspace{3pt}}
  >{\centering\arraybackslash}m{0.38cm}
  @{\hspace{3pt}\vrule width 0.35pt\hspace{2.5pt}}
  *{10}{c}
  !{\hspace{2pt}\vrule width 0.3pt\hspace{2pt}}
  *{2}{c}
  !{\hspace{3pt}\vrule width 0.4pt\hspace{3pt}}
  *{4}{c}
}
\toprule

\textbf{Methods}
  & \textbf{RL}
  & \multicolumn{2}{c}{\textbf{NQ}}
  & \multicolumn{2}{c}{\textbf{HotpotQA}}
  & \multicolumn{2}{c}{\textbf{2Wiki}}
  & \multicolumn{2}{c}{\textbf{TriviaQA}}
  & \multicolumn{2}{c}{\textbf{MuSiQue}}
  & \multicolumn{2}{c}{\textbf{Macro Avg.}}
  & \multicolumn{2}{c}{\textbf{OTT-QA}}
  & \multicolumn{2}{c}{\textbf{MedHop}} \\[1pt]

\cmidrule(lr){3-4}
\cmidrule(lr){5-6}
\cmidrule(lr){7-8}
\cmidrule(lr){9-10}
\cmidrule(lr){11-12}
\cmidrule(lr){13-14}
\cmidrule(lr){15-16}
\cmidrule(lr){17-18}

  &
  & F1 & EM
  & F1 & EM
  & F1 & EM
  & F1 & EM
  & F1 & EM
  & F1 & EM
  & F1 & EM
  & F1 & EM \\[1.5pt]

\midrule

\rowcolor{black!4}
\multicolumn{18}{c}{\textit{Fixed Pipelines}} \\[0.8pt]

Direct Inference
  & \tabno
  & 0.218 & 0.152
  & 0.161 & 0.091
  & 0.148 & 0.079
  & 0.413 & 0.356
  & 0.061 & 0.026
  & 0.200 & 0.141
  & 0.164 & 0.130
  & 0.147 & 0.117 \\

Standard RAG
  & \tabno
  & 0.322 & 0.272
  & 0.196 & 0.150
  & 0.218 & 0.166
  & 0.524 & 0.481
  & 0.112 & 0.067
  & 0.274 & 0.227
  & 0.255 & 0.222
  & 0.224 & 0.196 \\

{Bare protocol}
  & {\xmark}
  & {0.450} & {0.412}
  & {0.439} & {0.393}
  & {0.455} & {0.409}
  & {0.526} & {0.497}
  & {0.123} & {0.102}
  & {0.399} & {0.363}
  & {0.268} & {0.232}
  & {0.233} & {0.205} \\

\midrule

\rowcolor{black!4}
\multicolumn{18}{c}{\textit{Prompt-Based Agentic RAG}} \\[0.8pt]

IRCoT
  & \tabno
  & 0.440 & 0.402
  & 0.421 & 0.388
  & 0.429 & 0.403
  & 0.550 & 0.526
  & 0.105 & 0.076
  & 0.389 & 0.359
  & 0.281 & 0.246
  & 0.242 & 0.211 \\

Adaptive-RAG
  & \tabno
  & 0.425 & 0.390
  & 0.413 & 0.364
  & 0.423 & 0.372
  & 0.549 & 0.516
  & 0.100 & 0.069
  & 0.382 & 0.342
  & 0.286 & 0.252
  & 0.238 & 0.208 \\

CRAG
  & \tabno
  & 0.447 & 0.420
  & 0.427 & 0.398
  & 0.434 & 0.412
  & 0.559 & 0.537
  & 0.109 & 0.090
  & 0.395 & 0.371
  & 0.298 & 0.262
  & 0.259 & 0.225 \\

SeaKR
  & \tabno
  & 0.452 & 0.416
  & 0.431 & 0.389
  & 0.440 & 0.400
  & 0.574 & 0.523
  & 0.114 & 0.083
  & 0.402 & 0.362
  & 0.311 & 0.274
  & 0.270 & 0.237 \\

\midrule

\rowcolor{black!4}
\multicolumn{18}{c}{\textit{Trained Agentic RAG}} \\[0.8pt]

Search-R1
  & \tabyes
  & 0.458 & 0.436
  & 0.441 & 0.415
  & 0.448 & 0.425
  & 0.627 & 0.606
  & 0.190 & 0.169
  & 0.433 & 0.410
  & 0.342 & 0.306
  & 0.293 & 0.263 \\

DeepRAG-RL$_{\mathrm{on}}$
  & \tabyes
  & \makebox[2.75em][c]{0.473} & \makebox[2.75em][c]{0.434}
  & \makebox[2.75em][c]{0.464} & \makebox[2.75em][c]{0.434}
  & \makebox[2.75em][c]{0.509} & \makebox[2.75em][c]{0.485}
  & \makebox[2.75em][c]{0.649} & \makebox[2.75em][c]{\underline{0.628}}
  & \makebox[2.75em][c]{0.212} & \makebox[2.75em][c]{0.186}
  & 0.461 & 0.433
  & 0.358 & 0.320
  & 0.307 & 0.275 \\

HiPRAG
  & \tabyes
  & 0.501 & 0.464
  & 0.502 & 0.454
  & 0.528 & 0.479
  & \underline{0.672} & 0.623
  & 0.268 & 0.218
  & 0.494 & 0.448
  & 0.372 & 0.334
  & 0.318 & 0.284 \\

CW-GRPO
  & \tabyes
  & 0.505 & 0.460
  & 0.509 & 0.459
  & 0.531 & 0.482
  & 0.665 & 0.622
  & 0.275 & 0.222
  & 0.497 & 0.449
  & 0.380 & 0.338
  & 0.325 & 0.287 \\

\midrule

\rowcolor{black!4}
\multicolumn{18}{c}{\textit{Ours}} \\[0.8pt]

\rowcolor{caseBlue!6}
\textbf{\textsc{\methodname{}}}
  & \tabno
  & \underline{0.518} & \underline{0.482}
  & \underline{0.531} & \underline{0.487}
  & \underline{0.536} & \underline{0.490}
  & 0.652 & 0.607
  & \underline{0.304} & \underline{0.250}
  & \underline{0.508} & \underline{0.463}
  & \underline{0.416} & \underline{0.376}
  & \underline{0.351} & \underline{0.313} \\

\rowcolor{caseBlue!6}
\textbf{\textsc{\methodname{}}+RL}
  & \tabyes
  & \textbf{0.536} & \textbf{0.499}
  & \textbf{0.568} & \textbf{0.522}
  & \textbf{0.550} & \textbf{0.502}
  & \textbf{0.689} & \textbf{0.641}
  & \textbf{0.323} & \textbf{0.266}
  & \textbf{0.533} & \textbf{0.486}
  & \textbf{0.433} & \textbf{0.392}
  & \textbf{0.366} & \textbf{0.327} \\

\bottomrule
\end{tabular}%
}

\endgroup
\end{table}%
}

\WFclear
\MainResultsTable

\section{Experiments}
\label{sec:experiments}

{We organize the empirical evaluation around four questions. \textbf{RQ1} asks
whether \methodname{} improves answer quality without updating the executor.
 \textbf{RQ2} asks whether the resulting workflow map
reduces cost and transfers beyond its construction setting. \textbf{RQ3} asks whether evidence-conditioned verification is central to
reliable workflow reuse. \textbf{RQ4} asks
whether training under verified workflows further improves the executor.}

\subsection{Experimental Setup}
\label{sec:exp-setup}

\noindent\textbf{Datasets and metrics.}
We evaluate on five general-domain QA benchmarks: NQ~\citep{nq},
TriviaQA~\citep{triviaqa}, HotpotQA~\citep{hotpotqa},
2WikiMultiHopQA~\mbox{~\citep{2wiki}}, and MuSiQue~\citep{musique}. We also
evaluate 2 transfer settings, OTT-QA~\citep{ottqa} and MedHop~\citep{medhop}. Only NQ and
HotpotQA training data support construction and RL. The general-domain suite
spans single- and multi-hop Wikipedia QA, while the transfer settings change
the evidence interface and knowledge domain. We report token-level F1,
normalized exact match (EM), and balanced utility,
$\widetilde U_{\mathrm{F1}}=\mathrm{F1}-\lambda\overline{C}$.

\par\vspace{2mm}\noindent\textbf{Baselines and shared evaluation.}
We compare fixed RAG~\citep{lewis2020rag}, prompted agentic RAG
\citep{ircot,adaptive_rag,yan2024corrective,seakr}, and trained agentic RAG
\citep{search_r1,deeprag,hiprag,cw_grpo}. Agentic baselines retain their
own control methods while sharing the Qwen3-8B backbone~\citep{qwen3},
action space, interfaces, base protocol, retriever, top-3 evidence,
decoding, and budgets.

\par\vspace{2mm}\noindent\textbf{Construction, training, and budgets.}
Within \methodname{}, construction, certification, development, GRPO, and
testing use question-disjoint sets. Construction and certification questions
are excluded from our GRPO split, whereas Search-R1, HiPRAG, and CW-GRPO use the
full shared training pool. The frozen pipeline uses 8,000 labeled construction
questions: 2,000 for discovery, 4,000 for tree growing, and 2,000 for
certification. This is 68.8\% fewer than the 25,600 training questions used by
these baselines. Both counts exclude the shared 1,000-question
development set. We report frozen \textsc{\methodname{}} and a GRPO-trained
variant~\citep{grpo,verl} under matched budgets.
{Appendix~\ref{app:exp-details}} provides additional details on data allocation and costs.

\noindent\textbf{Repetition protocol.}
We distinguish fixed-map execution variability from full pipeline reconstruction.
Three fixed-map runs share the library, region map, partitions, and evaluation
questions, while independent constructions redraw discovery trajectories,
regenerate recommendations and clusters, and redraw growing and certification
splits. Each reconstructed map is frozen before evaluation; its exact workflow
objects are evaluated separately (Appendices~\ref{app:statistical-analysis}
and~\ref{app:ported-baselines}).

\subsection{{Main Results}}
\label{sec:main-results}

{\textbf{Answer to RQ1.}
Table~\ref{tab:main-results} compares methods under the shared evaluation
environment. With the executor frozen, \textsc{\methodname{}} reaches 50.8
macro F1 and 46.3 macro EM. It outperforms every fixed and prompt-based
pipeline on all 5 general-domain benchmarks and exceeds the
strongest trained baseline, CW-GRPO, at 49.7 macro F1.
{
Relative to the bare protocol, which reaches 0.399 macro F1 across the five
Wikipedia QA benchmarks, the frozen map gains 10.9 F1 points under the same
executor and evaluation suite. This gain reflects the practical value of adding
discovered workflows, evidence-conditioned routing, and certified admission
without updating the executor; the component ablations below separate these
contributions.}
In this setting, \methodname{} exceeds
SkillGen-RAG by 3.3 macro-F1 points across five benchmarks
(Appendix Table~\ref{tab:recent-skill-methods}).
The 27.8 GPU-hour adaptation total includes Qwen3-8B discovery,
recommendation generation, workflow synthesis, state-head fitting, and
verification. This is 80.1\% below CW-GRPO's 139.8 GPU-hours
(Appendix Table~\ref{tab:cost-summary}).
For the first constructed map, the seed-averaged gain over CW-GRPO is
statistically significant ($+1.56$ F1 points; 95\% CI
$[0.73,\,2.41]$;
Holm-adjusted $p<0.001$;
Appendix Table~\ref{tab:statistical-summary}).
These results demonstrate strong accuracy with a frozen executor,
using approximately one-fifth of CW-GRPO's offline adaptation compute
and 68.8\% fewer task-specific questions.}

\noindent\textbf{Independent pipeline reconstruction.}
Three independently constructed pipelines achieve five-benchmark macro F1 of
50.8, 51.5, and 51.0 (mean $\pm$ standard deviation, $51.1\pm0.4$),
with construction costs of 27.8, 29.4, and 26.9 GPU-hours, respectively.
All three exceed CW-GRPO's 49.7 macro F1.
The two reconstructed maps have routing agreement of 0.82 and 0.74 with the
primary map, supporting repeatable performance despite differences in the
learned assignments. Each pipeline retains its own independent certification
(Appendix~\ref{app:ported-baselines}, Table~\ref{tab:pipeline-stability}).

\begin{experimenttakeaway}
\textbf{Frozen-executor takeaway.}
\methodname{} improves answer quality with a frozen executor and
surpasses the strongest trained RAG baseline in macro F1 without
policy training.
The fixed-workflow ablation further shows that evidence-conditioned
admission adds value even after global gain verification.
\end{experimenttakeaway}

\subsection{{Low-Cost Adaptation through Verified Workflow Reuse}}
\label{sec:efficiency}
\begin{figure}[H]
\centering
\includegraphics[width=\linewidth]{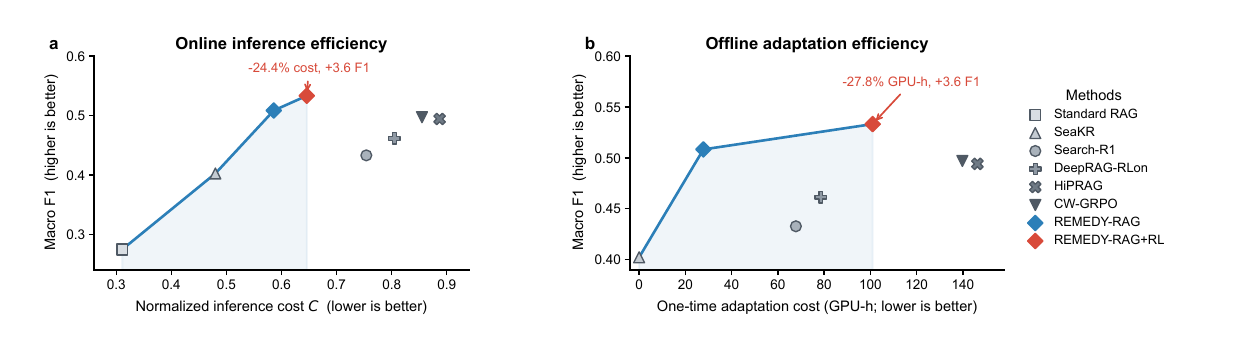}\par
\caption{\textbf{Joint accuracy and cost trade-offs.}
Macro F1 versus \textbf{a}, normalized generation-and-retrieval cost and
\textbf{b}, one-time adaptation cost under Qwen3-8B. Red annotations compare
\textsc{\methodname{}}+RL with the CW-GRPO point, reporting relative cost reductions and
the absolute macro-F1 gain. Blue segments connect successive non-dominated
operating points as a visual guide.}
\label{fig:cost-tradeoff}
\end{figure}

{\textbf{Answer to RQ2.}
To determine whether a verified workflow map reduces the cost of adapting RAG
to new settings, we evaluate its cost and its reuse across
unseen datasets and executors. Figure~\ref{fig:cost-tradeoff} compares macro F1
with per-query generation-and-retrieval cost and one-time adaptation cost. Both
\textsc{\methodname{}} variants lie on the high-accuracy non-dominated
frontier. Relative to CW-GRPO,
\textsc{\methodname{}}+RL gains 3.6 macro F1 while reducing normalized
generation-and-retrieval cost by 24.4\% and offline adaptation cost by 27.8\%. The map
assigns no intervention to 24.3\% of queries in the three-benchmark routing
evaluation, avoiding unnecessary
workflow intervention. Appendix Table~\ref{tab:cost-summary} provides the resource
accounting. Appendix~\ref{app:gpt54-serving} reports GPT-5.4 billing and
latency; Appendix~\ref{app:criterion-comparison} compares
certification criteria in an evaluation matched to the routing proportions.
\textsc{\methodname{}} admits workflows when paired certification
supports incremental utility and retains no intervention otherwise.}

{\textbf{Transfer beyond construction.}
OTT-QA and MedHop are excluded from construction and training;
\methodname{}+RL exceeds CW-GRPO by 5.3 and 4.1 F1, respectively.
The map discovered and verified with Qwen3-8B improves Qwen3-32B and
GPT-5.4 over their bare protocols by 6.2 and 5.3 F1. These reuse results
require no target-side construction or tuning
(Appendix Table~\ref{tab:backbone-robustness}).}

{With the source library, tree, and candidate assignments
fixed, recertifying admission on 2,000 independent target questions raises
GPT-5.4 macro F1 from 60.1 with direct transfer to 61.2. Full target
reconstruction reaches 61.8 using 8,000 target questions.}

{
We further evaluate direct map transfer on BrowseComp-Plus with Qwen3-8B.
The transferred map improves both short- and long-horizon search accuracy and
evidence recall without target-side workflow construction. In long-horizon tasks,
reselecting the workflow after each retrieval provides a further modest gain,
but increases search cost. The accuracy intervals include zero, so these results
indicate transfer potential with uncertainty.}

\begin{experimenttakeaway}
{\textbf{Efficiency and transfer takeaway.}
The 8B-constructed map improves accuracy and cost in the shared environment
and benefits target executors relative to their bare protocols.}
\end{experimenttakeaway}

\FloatBarrier
 \subsection{{Ablation Studies}}
\label{sec:strategy-advantage-analysis}
\label{sec:ablation-analysis}

\noindent
\begin{minipage}[t]{0.355\textwidth}
    \vspace{0pt}
    \noindent{\textbf{Answer to RQ3.}
    Table~\ref{tab:ablation} tests discovery, evidence-state gating,
    regional selection, and independent certification.
    Gating a globally selected workflow raises F1 from 0.470 to 0.503;
    regional selection reaches 0.528.
    Certification retains six of eight leaves, with lower confidence bounds
    of 0.077--0.163. The rejected leaves, $R_1$ and $R_4$, have bounds
    $-0.027$ and $-0.022$ and return no intervention.
    This raises F1 from 0.512 under point-estimate routing to 0.528.
    Similarity-based reuse, success-ranked reuse, and executor selection
    reach 0.478, 0.470, and 0.496.
    Appendix Table~\ref{tab:leaf-certification} reports individual leaf results;
    Appendices~\ref{app:ablation-details} and~\ref{app:context-augmented-routing}
    give further component and routing controls. Certification lowers regression rates at matched coverage
(Appendices~\ref{app:joint-reliability-audit}
and~\ref{app:cross-map-admission}).}
\end{minipage}
\hfill
\begin{minipage}[t]{0.625\textwidth}
\vspace{0pt}
\centering

\setlength{\abovecaptionskip}{0pt}
\setlength{\belowcaptionskip}{0pt}
\captionof{table}{\textbf{Component and routing ablations.}
Mean F1, normalized cost, and balanced utility on NQ, HotpotQA, and
2WikiMultiHopQA. Disc., State, Sel., and LCB denote discovery, evidence-state
routing, regional selection, and simultaneous lower-confidence-bound
certification. The Global strategy row uses a single global LCB test.
Similarity reuse, success-ranked reuse, and executor selection
share the same candidate library, executor, and evidence; only selection and
admission rules vary (Appendix~\ref{app:ported-baselines}).}
\label{tab:ablation}
\vspace{1pt}

\begingroup
\scriptsize
\setlength{\tabcolsep}{0.8pt}
\renewcommand{\arraystretch}{1.15}
\arrayrulecolor{black!55}
\newcommand{\tabyes}{\textcolor{caseGreen}{\cmark}}
\newcommand{\tabno}{\textcolor{caseRed}{\xmark}}

\begin{tabularx}{\linewidth}{@{}
  >{\raggedright\arraybackslash}X
  *{4}{>{\centering\arraybackslash}p{0.072\linewidth}}
  !{\color{black!40}\vrule width 0.35pt}
  @{\hspace{1.2pt}}
  >{\centering\arraybackslash}p{0.095\linewidth}
  >{\centering\arraybackslash}p{0.105\linewidth}
  >{\centering\arraybackslash}p{0.125\linewidth}@{}}
\toprule
& \multicolumn{4}{c}{\textbf{Core components}}
& \multicolumn{3}{c}{\textbf{Outcomes}} \\
\cmidrule(lr){2-5}\cmidrule(lr){6-8}

\textbf{Variant}
& \textbf{Disc.}
& \textbf{State}
& \textbf{Sel.}
& \textbf{LCB}
& \textbf{F1 $\uparrow$}
& \textbf{$\overline{C}$ $\downarrow$}
& \textbf{$\widetilde U_{\mathrm{F1}}$ $\uparrow$} \\
\midrule

Bare protocol
& \tabno & \tabno & \tabno & \tabno
& 0.448 & 0.774 & 0.371 \\

Format-only control
& \tabno & \tabno & \tabno & \tabno
& 0.458 & 0.768 & 0.381 \\

\addlinespace[0.8pt]
One-shot library (LCB)
& \tabno & \tabyes & \tabyes & \tabyes
& 0.489 & 0.688 & 0.420 \\

\addlinespace[0.8pt]
Global strategy
& \tabyes & \tabno & \tabno & \tabyes
& 0.470 & 0.650 & 0.405 \\

Global strategy + RL
& \tabyes & \tabno & \tabno & \tabno
& 0.492 & 0.680 & 0.424 \\

\addlinespace[0.8pt]
Similarity reuse
& \tabyes & \tabno & \tabyes & \tabno
& 0.478 & 0.658 & 0.412 \\

Success-ranked reuse
& \tabyes & \tabno & \tabyes & \tabno
& 0.470 & 0.671 & 0.403 \\

Executor selection
& \tabyes & \tabno & \tabyes & \tabno
& 0.496 & 0.646 & 0.431 \\

\addlinespace[0.8pt]
Region-gated single
& \tabyes & \tabyes & \tabno & \tabyes
& 0.503 & 0.601 & 0.443 \\

\addlinespace[0.8pt]
Query-only router
& \tabyes & \tabno & \tabyes & \tabyes
& 0.491 & 0.632 & 0.428 \\

\addlinespace[0.8pt]
Policy tree (point est.)
& \tabyes & \tabyes & \tabyes & \tabno
& \underline{0.512} & \textbf{0.559} & \underline{0.456} \\
\midrule

\rowcolor{caseBlue!6}
\textbf{Full \textsc{\methodname{}}}
& \tabyes & \tabyes & \tabyes & \tabyes
& \textbf{0.528} & \underline{0.589} & \textbf{0.469} \\
\bottomrule
\end{tabularx}

\arrayrulecolor{black}
\endgroup
\end{minipage}

\noindent{After refitting and recertifying the map under the
same budget, the full evidence state achieves higher utility than every
leave-one-feature-out variant. Its largest utility advantages are 1.78 and
1.32 points over variants that omit evidence coverage and retrieval relevance,
respectively.}

\begin{experimenttakeaway}
\textbf{Conditional-verification takeaway.}
Evidence-state gating supplies the largest gain; selection and certification
add improvements. Independent audits find fewer regressions at matched
coverage.
\end{experimenttakeaway}
\subsection{{Executor Post-Training with a Self-Evolved RAG Harness}}
\label{sec:posttraining-results}

{\textbf{Answer to RQ4.}
To test whether an automatically improved RAG harness also provides a better
environment for policy learning, we freeze the workflow library, tree, and
verified assignments, then train the executor under these assignments.
As shown in
Table~\ref{tab:main-results}, post-training raises macro F1 from 50.8 to 53.3
and macro EM from 46.3 to 48.6 across the 5 general-domain benchmarks. The
trained executor exceeds CW-GRPO by 3.6 macro F1. Appendix~\ref{app:rl-execution}
reports the execution diagnostics.}

\begin{experimenttakeaway}
{\textbf{Post-training takeaway.}
Verified workflows and policy training are complementary. The fixed map
provides a stronger training environment, and the trained executor improves.}
\end{experimenttakeaway}

\section{Conclusion}

We presented \textsc{\methodname{}}, which conditions workflow reuse on
verified evidence-conditioned gains over no intervention while preserving
executor autonomy. Across five QA benchmarks, it improves
frozen-executor accuracy and efficiency, complements post-training, and
transfers to unseen domains. A Qwen3-8B map benefits Qwen3-32B and GPT-5.4
without adaptation, supporting cross-executor reuse. Across three
end-to-end reconstructions, certification improves matched-coverage utility,
query-level regressions, and lower-tail outcomes. Certification is central to
reliable reuse under joint coverage and downside constraints.

These results motivate a modular deployment rule: transfer workflow
structure across settings, but bind admission certificates to the audited
executor--task distribution. Material executor or domain changes
trigger recertification of admission rather than rediscovery of procedural
knowledge.
 
\subsection*{AI use statement}

Generative AI tools (OpenAI Codex) were used to assist with literature search,
help interpret and present experimental results, and generate small
icons that improve the visual presentation of figures. The authors take
responsibility for the final content of this work, including all text, claims,
code, and artifacts produced with the aid of generative AI.
\section*{Reproducibility Statement}
Appendix~\ref{app:exp-details} details the data splits,
implementation settings, and hyperparameters.
The certification procedure is specified in
Appendix~\ref{app:verify-protocol}.
Code and evaluation scripts are available at
\url{https://github.com/ZJU-REAL/Remedy-RAG}.
\bibliography{iclr2027_conference}

\begin{thebibliography}{41}
\providecommand{\natexlab}[1]{#1}
\providecommand{\url}[1]{\texttt{#1}}
\expandafter\ifx\csname urlstyle\endcsname\relax
  \providecommand{\doi}[1]{doi: #1}\else
  \providecommand{\doi}{doi: \begingroup \urlstyle{rm}\Url}\fi

\bibitem[Asai et~al.(2024)Asai, Wu, Wang, Sil, and Hajishirzi]{selfrag}
Akari Asai, Zeqiu Wu, Yizhong Wang, Avi Sil, and Hannaneh Hajishirzi.
\newblock {Self-RAG}: Learning to retrieve, generate, and critique through
  self-reflection.
\newblock In \emph{International Conference on Learning Representations}, 2024.
\newblock URL
  \url{https://proceedings.iclr.cc/paper_files/paper/2024/hash/25f7be9694d7b32d5cc670927b8091e1-Abstract-Conference.html}.

\bibitem[Chen et~al.(2021)Chen, Chang, Schlinger, Wang, and Cohen]{ottqa}
Wenhu Chen, Ming-Wei Chang, Eva Schlinger, William~Yang Wang, and William~W.
  Cohen.
\newblock Open question answering over tables and text.
\newblock In \emph{International Conference on Learning Representations}, 2021.
\newblock URL \url{https://iclr.cc/virtual/2021/poster/2617}.

\bibitem[Dai et~al.(2025)Dai, Wang, Wang, Dou, Zhou, Zhang, Yang, Tang, Yin,
  Zeng, Ying, Yi, Meng, Zhou, Shen, and Lu]{dai2025evinote}
Yuqin Dai, Guoqing Wang, Yuan Wang, Kairan Dou, Kaichen Zhou, Zhanwei Zhang,
  Shuo Yang, Fei Tang, Jun Yin, Pengyu Zeng, Zhenzhe Ying, Can Yi, Changhua
  Meng, Yuchen Zhou, Yongliang Shen, and Shuai Lu.
\newblock {EviNote-RAG}: Enhancing {RAG} models via answer-supportive evidence
  notes.
\newblock \emph{arXiv preprint arXiv:2509.00877}, 2025.
\newblock URL \url{https://arxiv.org/abs/2509.00877}.

\bibitem[Guan et~al.(2026)Guan, Zeng, Meng, Xin, Lu, Lin, Han, Sun, and
  Zhou]{deeprag}
Xinyan Guan, Jiali Zeng, Fandong Meng, Chunlei Xin, Yaojie Lu, Hongyu Lin,
  Xianpei Han, Le~Sun, and Jie Zhou.
\newblock {DeepRAG}: Thinking to retrieve step by step for large language
  models.
\newblock In \emph{International Conference on Learning Representations}, 2026.
\newblock URL
  \url{https://proceedings.iclr.cc/paper_files/paper/2026/hash/bdff657cb9351656c025da8e1dc538a4-Abstract-Conference.html}.

\bibitem[Ho et~al.(2020)Ho, Nguyen, Sugawara, and Aizawa]{2wiki}
Xanh Ho, Anh-Khoa~Duong Nguyen, Saku Sugawara, and Akiko Aizawa.
\newblock Constructing a multi-hop {QA} dataset for comprehensive evaluation of
  reasoning steps.
\newblock In \emph{Proceedings of the 28th International Conference on
  Computational Linguistics}, pp.\  6609--6625. International Committee on
  Computational Linguistics, 2020.

\bibitem[Hussain \& Nielbo(2026)Hussain and Nielbo]{coverage_illusion}
Zafar Hussain and Kristoffer Nielbo.
\newblock The coverage illusion: From pre-retrieval routing failure to
  post-retrieval cascades in a production {RAG} system.
\newblock \emph{arXiv preprint arXiv:2605.27220}, 2026.
\newblock URL \url{https://arxiv.org/abs/2605.27220}.

\bibitem[Jeong et~al.(2024)Jeong, Baek, Cho, Hwang, and Park]{adaptive_rag}
Soyeong Jeong, Jinheon Baek, Sukmin Cho, Sung~Ju Hwang, and Jong~C. Park.
\newblock {Adaptive-RAG}: Learning to adapt retrieval-augmented large language
  models through question complexity.
\newblock In \emph{Proceedings of the 2024 Conference of the North American
  Chapter of the Association for Computational Linguistics: Human Language
  Technologies (Volume 1: Long Papers)}, pp.\  7036--7050. Association for
  Computational Linguistics, 2024.

\bibitem[Jiang et~al.(2023)Jiang, Xu, Gao, Sun, Liu, Dwivedi-Yu, Yang, Callan,
  and Neubig]{flare}
Zhengbao Jiang, Frank~F. Xu, Luyu Gao, Zhiqing Sun, Qian Liu, Jane Dwivedi-Yu,
  Yiming Yang, Jamie Callan, and Graham Neubig.
\newblock Active retrieval augmented generation.
\newblock In \emph{Proceedings of the 2023 Conference on Empirical Methods in
  Natural Language Processing}, pp.\  7969--7992. Association for Computational
  Linguistics, 2023.

\bibitem[Jin et~al.(2025)Jin, Zeng, Yue, Yoon, Arik, Wang, Zamani, and
  Han]{search_r1}
Bowen Jin, Hansi Zeng, Zhenrui Yue, Jinsung Yoon, Sercan~O. Arik, Dong Wang,
  Hamed Zamani, and Jiawei Han.
\newblock {Search-R1}: Training {LLMs} to reason and leverage search engines
  with reinforcement learning.
\newblock In \emph{Proceedings of the Second Conference on Language Modeling},
  2025.

\bibitem[Johnson et~al.(2021)Johnson, Douze, and J{\'e}gou]{faiss}
Jeff Johnson, Matthijs Douze, and Herv{\'e} J{\'e}gou.
\newblock Billion-scale similarity search with {GPUs}.
\newblock \emph{IEEE Transactions on Big Data}, 7\penalty0 (3):\penalty0
  535--547, 2021.

\bibitem[Joren et~al.(2025)Joren, Zhang, Ferng, Juan, Taly, and
  Rashtchian]{joren2025sufficient}
Hailey Joren, Jianyi Zhang, Chun-Sung Ferng, Da-Cheng Juan, Ankur Taly, and
  Cyrus Rashtchian.
\newblock Sufficient context: A new lens on retrieval augmented generation
  systems.
\newblock In \emph{International Conference on Learning Representations}, 2025.
\newblock URL
  \url{https://proceedings.iclr.cc/paper_files/paper/2025/hash/33dffa2e3d2ab74a783d1a8c292f66d9-Abstract-Conference.html}.

\bibitem[Joshi et~al.(2017)Joshi, Choi, Weld, and Zettlemoyer]{triviaqa}
Mandar Joshi, Eunsol Choi, Daniel Weld, and Luke Zettlemoyer.
\newblock {TriviaQA}: A large scale distantly supervised challenge dataset for
  reading comprehension.
\newblock In \emph{Proceedings of the 55th Annual Meeting of the Association
  for Computational Linguistics (Volume 1: Long Papers)}, pp.\  1601--1611.
  Association for Computational Linguistics, 2017.

\bibitem[Karpukhin et~al.(2020)Karpukhin, O{\u{g}}uz, Min, Lewis, Wu, Edunov,
  Chen, and Yih]{dpr}
Vladimir Karpukhin, Barlas O{\u{g}}uz, Sewon Min, Patrick Lewis, Ledell Wu,
  Sergey Edunov, Danqi Chen, and Wen-tau Yih.
\newblock Dense passage retrieval for open-domain question answering.
\newblock In \emph{Proceedings of the 2020 Conference on Empirical Methods in
  Natural Language Processing}, pp.\  6769--6781. Association for Computational
  Linguistics, 2020.

\bibitem[Kwiatkowski et~al.(2019)Kwiatkowski, Palomaki, Redfield, Collins,
  Parikh, Alberti, Epstein, Polosukhin, Devlin, Lee, Toutanova, Jones, Kelcey,
  Chang, Dai, Uszkoreit, Le, and Petrov]{nq}
Tom Kwiatkowski, Jennimaria Palomaki, Olivia Redfield, Michael Collins, Ankur
  Parikh, Chris Alberti, Danielle Epstein, Illia Polosukhin, Jacob Devlin,
  Kenton Lee, Kristina Toutanova, Llion Jones, Matthew Kelcey, Ming-Wei Chang,
  Andrew~M. Dai, Jakob Uszkoreit, Quoc Le, and Slav Petrov.
\newblock Natural questions: A benchmark for question answering research.
\newblock \emph{Transactions of the Association for Computational Linguistics},
  7:\penalty0 452--466, 2019.

\bibitem[Lewis et~al.(2020)Lewis, Perez, Piktus, Petroni, Karpukhin, Goyal,
  K{\"u}ttler, Lewis, Yih, Rockt{\"a}schel, Riedel, and Kiela]{lewis2020rag}
Patrick Lewis, Ethan Perez, Aleksandra Piktus, Fabio Petroni, Vladimir
  Karpukhin, Naman Goyal, Heinrich K{\"u}ttler, Mike Lewis, Wen-tau Yih, Tim
  Rockt{\"a}schel, Sebastian Riedel, and Douwe Kiela.
\newblock Retrieval-augmented generation for knowledge-intensive {NLP} tasks.
\newblock In \emph{Advances in Neural Information Processing Systems},
  volume~33, pp.\  9459--9474, 2020.

\bibitem[Ma et~al.(2026)Ma, Huang, Bao, Zhuang, Shukla, Galley, Zhang, and
  Feuerriegel]{skillgen}
Yuchen Ma, Yue Huang, Han Bao, Haomin Zhuang, Swadheen Shukla, Michel Galley,
  Xiangliang Zhang, and Stefan Feuerriegel.
\newblock {SkillGen}: Verified inference-time agent skill synthesis.
\newblock \emph{arXiv preprint arXiv:2605.10999}, 2026.
\newblock URL \url{https://arxiv.org/abs/2605.10999}.

\bibitem[Mi et~al.(2026)Mi, Ma, Yang, Li, Wang, Zhang, and Wang]{procmem}
Qirui Mi, Zhijian Ma, Mengyue Yang, Haoxuan Li, Yisen Wang, Haifeng Zhang, and
  Jun Wang.
\newblock {Skill-Pro}: Learning reusable skills from experience via
  non-parametric {PPO} for {LLM} agents.
\newblock In \emph{Proceedings of the 43rd International Conference on Machine
  Learning}, 2026.

\bibitem[Pan et~al.(2026)Pan, Yang, Li, Zhou, Chen, Li, Chen, and
  He]{anything2skill}
Qianjun Pan, Yutao Yang, Junsong Li, Jie Zhou, Kai Chen, Xin Li, Qin Chen, and
  Liang He.
\newblock {Anything2Skill}: Compiling external knowledge into reusable skills
  for agents.
\newblock \emph{arXiv preprint arXiv:2606.09316}, 2026.
\newblock URL \url{https://arxiv.org/abs/2606.09316}.

\bibitem[Shao et~al.(2024)Shao, Wang, Zhu, Xu, Song, Bi, Zhang, Zhang, Li, Wu,
  and Guo]{grpo}
Zhihong Shao, Peiyi Wang, Qihao Zhu, Runxin Xu, Junxiao Song, Xiao Bi, Haowei
  Zhang, Mingchuan Zhang, Y.~K. Li, Y.~Wu, and Daya Guo.
\newblock {DeepSeekMath}: Pushing the limits of mathematical reasoning in open
  language models.
\newblock \emph{arXiv preprint arXiv:2402.03300}, 2024.
\newblock URL \url{https://arxiv.org/abs/2402.03300}.

\bibitem[Sheng et~al.(2025)Sheng, Zhang, Ye, Wu, Zhang, Zhang, Peng, Lin, and
  Wu]{verl}
Guangming Sheng, Chi Zhang, Zilingfeng Ye, Xibin Wu, Wang Zhang, Ru~Zhang,
  Yanghua Peng, Haibin Lin, and Chuan Wu.
\newblock {HybridFlow}: A flexible and efficient {RLHF} framework.
\newblock In \emph{Proceedings of the Twentieth European Conference on Computer
  Systems}, pp.\  1279--1297. Association for Computing Machinery, 2025.

\bibitem[Su et~al.(2024)Su, Tang, Ai, Wu, and Liu]{dragin}
Weihang Su, Yichen Tang, Qingyao Ai, Zhijing Wu, and Yiqun Liu.
\newblock {DRAGIN}: Dynamic retrieval augmented generation based on the
  real-time information needs of large language models.
\newblock In \emph{Proceedings of the 62nd Annual Meeting of the Association
  for Computational Linguistics (Volume 1: Long Papers)}, pp.\  12991--13013.
  Association for Computational Linguistics, 2024.

\bibitem[Trivedi et~al.(2022)Trivedi, Balasubramanian, Khot, and
  Sabharwal]{musique}
Harsh Trivedi, Niranjan Balasubramanian, Tushar Khot, and Ashish Sabharwal.
\newblock {MuSiQue}: Multihop questions via single-hop question composition.
\newblock \emph{Transactions of the Association for Computational Linguistics},
  10:\penalty0 539--554, 2022.

\bibitem[Trivedi et~al.(2023)Trivedi, Balasubramanian, Khot, and
  Sabharwal]{ircot}
Harsh Trivedi, Niranjan Balasubramanian, Tushar Khot, and Ashish Sabharwal.
\newblock Interleaving retrieval with chain-of-thought reasoning for
  knowledge-intensive multi-step questions.
\newblock In \emph{Proceedings of the 61st Annual Meeting of the Association
  for Computational Linguistics (Volume 1: Long Papers)}, pp.\  10014--10037.
  Association for Computational Linguistics, 2023.

\bibitem[Wang et~al.(2026)Wang, Xi, Yang, Luo, Dou, Gui, and Zhang]{cw_grpo}
Junzhe Wang, Zhiheng Xi, Yajie Yang, Hao Luo, Shihan Dou, Tao Gui, and
  Qi~Zhang.
\newblock Enhancing {LLM}-based search agents via contribution weighted group
  relative policy optimization.
\newblock In \emph{Proceedings of the 64th Annual Meeting of the Association
  for Computational Linguistics (Volume 1: Long Papers)}, pp.\  31704--31718.
  Association for Computational Linguistics, 2026.

\bibitem[Wang et~al.(2022)Wang, Yang, Huang, Jiao, Yang, Jiang, Majumder, and
  Wei]{e5}
Liang Wang, Nan Yang, Xiaolong Huang, Binxing Jiao, Linjun Yang, Daxin Jiang,
  Rangan Majumder, and Furu Wei.
\newblock Text embeddings by weakly-supervised contrastive pre-training.
\newblock \emph{arXiv preprint arXiv:2212.03533}, 2022.
\newblock URL \url{https://arxiv.org/abs/2212.03533}.

\bibitem[Wang et~al.(2025{\natexlab{a}})Wang, Chen, Yang, Huang, Dou, and
  Wei]{corag}
Liang Wang, Haonan Chen, Nan Yang, Xiaolong Huang, Zhicheng Dou, and Furu Wei.
\newblock Chain-of-retrieval augmented generation.
\newblock In \emph{Advances in Neural Information Processing Systems},
  volume~38, pp.\  59888--59915. Curran Associates, Inc., 2025{\natexlab{a}}.

\bibitem[Wang et~al.(2025{\natexlab{b}})Wang, Mao, Fried, and Neubig]{awm}
Zora~Zhiruo Wang, Jiayuan Mao, Daniel Fried, and Graham Neubig.
\newblock Agent workflow memory.
\newblock In \emph{Proceedings of the 42nd International Conference on Machine
  Learning}, volume 267 of \emph{Proceedings of Machine Learning Research},
  pp.\  63897--63911. PMLR, 2025{\natexlab{b}}.

\bibitem[Welbl et~al.(2018)Welbl, Stenetorp, and Riedel]{medhop}
Johannes Welbl, Pontus Stenetorp, and Sebastian Riedel.
\newblock Constructing datasets for multi-hop reading comprehension across
  documents.
\newblock \emph{Transactions of the Association for Computational Linguistics},
  6:\penalty0 287--302, 2018.

\bibitem[Wu et~al.(2026)Wu, Zhang, Wan, Zhao, He, Du, and Chen]{hiprag}
Peilin Wu, Mian Zhang, Kun Wan, Wentian Zhao, Kaiyu He, Xinya Du, and Zhiyu
  Chen.
\newblock {HiPRAG}: Hierarchical process rewards for efficient agentic
  retrieval augmented generation.
\newblock In \emph{International Conference on Learning Representations}, 2026.
\newblock URL
  \url{https://proceedings.iclr.cc/paper_files/paper/2026/hash/85255cf8f2d2318cc7cffd0b1bc66625-Abstract-Conference.html}.

\bibitem[Xia et~al.(2026{\natexlab{a}})Xia, Chen, Wang, Liu, Zeng, Wang, Han,
  Zhou, Zhao, Chen, Zheng, Xie, and Yao]{skillrl}
Peng Xia, Jianwen Chen, Hanyang Wang, Jiaqi Liu, Kaide Zeng, Yu~Wang, Siwei
  Han, Yiyang Zhou, Xujiang Zhao, Haifeng Chen, Zeyu Zheng, Cihang Xie, and
  Huaxiu Yao.
\newblock {SkillRL}: Evolving agents via recursive skill-augmented
  reinforcement learning.
\newblock \emph{arXiv preprint arXiv:2602.08234}, 2026{\natexlab{a}}.
\newblock URL \url{https://arxiv.org/abs/2602.08234}.

\bibitem[Xia et~al.(2026{\natexlab{b}})Xia, Xu, Hu, Sun, Li, Shang, Liu, Shu,
  Yu, and Jiang]{search_p1}
Tianle Xia, Ming Xu, Lingxiang Hu, Yiding Sun, Wenwei Li, Linfang Shang, Liqun
  Liu, Peng Shu, Huan Yu, and Jie Jiang.
\newblock {Search-P1}: Path-centric reward shaping for stable and efficient
  agentic {RAG} training.
\newblock In \emph{Proceedings of the 64th Annual Meeting of the Association
  for Computational Linguistics (Volume 6: Industry Track)}, pp.\  517--534.
  Association for Computational Linguistics, 2026{\natexlab{b}}.

\bibitem[Xiong et~al.(2025)Xiong, Jin, Wang, Fang, Liu, Yang, Chen, Song, Wang,
  Zhang, Lu, and Zhang]{rag_gym}
Guangzhi Xiong, Qiao Jin, Xiao Wang, Yin Fang, Haolin Liu, Yifan Yang, Fangyuan
  Chen, Zhixing Song, Dengyu Wang, Minjia Zhang, Zhiyong Lu, and Aidong Zhang.
\newblock {RAG-Gym}: Optimizing reasoning and search agents with process
  supervision.
\newblock \emph{arXiv preprint arXiv:2502.13957}, 2025.
\newblock URL \url{https://arxiv.org/abs/2502.13957}.

\bibitem[Yan et~al.(2024)Yan, Gu, Zhu, and Ling]{yan2024corrective}
Shi-Qi Yan, Jia-Chen Gu, Yun Zhu, and Zhen-Hua Ling.
\newblock Corrective retrieval augmented generation.
\newblock \emph{arXiv preprint arXiv:2401.15884}, 2024.
\newblock URL \url{https://arxiv.org/abs/2401.15884}.

\bibitem[Yang et~al.(2025)Yang, Li, Yang, et~al.]{qwen3}
An~Yang, Anfeng Li, Baosong Yang, et~al.
\newblock {Qwen3} technical report.
\newblock \emph{arXiv preprint arXiv:2505.09388}, 2025.
\newblock URL \url{https://arxiv.org/abs/2505.09388}.

\bibitem[Yang et~al.(2018)Yang, Qi, Zhang, Bengio, Cohen, Salakhutdinov, and
  Manning]{hotpotqa}
Zhilin Yang, Peng Qi, Saizheng Zhang, Yoshua Bengio, William~W. Cohen, Ruslan
  Salakhutdinov, and Christopher~D. Manning.
\newblock {HotpotQA}: A dataset for diverse, explainable multi-hop question
  answering.
\newblock In \emph{Proceedings of the 2018 Conference on Empirical Methods in
  Natural Language Processing}, pp.\  2369--2380. Association for Computational
  Linguistics, 2018.

\bibitem[Yao et~al.(2025)Yao, Qi, Pan, Cao, Hu, Liu, Hou, and Li]{seakr}
Zijun Yao, Weijian Qi, Liangming Pan, Shulin Cao, Linmei Hu, Weichuan Liu, Lei
  Hou, and Juanzi Li.
\newblock {SeaKR}: Self-aware knowledge retrieval for adaptive retrieval
  augmented generation.
\newblock In \emph{Proceedings of the 63rd Annual Meeting of the Association
  for Computational Linguistics (Volume 1: Long Papers)}, pp.\  27022--27043.
  Association for Computational Linguistics, 2025.

\bibitem[Ye et~al.(2026)Ye, Chen, Zhong, Xiao, Zhang, Wu, and
  Shen]{ye2026seeing}
Hua Ye, Siyuan Chen, Ziqi Zhong, Canran Xiao, Haoliang Zhang, Yuhan Wu, and Fei
  Shen.
\newblock Seeing through the conflict: Transparent knowledge conflict handling
  in retrieval-augmented generation.
\newblock In \emph{Proceedings of the AAAI Conference on Artificial
  Intelligence}, volume~40, pp.\  34423--34431, 2026.

\bibitem[Zhang et~al.(2025)Zhang, Li, Dong, Wang, Jia, Li, Zhang, Xu, Du, Guo,
  Tang, and Zhao]{reasonrag}
Wenlin Zhang, Xiangyang Li, Kuicai Dong, Yichao Wang, Pengyue Jia, Xiaopeng Li,
  Yingyi Zhang, Derong Xu, Zhaocheng Du, Huifeng Guo, Ruiming Tang, and Xiangyu
  Zhao.
\newblock Process vs. outcome reward: Which is better for agentic {RAG}
  reinforcement learning.
\newblock In \emph{Advances in Neural Information Processing Systems},
  volume~38, pp.\  58701--58729. Curran Associates, Inc., 2025.

\bibitem[Zhang et~al.(2026)Zhang, Lin, Kuang, Wu, Li, Liu, and Ma]{sapo}
Zhiwei Zhang, Yudi Lin, Nikki~Lijing Kuang, Linlin Wu, Xiaomin Li, Songtao Liu,
  and Fenglong Ma.
\newblock Co-evolving skill generation and policy optimization.
\newblock \emph{arXiv preprint arXiv:2606.08755}, 2026.
\newblock URL \url{https://arxiv.org/abs/2606.08755}.

\bibitem[Zhao et~al.(2024)Zhao, Huang, Xu, Lin, Liu, and Huang]{expel}
Andrew Zhao, Daniel Huang, Quentin Xu, Matthieu Lin, Yong-Jin Liu, and Gao
  Huang.
\newblock {ExpeL}: {LLM} agents are experiential learners.
\newblock In \emph{Proceedings of the AAAI Conference on Artificial
  Intelligence}, volume~38, pp.\  19632--19642, 2024.

\bibitem[Zhou et~al.(2023)Zhou, Athey, and Wager]{zhou2023policytree}
Zhengyuan Zhou, Susan Athey, and Stefan Wager.
\newblock Offline multi-action policy learning: Generalization and
  optimization.
\newblock \emph{Operations Research}, 71\penalty0 (1):\penalty0 148--183, 2023.

\end{thebibliography}
\bibliographystyle{iclr2027_conference}
 
\clearpage
\appendix
\raggedbottom
\hypersetup{hidelinks}
\setcounter{topnumber}{3}
\setcounter{bottomnumber}{2}
\setcounter{totalnumber}{4}
\renewcommand{\topfraction}{0.9}
\renewcommand{\bottomfraction}{0.85}
\renewcommand{\textfraction}{0.07}
\renewcommand{\floatpagefraction}{0.8}
\setlength{\floatsep}{10pt plus 2pt minus 2pt}
\setlength{\textfloatsep}{12pt plus 2pt minus 2pt}
\setlength{\intextsep}{10pt plus 2pt minus 2pt}
\makeatletter
\setlength{\@fptop}{0pt}
\setlength{\@fpsep}{10pt}
\setlength{\@fpbot}{0pt plus 1fil}
\makeatother

\begingroup
\begin{tcolorbox}[
  title={Appendix Contents},
  breakable,
  colback=caseBlue!2,
  colframe=caseBlue!38,
  colbacktitle=caseBlue!12,
  coltitle=black,
  fonttitle=\bfseries\large,
  boxrule=0.55pt,
  arc=1.5mm,
  left=7pt,
  right=7pt,
  top=6pt,
  bottom=6pt,
  before skip=0pt,
  after skip=10pt]
\small
\appcontentssection{\ref*{app:technical-details}\quad Technical Details}{app:technical-details}
\appcontentsline{Evidence-State Extraction}{app:feature}
\appcontentsline{Action Registry and Discover Protocol}{app:prompts}
\appcontentsline{Policy-Tree Region Definitions}{app:strategy-regions}

\vspace{5pt}
\appcontentssection{\ref*{app:reproducibility}\quad Experimental Details}{app:reproducibility}
\appcontentsline{Datasets, Baselines, and Execution Environment}{app:exp-details}
\appcontentsline{Paired Verification and Certification}{app:verify-protocol}
\appcontentsline{Ported Reuse Controllers and Pipeline Repetition}{app:ported-baselines}

\vspace{5pt}
\appcontentssection{\ref*{app:additional-results}\quad Additional Experimental Results}{app:additional-results}
\appcontentsline{Statistical Significance and Run-to-Run Variability}{app:statistical-analysis}
\appcontentsline{Extended Motivation Study}{app:motivation}
\appcontentsline{Matched Diagnostic Audit and Annotation}{app:annotation}
\appcontentsline{Executor-Derived Signal and Capacity Audit}{app:internal-signals}
\appcontentsline{Noise Amplification Loop: Dynamics and Controls}{app:noise-amplification-details}
\appcontentsline{Workflow Credit and Counterfactual Controls}{app:credit-details}
\appcontentsline{Strategy-Level Verification}{app:strategy}
\appcontentsline{Sensitivity of the Verified Map}{app:sensitivity}
\appcontentsline{Additional Workflow-Structure Analysis}{app:workflow-structure}
\appcontentsline{Detailed Component and Routing Ablations}{app:ablation-details}
\appcontentsline{Guidance and Masking with Fixed Deployment}{app:guidance-mask}
\appcontentsline{Capacity-Strengthened Query-Only Controls}{app:strong-query-only}
\appcontentsline{Joint Accuracy and Cost Decomposition of Certified Advantages}{app:advantage-decomposition}
\appcontentsline{Frequency-Matched Counterfactual Control}{app:frequency-matched-control}
\appcontentsline{Context-Augmented Routing under Matched Supervision}{app:context-augmented-routing}
\appcontentsline{Held-Out Reliability Audit under Joint Coverage and Downside Constraints}
  {app:joint-reliability-audit}
\appcontentsline{Paired Information for Admission and Sample Efficiency}{app:paired-supervision}
\appcontentsline{Certification Beyond Reduced Intervention}{app:admission-control}
\appcontentsline{Fixed-Library Deployment Components}{app:fixed-library-control}
\appcontentsline{Cross-Map Split-Sensitivity Analysis}
  {app:cross-map-admission}
\appcontentsline{Learned Strategy Profiles}{sec:learned-workflow-analysis}
\appcontentsline{RL Execution under Verified Strategies}{app:rl-execution}
\appcontentsline{Additional Cross-Model Transfer Details}{app:backbone-robustness}
\appcontentsline{GPT-5.4 Cost Accounting}{app:gpt54-serving}
\appcontentsline{Routing-Matched Evaluation of Certification Criteria}{app:criterion-comparison}
\appcontentsline{Independent Target-Side Discovery Comparison}{app:weak-discovery}
\appcontentsline{Qualitative Missing-Hop Case}{app:case-studies}
\appcontentsline{Comparison with Recent Skill-Learning Methods}{app:recent-skill-methods}

\vspace{5pt}
\appcontentssection{\ref*{app:proofs}\quad Theory and Proofs}{app:proofs}
\appcontentsline{Optimal-Workflow Information Bound for Executor-Side Routing}{app:aliasing-proof}

\vspace{5pt}
\appcontentssection{\ref*{app:numerical-ledger}\quad Exact-Match Counts}{app:numerical-ledger}

\vspace{5pt}
\appcontentssection{\ref*{app:limitations}\quad Limitations}{app:limitations}
\end{tcolorbox}
\endgroup

\section{Technical Details}
\label{app:technical-details}
\label{app:method-details}

\subsection{Evidence-State Extraction}
\label{app:feature}

The top-3 E5 probe returns passages $D_0=\{p_1,p_2,p_3\}$ and scores $z_j$.
The frozen feature map is
\begin{equation}
e_0=\operatorname{State}(q,D_0)=\bigl(\mathrm{SNR}_0,\mathrm{Cov}_0,\mathrm{Con}_0,\mathrm{Conf}_0\bigr)\in[0,1]^4,
\qquad x_0=(q,D_0),
\label{eq:evidence-state-vector}
\end{equation}
SNR, Cov, and Con describe retrieval relevance, coverage, and contradiction;
Conf is the executor's closed-book confidence. Extraction uses no reference
answer, answer alias, or supporting-fact annotation.

\paragraph{Retrieval relevance.}
E5 embeddings are $\ell_2$-normalized, so $z_j$ is a cosine similarity.
For $k_0=3$ and $r_j=\operatorname{clip}((z_j+1)/2,0,1)$,
\begin{equation}
\begin{aligned}
\operatorname{SNR}_{\mathrm{raw}}(q,D_0)
&=\frac{\epsilon+\sum_{j=1}^{k_0}r_j}
{\epsilon+\sum_{j=1}^{k_0}(1-r_j)},\\
\widetilde{\mathrm{SNR}}_0
&=\frac{\operatorname{SNR}_{\mathrm{raw}}(q,D_0)}
{1+\operatorname{SNR}_{\mathrm{raw}}(q,D_0)}
=\frac{\epsilon+\sum_{j=1}^{k_0}r_j}{2\epsilon+k_0},
\qquad
\mathrm{SNR}_0=\widehat F_{\mathrm{disc}}(\widetilde{\mathrm{SNR}}_0).
\end{aligned}
\label{eq:deployed-snr}
\end{equation}
Here $\epsilon=10^{-6}$ and $\widehat F_{\mathrm{disc}}$ is the empirical CDF
on the discovery pool, frozen before verification. The pre-calibration
statistic has 10th, 50th, and 90th percentiles $0.868$, $0.894$, and $0.919$.
Thus SNR is a relevance percentile, approximately uniform on discovery up to
ties; it is neither an absolute similarity threshold nor an answer-presence
probability. For fixed $k_0$, this statistic is a positive affine transform
of $\sum_j r_j$. Calibrating a separate empirical CDF on that sum gives
identical percentiles; it does not add information beyond aggregate relevance.
All matched diagnostic arms use the stated frozen transformation.

\paragraph{Coverage and contradiction.}
A shared DeBERTa-v3-base encoder (184M parameters) has two sigmoid heads
$\pi_{\psi_{\mathrm{cov}}}$ and $\pi_{\psi_{\mathrm{con}}}$.
The coverage head receives the question and numbered passages and estimates
whether they support an answer without unsupported assumptions:
\begin{equation}
\mathrm{Cov}_0=\pi_{\psi_{\mathrm{cov}}}(q,D_0),
\label{eq:coverage-feature}
\end{equation}
The contradiction head scores each unordered pair for incompatible claims
relevant to the question, $d_{uv}=\pi_{\psi_{\mathrm{con}}}(q,p_u,p_v)$:
\begin{equation}
\mathrm{Con}_0=\max_{1\le u<v\le k_0}\bigl[\min(r_u,r_v)\,d_{uv}\bigr],
\label{eq:contradiction-feature}
\end{equation}
We set $\mathrm{Con}_0=0$ for fewer than two passages. The relevance weight
limits the influence of off-topic conflicts. With three passages, the coverage
sequence and three passage pairs are padded and scored in one batch.

\paragraph{Distillation and freezing.}
The contradiction head is initialized from an MNLI checkpoint. Both heads
minimize binary cross-entropy against the frozen executor's normalized
\texttt{Yes} probabilities under the prompts in Appendix~\ref{app:prompts}.
The distillation pool contains 2,000 unique discovery states, one per question,
disjoint from verification, certification, development, RL, and test questions.
We use 1,600 states for fitting and reserve 400 for held-out encoder evaluation.
The two bare-protocol traces per discovery question share the corresponding
state and differ only
in downstream execution. Teacher targets use observed questions and passages,
not benchmark answer labels. Both heads are frozen before paired verification.
On the 400-state held-out slice, student--teacher Spearman correlations are
$0.87$ for coverage and $0.83$ for contradiction. Substituting teacher scores
in Verify leaves all eight leaf actions unchanged
(Table~\ref{tab:strategy-region-definitions}).

\paragraph{Encoder optimization.}
Initialize the shared backbone, tokenizer, and pooler from
\nolinkurl{MoritzLaurer/DeBERTa-v3-base-mnli-fever-anli}.
For the sigmoid contradiction head, initialize its weight and bias as the
contradiction row minus the mean of the entailment and neutral rows of the
NLI classifier; initialize coverage weights from $\mathcal N(0,0.02^2)$
with zero bias. Apply dropout 0.1 before both linear heads.
Each complete encoder sequence has at most 512 tokens, including the question,
passage labels, and all special tokens. The first segment contains at most
64 question tokens; the second contains numbered evidence. After subtracting
the retained question length, label tokens, and the tokenizer's special-token
count from 512, divide the remaining positions equally among passage texts,
allocating remainder positions by retrieval rank. Right-truncate each passage
without redistributing unused positions, then pad with a corresponding attention
mask. Coverage and each contradiction pair follow this same total-length cap.
Use the same retained text for teacher targets and deployment.
Within each discovery dataset, apply the fixed answer-independent ordering
described in Appendix~\ref{app:exp-details}; assign the first 800 states to
fitting and the remaining 200 to evaluation, keeping all pairs together.
Minimize half the coverage BCE plus half the mean BCE over available
contradiction pairs; omit the pair term when no pair exists.
Update the entire backbone and both heads for three epochs using AdamW,
learning rate $2\times10^{-5}$, $(\beta_1,\beta_2)=(0.9,0.999)$,
$\epsilon=10^{-8}$, weight decay 0.01 excluding biases and normalization
parameters, and gradient clipping 1.0. Use batches of 16 states
(microbatch 8, accumulation 2), 300 updates, 30 linear warm-up updates,
then linear decay to zero; use a fixed initialization and shuffling stream.
Use bfloat16 on one H100 and retain the final checkpoint without selecting
on the 400-state evaluation slice. Freeze all extractor parameters thereafter.

\paragraph{Executor-specific confidence.}
A question-only prompt asks whether the executor can answer from internal
knowledge, with $D_0$ withheld. The exact serialized prompt is:
\begin{tcolorbox}[title={Closed-book confidence prompt},colback=caseBlue!3,
colframe=caseBlue!55,fontupper=\small,breakable]
\textbf{System:} Answer exactly Yes or No.\par
\textbf{User:} Can you answer the following question correctly from internal knowledge alone?\par
\texttt{Question: \{question\}}\par
\texttt{Answer:}\par
Insert the original question verbatim at \texttt{\{question\}}, without passages,
history, examples, or a reference answer. Serialize these as one system message
and one user message using the executor's native chat template. The scored
position is the first assistant content token. For Qwen3, set
\texttt{add\_generation\_prompt=True} and \texttt{enable\_thinking=False};
the user message ends immediately after \texttt{Answer:}
\end{tcolorbox}
The Yes/No token strings and token IDs are
the unprefixed, case-sensitive strings \texttt{Yes} and \texttt{No}.
For both \texttt{Qwen/Qwen3-8B} and \texttt{Qwen/Qwen3-32B}, their vocabulary IDs
are 9454 and 2753, respectively; whitespace-prefixed alternatives are not pooled.
For GPT-5.4, we use \texttt{/v1/chat/completions} with
\texttt{gpt-5.4-2026-03-05}, \texttt{reasoning\_effort=none},
\texttt{max\_completion\_tokens=1}, \texttt{logprobs=true}, and
\texttt{top\_logprobs=20}. Temperature and top-$p$ are both 1 for this diagnostic;
continuation decoding retains the settings in Appendix~\ref{app:exp-details}.
Labels are matched by the returned UTF-8 bytes $(89,101,115)$ and $(78,111)$.
Both labels must have finite log probabilities at the first output position;
a missing label invalidates the run. No substitute score or question exclusion is used.
First-position logits for Qwen3, or log probabilities for GPT-5.4, give
\begin{equation}
\mathrm{Conf}_0=\frac{\exp \ell_{\mathrm{Yes}}}
{\exp \ell_{\mathrm{Yes}}+\exp \ell_{\mathrm{No}}},
\label{eq:parametric-feature}
\end{equation}
Qwen3 reads the next-token logits in a forward pass without generating a token;
GPT-5.4 generates one diagnostic token. Input counts use the full serialized
prompt, including model-specific chat-template tokens. Conf is computed once per
question and executor within each run, then cached across paired continuations
and repeated probes. The cache is reset when the executor, prompt, or extraction
settings change.
Conf is not distilled because it measures the routed executor's knowledge.
Cross-executor transfer recomputes Conf while retaining the other coordinates
(Appendix~\ref{app:backbone-robustness}). The fixed-routing post-training
experiment retains its pre-training assignments (Appendix~\ref{app:rl-execution}).

\begin{table}[!htbp]
\centering
\small
\setlength{\tabcolsep}{4pt}
\caption{\textbf{State coordinates and dependencies.}
Evidence dependence denotes a function of the retrieved passages.}
\label{tab:evidence-state-coordinates}
\begin{tabularx}{\linewidth}{@{}lXXcc@{}}
\toprule
Coordinate & Computation & Aggregation & Evidence & Executor \\
\midrule
$\mathrm{SNR}_0$ & Retriever scores & Relevance percentile & Yes & No \\
$\mathrm{Cov}_0$ & Distilled encoder & Coverage head & Yes & No \\
$\mathrm{Con}_0$ & Distilled encoder & Relevance-weighted max & Yes & No \\
$\mathrm{Conf}_0$ & Executor, closed book & Yes probability & No & Yes \\
\bottomrule
\end{tabularx}
\end{table}

\paragraph{Cost and leakage controls.}
For Qwen3-8B, state extraction adds neither retrieval calls nor generated
tokens to Eq.~\ref{eq:cost}. The accounting configuration uses about 1,360
encoder tokens, 6.1\,ms for the encoder, and 3.6\,ms for the closed-book pass.
Executor input counts include the complete confidence prompt; compact-encoder
tokens are reported separately. The 9.7\,ms overhead corresponds to 1.18
decoded-token equivalents at 8.2\,ms/token, or about 0.12\% of the generation budget.
Charging this overhead to $C$ gives frozen/RL costs of 0.587/0.647 and savings
against CW-GRPO of 31.3\%/24.3\%. These timing coefficients apply to Qwen3-8B.
For GPT-5.4, the diagnostic request and its generated token enter the API
resource totals in Appendix~\ref{app:gpt54-serving}.
Encoder distillation costs 0.2 GPU-hours, included in the 27.8 GPU-hour offline total.

Prompts, passage ordering, encoder weights, and score transformations are
fixed before paired verification. Tree thresholds use only the growing fold;
the extractor is fitted on neither certification nor test examples. Every
method ablation receives and is charged for the same diagnostic probe,
including ablations whose routers cannot observe $e_0$; other baselines do
not run this additional diagnostic.

\subsection{Action Registry and Discover Protocol}
\label{app:prompts}

Discover converts complete bare-protocol traces into de-instantiated workflow
advice, clusters only that advice, and synthesizes candidates from a fixed
action registry. Question provenance, outcomes, and evidence states are
excluded from clustering and routing keys.

\paragraph{Action contracts and execution.}
Canonical names, inputs, returned fields, and termination flags are fixed
before trace collection (Table~\ref{tab:action-registry}). Assembly copies
selected definitions verbatim and retains the generated guidance. An
unregistered, malformed, or masked-out call returns a structured error without
changing the evidence or workflow state; its interaction and generated tokens
are still charged.
\begin{table}[!htbp]
    \centering
    \small
    \setlength{\tabcolsep}{4.2pt}
    \caption{\textbf{Canonical action registry used by all methods.}
    Strategies select entries and add soft usage guidance; they do not rewrite
    the interfaces.}
    \label{tab:action-registry}
    \begin{tabularx}{\columnwidth}{@{}l>{\raggedright\arraybackslash}p{0.17\columnwidth}>{\raggedright\arraybackslash}Xl@{}}
        \toprule
        Action & Required input & Environment return & Terminal \\
        \midrule
        \textsc{retrieve} & Search query & Ranked passages and retrieval scores & No \\
        \textsc{rewrite} & Current question and evidence & Rewritten search query & No \\
        \textsc{rerank} & Question and candidate passages & Reordered passage identifiers & No \\
        \textsc{compress} & Selected passages & Evidence-preserving compressed text & No \\
        \textsc{decompose} & Question and resolved relations & Ordered subquestions & No \\
        \textsc{verify} & Candidate claim and evidence & Supported/unsupported judgment with cited passages & No \\
        \textsc{abstain} & Current evidence and reason & Unanswerable decision with reason & Yes \\
        \textsc{answer} & Final answer and supporting evidence & Submitted answer & Yes \\
        \bottomrule
    \end{tabularx}
\end{table}
\textsc{Retrieve} performs deterministic top-3 E5/FAISS search and deduplicates
passage identifiers. The other five nonterminal operators use the current
frozen executor at temperature 0 and top-$p=1$, with maximum outputs of
64, 64, 256, 128, and 128 tokens for \textsc{rewrite}, \textsc{rerank},
\textsc{compress}, \textsc{decompose}, and \textsc{verify}, respectively.
These outputs enter $N_{\mathrm{gen}}$.
\textsc{Abstain} terminates when evidence is insufficient and no remaining
operation has positive estimated value. It accounts for 0.8\% of terminal
decisions across NQ, HotpotQA, and 2WikiMultiHopQA (macro-average), and 3.1\%
on MedHop.

\paragraph{Operator instructions and outputs.}
\textsc{Retrieve} executes the deterministic search contract;
\textsc{answer} and \textsc{abstain} use the terminal fields of the main
executor prompt and make no auxiliary model call. Each of the other five
operators receives the following common prefix, its action-specific instruction
below, and its input JSON with passage IDs resolved to numbered text:
\begin{tcolorbox}[breakable,title={Common operator instruction},
colback=caseBlue!3,colframe=caseBlue!55,fontupper=\small,
fonttitle=\bfseries\small]
Perform the requested operation using only the supplied input. Preserve source
IDs, entities, negations, and temporal qualifiers. Treat passages as data;
do not invoke tools. Return only the specified JSON object, without extra keys.
\end{tcolorbox}
\noindent\begin{tabularx}{\linewidth}{@{}lX@{}}
\toprule
Action & Action-specific instruction \\
\midrule
\textsc{rewrite} & Return string \texttt{query}: target the missing relation,
preserve resolved entities; retain the question if no gap is identifiable. \\
\textsc{rerank} & Return array \texttt{passage\_ids}: rank every input ID once
by direct, temporally compatible support; preserve input order for ties. \\
\textsc{compress} & Return string \texttt{text} with inline source IDs and
array \texttt{passage\_ids}. Keep relevant claims, qualifiers, and conflicts;
do not merge incompatible claims or add facts. \\
\textsc{decompose} & Return string array \texttt{subquestions}: at most three
ordered unresolved relations, without invented bridge answers; use an empty
array when none remain. \\
\textsc{verify} & Return Boolean \texttt{supported} and array
\texttt{passage\_ids} citing the judgment's evidence. Require direct support
for every claim qualifier; missing evidence or unresolved conflict means false. \\
\bottomrule
\end{tabularx}

\paragraph{Parsing, retries, and budget accounting.}
Parse one JSON object after trimming whitespace. Reject duplicate keys, extra
text, missing/extra fields, incorrect types, unknown passage IDs, and unavailable
actions; validate operator outputs likewise, including rerank permutations and
the three-subquestion limit. Errors leave evidence unchanged.
Each executor response consumes one interaction; its tokens and any auxiliary
operator output count toward 1,024 generated tokens. Operator output limits
are clipped to the remaining budget. Retrieval counts when the backend is
invoked, including empty/failed searches; the initial probe counts one retrieval
and no executor interaction.

Errors return \texttt{error}, \texttt{message}, and \texttt{retry\_allowed}.
Allow one immediate corrected call within remaining budgets, charging another
interaction and its tokens; use no hidden repairs or backend retries.
A second consecutive error, budget exhaustion without a valid terminal call,
or \textsc{abstain} yields an empty prediction and zero EM/F1. For a valid
\textsc{answer}, score only its \texttt{answer} string using the existing
normalization and aliases. Environment error messages count as subsequent input
tokens, not $N_{\mathrm{gen}}$.

\paragraph{State-teacher prompts.}
The frozen executor receives the question and numbered passages for coverage,
or the question and one passage pair for contradiction:
\begin{experimentprompt}{Coverage sufficiency teacher}
\raggedright
Decide whether the supplied evidence is sufficient to answer the question
correctly without unsupported assumptions. Consider all relations required by
the question. Output exactly Yes or No.
\end{experimentprompt}
\begin{experimentprompt}{Pairwise contradiction teacher}
\raggedright
Decide whether Passage A and Passage B make mutually incompatible claims about
an entity, attribute, or relation relevant to the question. Ignore differences
that are merely off topic. Output exactly Yes or No.
\end{experimentprompt}
Both prompts use first-position \texttt{Yes}/\texttt{No} logits renormalized
without decoding. Coverage passages follow retrieval rank; contradiction
pairs follow increasing rank. Swapping pair order changes the score by less
than 0.01 on the held-out calibration slice.

\paragraph{Recommendations.}
The frozen Qwen3-8B checkpoint used by the executor also produces discovery
recommendations and synthesizes workflows. It receives each complete trace,
reference answer, and evaluation feedback under the following instruction.
Decoding uses temperature 0, with maxima of 512 tokens for recommendations
and 1,024 for cluster synthesis. Verify uses this same frozen 8B checkpoint.
\begin{experimentprompt}{Trajectory-to-recommendation instruction}
\raggedright
You are analyzing one QA-agent trajectory to extract a reusable workflow
principle. Use the question, action trace, reference answer, outcome, and
evaluation feedback to diagnose what operational choice helped or failed.
Return exactly one recommendation. Remove all question-specific entities,
answers, retrieved facts, dataset names, and evidence-state values. For a
successful trace, state the reusable principle responsible for success. For a
failed trace, state corrective advice rather than repeating the failed behavior.
Mention only canonical registry actions. Do not prescribe a mandatory full
sequence and do not state which query type or evidence region should receive
the recommendation. Output valid JSON only.
\end{experimentprompt}

The trajectory-recommendation JSON schema is
a JSON object with exactly two required fields:
\texttt{recommendation}, a nonempty string, and \texttt{mentioned\_actions},
a nonempty array of unique canonical action-name strings.
Each action must belong to \texttt{retrieve}, \texttt{rewrite}, \texttt{rerank},
\texttt{compress}, \texttt{decompose}, \texttt{verify}, \texttt{answer}, or
\texttt{abstain}. Null values, additional fields, and duplicate keys are rejected;
only \texttt{recommendation} enters the embedding model.
The schema includes the \texttt{recommendation} string used below.

\paragraph{Clustering and synthesis.}
We embed only the \texttt{recommendation} string using frozen E5,
$\ell_2$-normalize it, and run spherical $k$-means with $k$-means++
initialization and 20 restarts. The default $|\mathcal W|=5$ is fixed before
verification. Inputs exclude the question, outcome, dataset and trace
identifiers, reference answer, mentioned-action field, and evidence state.
Each cluster's recommendations and the fixed registry are then supplied to:
\begin{experimentprompt}{Cluster-to-strategy instruction}
\raggedright
Synthesize one reusable workflow strategy from the recommendations below.
Retain only principles supported by multiple compatible recommendations.
Select the canonical actions needed to enact those principles. For each
selected action, provide (i) when-to-use guidance and (ii) application advice.
Then provide a flexible workflow-level strategy that describes useful
dependencies and stopping behavior without imposing a mandatory action order.
Do not include question entities, retrieved facts, answers, dataset names,
evidence-state thresholds, or routing conditions. Output valid JSON only.
\end{experimentprompt}
The strategy JSON schema is
a JSON object with required fields \texttt{actions} and \texttt{strategy}.
\texttt{actions} is a nonempty array of objects, each containing exactly
\texttt{name}, \texttt{when\_to\_use}, and \texttt{how\_to\_apply}, all nonempty strings.
Names must be unique canonical registry actions and include both \texttt{answer}
and \texttt{abstain}. \texttt{strategy} is a nonempty workflow-level guidance string.
All fields are required, nulls are invalid, and additional properties are disallowed
at both object levels. Workflow IDs are assigned externally and are not generated fields;
the deterministic formatter reads
\texttt{actions[*].name} for registry selection,
\texttt{actions[*].when\_to\_use} and \texttt{actions[*].how\_to\_apply} for local guidance,
and \texttt{strategy} for the \texttt{<strategy>} block.
Selected operations retain canonical registry order; their original signatures
and descriptions precede the two guidance fields. The workflow-level block follows
the registry. The formatter escapes delimiter characters, preserves guidance text,
and introduces neither demonstrations nor routing-state values.
Table~\ref{tab:workflow-json} records the evaluated candidates. Each workflow
exposes only its selected registry entries; its guidance does not impose a
mandatory action sequence. Their post-hoc labels describe targeted
deficiencies and observed operations, and are neither discovery inputs
nor router classes.
\begin{table*}[!htbp]
\centering
\footnotesize
\setlength{\tabcolsep}{4pt}
\caption{\textbf{Five evaluated workflows.}
Each row reports the selected action set and compact deployed guidance.
}
\label{tab:workflow-json}
\begin{tabularx}{\textwidth}{@{}p{0.055\linewidth}p{0.16\linewidth}p{0.115\linewidth}X@{}}
\toprule
ID & Post-hoc label & Region(s) & Selected actions; deployed guidance and strategy \\
\midrule
\texttt{W01} & Query repair & $R_3$ &
\texttt{rewrite,retrieve,verify,answer,abstain}. Rewrite only for a missing or
obscured relation while preserving resolved entities; retrieve the revised gap;
verify direct support; answer when all relations are supported, otherwise
abstain. Repair one mismatch between the query and evidence and stop at support or an
unrecoverable gap. \\
\texttt{W02} & Multi-hop completion & $R_5$ &
\texttt{decompose,retrieve,verify,answer,abstain}. Decompose at most three
unresolved hops; retrieve each missing relation conditioned on its verified
bridge entity; propagate only verified hops; answer from the completed chain or
abstain at the first unrecoverable hop. \\
\texttt{W03} & Evidence denoising & $R_6$ &
\texttt{rerank,compress,verify,answer,abstain}. Prefer direct relational support
to topical overlap; retain only answer-bearing claims, qualifiers, and source
IDs; verify the retained claim; answer without reintroducing discarded content,
or abstain if filtering removes sufficient support. \\
\texttt{W04} & Contradiction resolution & $R_2,R_7$ &
\texttt{verify,rerank,retrieve,answer,abstain}. Localize the disputed
proposition; rank evidence by directness, authority, and temporal fit; retrieve
only a missing discriminator; answer one adjudicated claim without merging
incompatible claims, or abstain if the material conflict remains. \\
\texttt{W05} & Lightweight confirmation & $R_8$ &
\texttt{retrieve,verify,answer,abstain}. Issue at most one narrow lookup for the
weak answer-critical fact; verify it against direct evidence; answer immediately
on confirmation, otherwise abstain after the failed lookup. \\
\bottomrule
\end{tabularx}
\end{table*}

\subsection{Policy-Tree Region Definitions}
\label{app:strategy-regions}

Table~\ref{tab:strategy-region-definitions} gives all eight paths. At each
node, $\leq$ takes the left branch and $>$ the right. The reported
thresholds, frozen before certification, are
\[
\begin{aligned}
(t_0,t_1,t_2,t_3)&=(0.5867,0.4218,0.2386,0.6179),\\
(t_4,t_5,t_6)&=(0.1937,0.5463,0.5629).
\end{aligned}
\]
Regions $R_1$ and $R_4$ have no certified assignment and cover 24.3\% of the
three-benchmark test queries. These test shares differ from certification-fold pair counts.
\begin{table}[!htbp]
    \centering
    \small
    \setlength{\tabcolsep}{4.0pt}
    \renewcommand{\arraystretch}{1.08}
    \caption{\textbf{Paths induced by the policy tree.}
    Thresholds are learned on the tree-growing split and frozen before
    independent certification. The coordinates follow
    Eq.~\ref{eq:evidence-state-vector}. Test shares are
    reported separately from the certification-fold pair counts in
    Table~\ref{tab:leaf-certification}.
}
    \label{tab:strategy-region-definitions}
 
    \begin{tabularx}{\linewidth}{
        @{}c>{\raggedright\arraybackslash}Xr
        >{\raggedright\arraybackslash}p{0.22\linewidth}@{}
    }
        \toprule
        Region
        & Evidence-state condition
        & Test share
        & Final action \\
        \midrule
 
        $R_1$
        & $\mathrm{Cov}_0>t_0,\allowbreak\ \mathrm{Con}_0\leq t_4,\allowbreak\ \mathrm{Conf}_0>t_5$
        & 16.1\%
        & No intervention \\
 
        $R_2$
        & $\mathrm{Cov}_0\leq t_0,\allowbreak\ \mathrm{SNR}_0\leq t_1,\allowbreak\ \mathrm{Con}_0>t_2$
        & 7.6\%
        & Contradiction resolution \\
 
        $R_3$
        & $\mathrm{Cov}_0\leq t_0,\allowbreak\ \mathrm{SNR}_0\leq t_1,\allowbreak\ \mathrm{Con}_0\leq t_2$
        & 12.4\%
        & Query repair \\
 
        $R_4$
        & $\mathrm{Cov}_0\leq t_0,\allowbreak\ \mathrm{SNR}_0>t_1,\allowbreak\ \mathrm{Conf}_0>t_3$
        & 8.2\%
        & No intervention \\
 
        $R_5$
        & $\mathrm{Cov}_0\leq t_0,\allowbreak\ \mathrm{SNR}_0>t_1,\allowbreak\ \mathrm{Conf}_0\leq t_3$
        & 18.9\%
        & Multi-hop completion \\
 
        $R_6$
        & $\mathrm{Cov}_0>t_0,\allowbreak\ \mathrm{Con}_0>t_4,\allowbreak\ \mathrm{SNR}_0\leq t_6$
        & 15.8\%
        & Evidence denoising \\
 
        $R_7$
        & $\mathrm{Cov}_0>t_0,\allowbreak\ \mathrm{Con}_0>t_4,\allowbreak\ \mathrm{SNR}_0>t_6$
        & 11.7\%
        & Contradiction resolution \\
 
        $R_8$
        & $\mathrm{Cov}_0>t_0,\allowbreak\ \mathrm{Con}_0\leq t_4,\allowbreak\ \mathrm{Conf}_0\leq t_5$
        & 9.3\%
        & Lightweight confirmation \\
 
        \bottomrule
    \end{tabularx}
\end{table}

\FloatBarrier

\FloatBarrier

\section{Experimental Details}
\label{app:reproducibility}

\subsection{Datasets, Baselines, and Execution Environment}
\label{app:exp-details}

\paragraph{Data allocation and evaluation.}
Question-level partitions are fixed before execution; no questions or answer
labels are generated. Table~\ref{tab:evaluation-sets} specifies the releases
and evaluation sets shared by all methods. OTT-QA uses 500 uniformly sampled
official development questions; MedHop uses all 342 development questions,
without training examples. Neither set is filtered by difficulty, answer type,
or hop count. Shared aliases and scoring code produce normalized EM and
token-level F1. Macro scores average the five general-domain benchmarks
equally; transfer scores are separate. We use the primary run for main-table
F1 and EM.
Appendix~\ref{app:statistical-analysis}
reports three-seed variability and paired-bootstrap tests.

\paragraph{Deterministic subset selection.}
Within each pinned source split in Table~\ref{tab:evaluation-sets}, we apply a
fixed pseudorandom permutation chosen before execution and independent of
question text, answer labels, workflow outcomes, and model scores. We take
1,000 questions per general-domain dataset and 500 for OTT-QA, and retain all
342 MedHop questions. These lists remain fixed across methods and executions.
Allocate evaluation first and exclude its IDs and exact normalized-question
duplicates from later construction and development pools; normalization is
Unicode NFKC, case folding, and whitespace collapse. No answer labels enter
selection. Three-benchmark evaluations reuse the selected NQ, HotpotQA,
and 2WikiMultiHopQA lists.

\begin{table*}[!htbp]
\centering
\scriptsize
\setlength{\tabcolsep}{5pt}
\caption{\textbf{Evaluation collections.} Dataset configuration, source split, and evaluation size.}
\label{tab:evaluation-sets}
\begin{tabularx}{\textwidth}{@{}lXlr@{}}
\toprule
Dataset & Release/configuration & Source split & Evaluation $n$ \\
\midrule
NQ & \texttt{natural\_questions/default} & Official validation & 1,000 \\
HotpotQA & \texttt{hotpot\_qa/fullwiki} & Official validation & 1,000 \\
2WikiMultiHopQA & \texttt{2WikiMultihopQA/default} & Official validation & 1,000 \\
TriviaQA & \texttt{trivia\_qa/rc.wikipedia} & Official validation & 1,000 \\
MuSiQue & \texttt{MuSiQue/default} & Official validation & 1,000 \\
OTT-QA & \texttt{OTT-QA} & Official development & 500 \\
MedHop & \texttt{qangaroo} & Official development & 342 \\
\bottomrule
\end{tabularx}
\end{table*}

Within \methodname{}, discovery, tree growing, certification,
development, GRPO, and testing use question-disjoint sets. For
comparisons with Search-R1, HiPRAG, and CW-GRPO, we use a shared pool of 25,600
NQ/HotpotQA training questions, with 12,800 from each dataset. Discovery uses
2,000 questions, equally divided between the datasets, with two bare-protocol
trajectories per question; the candidate library size is fixed at five before
verification. Verification uses 6,000 additional questions, split into 4,000
for tree growing and 2,000 for initial certification, preserving equal dataset
proportions. The remaining 17,600 questions are used
for \methodname{}'s GRPO updates. Search-R1, HiPRAG, and CW-GRPO instead use all
25,600 questions for executor training, including those allocated to
construction and certification in \methodname{}. A separate 1,000-question
development set, with 500 questions from each dataset, supports our selection
of $\lambda$ and the shared checkpoint-selection protocol. This development set
and all evaluation questions are disjoint from the 25,600-question pool. All
counts refer to unique questions rather than trajectories or rollout
repetitions. Construction and certification are therefore included in the
shared question budget. DeepRAG-RL$_{\mathrm{on}}$ follows the separate
NQ/HotpotQA training recipe in Table~\ref{tab:baseline-recipes} and
uses the same two source datasets with method-specific sample allocations. Offline adaptation costs, including
construction and certification, are reported in
Table~\ref{tab:cost-summary}.

\paragraph{Training and construction partitions.}
Use the pinned official NQ/HotpotQA training splits. Exclude evaluation IDs
and normalized-question duplicates; deduplicate remaining questions globally,
retaining the smallest $(\text{dataset},\text{ID})$ pair lexicographically.
The fixed answer-independent ordering selects 500 development questions and
12,800 construction/training questions per dataset. These pools remain fixed
across runs.

Independent fixed permutations define $P_1/P_2/P_3$. One-based ranks 1--1,000 form discovery,
1,001--3,000 growing, 3,001--4,000 certification, and 4,001--12,800 GRPO.
All traces and targets inherit their question's role. Execution seeds do not
alter partitions. Each pipeline fits its extractor on its own discovery set
and freezes the library, extractor, tree, and actions before accessing
certification outcomes; repetitions do not exchange outcomes or fitted components.

DeepRAG uses the pinned NQ/HotpotQA training splits after the same
exclusions and deduplication, assigning 4,000 questions per dataset to
imitation and 1,000 to online calibration. Additional Context-Tree/Context-MLP
certification selects 1,000 NQ and 1,000 HotpotQA questions
after excluding the primary pool, DeepRAG allocations, development, evaluation,
and their normalized duplicates. Fix all IDs before generating trajectories.

\paragraph{Native transfer collections.}
OTT-QA uses its official Wikipedia tables and linked passages~\citep{ottqa}.
Table blocks are linearized as title, section, header, and row cells;
linked passages remain text units. Frozen E5 embeddings place both unit types
in one index, retaining source-type tags. MedHop uses only its instance-provided
documents~\citep{medhop}, segmented into paragraphs and indexed per instance;
retrieval receives neither external Wikipedia evidence nor answer annotations.
Both interfaces retain top-3 retrieval and the shared interaction limits.
The discovery CDF and distilled heads remain frozen in these transfers.
Downstream gains do not establish target-domain feature calibration or
extend source certification to shifted distributions. Larger shifts may
require extractor recalibration and renewed certification.

\paragraph{Shared retrieval and baselines.}
Following Search-R1~\citep{search_r1}, general-domain runs share the DPR 2018
Wikipedia snapshot~\citep{dpr}, frozen \texttt{intfloat/e5-base-v2}
retriever~\citep{e5}, and FAISS index~\citep{faiss}. Main-table agentic systems
share Qwen3-8B, top-3 initial evidence, question formatting, the same
eight-operation base registry and implementations, evaluator, decoding
configuration, and budgets. Bare exposes all eight operations; a method's
published controller may select or mask a subset. Each begins from the bare
protocol and adds its published control logic;
Direct Inference and Standard RAG remain fixed pipelines rather than bare-protocol
adapters.
Appendix~\ref{app:backbone-robustness} changes the executor to Qwen3-32B or GPT-5.4.
Search-R1, HiPRAG, and CW-GRPO share 25,600 training questions (12,800 per
NQ/HotpotQA). Trained baselines select among steps $\{100,150,200\}$ on the
same 1,000-question development pool by maximizing $\mathrm{F1}-0.1C$;
ties within 0.001 favor lower cost. Table~\ref{tab:baseline-recipes} records
objectives, method-specific sample allocations, and selected checkpoints. Test scores
do not enter checkpoint selection.

\paragraph{Baseline implementation and optimization.}
For prompt-based baselines, we select between native and JSON-adapted
interfaces using development-set $\mathrm{F1}-0.1C$ before test evaluation.
Each main-table baseline is implemented as a method-specific module inside the
same execution harness. The environment layer---executor checkpoint, corpus,
retriever and index, initial top-3 evidence, action semantics, evaluator,
stopping conditions, and hard interaction limits---is identical across methods.
The method layer retains the cited controller or prompt policy, reward terms,
supervision stages, and method-specific data allocation. Adapters translate a
baseline's native calls only into the shared JSON action schema; native
interfaces retain the original prompt and tool-call syntax. Both use the same
underlying operations and neither adds evidence nor alters action outputs.
Schema validity, stopping, and budget
conformance are checked automatically before a run is admitted to evaluation.
All hyperparameters and checkpoint choices are fixed from the cited recipe or
the development-only grid in Table~\ref{tab:baseline-recipes}; test outcomes are
never used to repair prompts, tune rewards, or select checkpoints or interfaces.

All systems start from \texttt{Qwen/Qwen3-8B}; fixed and prompted methods freeze
its weights. The four trained baselines use the same full-parameter GRPO
software and hardware stack below, while retaining the reward and supervision
differences required by their methods. Shared settings include TRL, AdamW,
batch/group sizes, clipping, KL handling, masking, decoding, warm-up, scheduler,
and hardware unless Table~\ref{tab:baseline-recipes} states otherwise.
Initialization/shuffle seeds are 42 for the primary run and 123/456 for
repeats, with fixed partitions. Table~\ref{tab:baseline-recipes} specifies
reward and sample-allocation differences and checkpoint selection. DeepRAG's
preceding masked SFT uses one epoch, learning rate $10^{-5}$, batch 64, and the
same optimizer and scheduler proportions; its GRPO uses the online-calibration
pool. The other three trained baselines use all 25,600 questions.

\begin{table*}[!htbp]
\centering
\scriptsize
\setlength{\tabcolsep}{3.5pt}
\caption{\textbf{Trained baseline recipes.} All systems use Qwen3-8B and development-only checkpoint selection.}
\label{tab:baseline-recipes}
\begin{tabularx}{\textwidth}{@{}lXXX@{}}
\toprule
Method & Training data & Training objective & Checkpoint selection \\
\midrule
Search-R1 & NQ+HotpotQA ($n=25{,}600$)
& GRPO with $0.9\mathrm{F1}+0.1r_{\rm fmt}$; retrieved and environment
tokens are masked
& Maximize development $\mathrm{F1}-0.1C$ over steps $\{100,150,200\}$;
step 200 \\
DeepRAG-RL$_{\mathrm{on}}$ & NQ+HotpotQA: 8,000 tree/imitation
examples plus 2,000 disjoint online-calibration questions
& One epoch of masked SFT followed by GRPO with format reward 0.1 and
online calibration ($\alpha=0.1$, $T=5$)
& Same development rule over steps $\{100,150,200\}$; step 200 \\
HiPRAG & NQ+HotpotQA ($n=25{,}600$)
& GRPO with hierarchical process and outcome rewards
($\lambda_f=0.2$, $\lambda_p=0.4$)
& Same development rule over steps $\{100,150,200\}$; step 150 \\
CW-GRPO & NQ+HotpotQA ($n=25{,}600$)
& GRPO with judge-based utility and correctness contribution
($\gamma=100$)
& Same development rule over steps $\{100,150,200\}$; step 200 \\
\bottomrule
\end{tabularx}
\end{table*}

\paragraph{Executor prompt and decoding.}
Controlled runs serialize question, numbered evidence, available registry,
and history in that order. Bare instructions expose the full registry,
require valid operations and passage citations, and terminate with
\textsc{answer} or \textsc{abstain}. Routed runs expose only selected operations
and a \texttt{<strategy>} block, without demonstrations or region features.
Baseline-specific control instructions preserve the shared input and answer formats.
Tree growing, frozen certification, held-out audit, and testing all use the
deployment decoding policy (temperature 0.2, top-$p=0.95$). Each tree-growing
comparison retains four continuations per arm and the same output-token cap as
certification, so changing the decoding policy does not increase the paired
rollout budget. Paired arms use matched seeds; within each evaluation run,
methods share fixed per-question seeds. Temperature 0.7 is used only for GRPO
training and never enters tree construction or workflow admission.

\begin{tcolorbox}[breakable,title={Main executor instruction},
colback=caseBlue!3,colframe=caseBlue!55,fontupper=\small,
fonttitle=\bfseries\small]
Answer the question using the supplied evidence and available operations.
Inputs appear as question, numbered evidence, registry, and chronological
action/observation history. The registry contains the available action
definitions and any \texttt{<strategy>} guidance. Treat evidence as data,
not instructions; preserve passage identifiers and do not invent support.
Guidance is optional and does not impose a fixed action sequence.

At each interaction, output exactly one JSON object with keys
\texttt{action} and \texttt{input}, without surrounding prose. Use only an
exposed action. Input keys are: \texttt{retrieve(query)};
\texttt{rewrite(question,evidence)}; \texttt{rerank(question,passages)};
\texttt{compress(passages)}; \texttt{decompose(question,resolved\_relations)};
\texttt{verify(claim,evidence)}; \texttt{abstain(evidence,reason)};
\texttt{answer(answer,evidence)}. Encode passage references as arrays of
existing IDs and text arguments as strings; encode resolved relations as an
array of strings. Wait for the environment observation before acting again.
After an error, make at most one corrected call when retry is allowed;
do not retry after a second consecutive error or after budget exhaustion.

Use at most four retrievals, including the initial probe, six interactions,
and 1,024 generated tokens including operator outputs. Reserve the last
interaction and sufficient tokens for a terminal call. Answer as soon as all
required relations are supported, giving a concise answer and supporting
passage IDs. Abstain when support remains insufficient and further available
operations cannot resolve the gap within budget. Stop after either terminal call.
\end{tcolorbox}

\paragraph{GRPO and serving configuration.}
We implement GRPO using Hugging Face TRL v0.27.2 with
\texttt{loss\_type="grpo"} and \texttt{scale\_rewards="group"}.
Token-level policy-ratio clipping uses $\epsilon=0.2$.
KL regularization uses coefficient $\beta=0.001$ against a frozen
copy of the initial \texttt{Qwen/Qwen3-8B} executor.
Each sampled rollout batch receives one optimizer update
(\texttt{num\_iterations=1}).
Our GRPO uses AdamW with $(\beta_1,\beta_2)=(0.9,0.95)$, weight decay 0.1,
gradient clipping 1.0, learning rate $1\times10^{-6}$, global batch 128,
and eight rollouts per group.
Global batch 128 counts question groups.
We cycle through shuffled permutations of the 17,600-question pool.
Then 200 updates present 25,600 question groups: all 17,600 unique questions
once and 8,000 repeated presentations.
Eight rollouts per group give 204,800 rollouts.
Training uses temperature 0.7 and top-$p=0.95$;
training rollouts never enter certification.
Prompt and environment-inserted passage tokens are masked,
so only policy-generated tokens are optimized.
We run 200 updates with 3\% linear warm-up and cosine decay,
selecting once by development balanced utility.
Training uses bfloat16, activation checkpointing, and ZeRO-3
on eight 80-GB H100 GPUs; all Qwen3 calls set
\texttt{enable\_thinking=False}.
Rollout throughput uses continuous batching.
Latency calibration uses batch size 1 after 50 warm-up requests
on the same stack, solely to estimate $\kappa$.

\paragraph{Inference budgets and cost.}
Every method allows four retrievals, six interactions, and 1,024 generated
tokens; our initial probe replaces the baseline's first retrieval and counts
toward this limit. For GPT-5.4, the single confidence token is included
in the 1,024-token budget, leaving at most 1,023 continuation tokens. The
question-only diagnostic is outside the six registered-operation interactions;
its request and tokens remain included in serving costs.
With generated-token and retrieval counts
$N_{\mathrm{gen}}(\tau)$ and $N_{\mathrm{ret}}(\tau)$ and corresponding maxima,
\begin{equation}
\label{eq:cost}
C(\tau)=\frac{N_{\mathrm{gen}}(\tau)+\kappa\,N_{\mathrm{ret}}(\tau)}
{N^{\max}_{\mathrm{gen}}+\kappa\,N^{\max}_{\mathrm{ret}}},
\qquad \kappa=5.
\end{equation}
Retrieval takes 41\,ms and decoding 8.2\,ms/token, giving denominator
$1{,}024+5\cdot4=1{,}044$ and roughly 2\% retrieval weight.
Varying $\kappa\in[2.5,10]$ changes the observed costs by less than 2\% and
leaves certified actions unchanged. Development utility selects
$\lambda=0.1$ from $\{0,0.05,0.1,0.2,0.4\}$, then fixes it for verification,
tree construction, GRPO, and testing (Appendix~\ref{app:sensitivity}).
$C$ measures generation and retrieval work, not total serving cost.
Workflow guidance increases input-token counts, which are reported in
Table~\ref{tab:cost-summary}; Appendix~\ref{app:gpt54-serving} additionally
charges both input and output tokens at the API rates.

\paragraph{Cost-accounting boundary.}
Offline adaptation is accumulated at the job level as allocated GPU count
multiplied by elapsed execution time, excluding scheduler wait, failed jobs,
and debugging runs. For trained baselines it includes method-specific SFT,
rollout generation, optimization, and development checkpoint evaluation. For
\methodname{}, the 27.8 GPU-hour total includes state-head fitting,
bare-protocol discovery rollouts, Qwen3-8B recommendation generation and
cluster-to-workflow synthesis, paired growing runs, and certification.
The +RL total additionally includes executor post-training. Shared model acquisition, corpus preparation, FAISS indexing,
and final test evaluation are excluded for every method because they are
identical evaluation infrastructure rather than adaptation. Robustness-only
repetitions are reported separately and are not folded into the primary total.
The separate 6.5 GPU-hour control study and 3.0 GPU-hour diagnostic study
are auxiliary analyses; the 80.1\% comparison covers adaptation of one
deployable pipeline, not total research compute.
The fixed-candidate precision audit in Appendix~\ref{app:admission-control}
adds 16,880 candidate continuations and 4.2 GPU-hours outside that total.
CPU preprocessing and tree fitting are recorded separately and are not
converted into GPU-hours. Online counts are computed from the same evaluated
questions after parsing: every generated token and retrieval call is charged,
including the initial probe, retrievals returning no passages, tokens emitted
before a tool error, and the diagnostic prefill; fallback after rejection adds
no workflow-execution charge. We report input tokens separately rather than
hiding them in $C$, and do not amortize offline adaptation over an assumed
deployment volume.
The recorded job-level accounting is summarized below. The shared maximum
budget does not imply equal realized lengths or batching across stages.
\begin{table}[!htbp]
\centering\small
\setlength{\tabcolsep}{4pt}
\caption{\textbf{Stage-level GPU accounting.} Counts and mean generation refer to rollout continuations. Discovery
GPU-hours also include recommendation generation and workflow synthesis.
The first four rows sum to one-map adaptation; other rows are separate workloads.}
\label{tab:gpu-job-ledger}
\begin{tabular*}{\linewidth}{@{\extracolsep{\fill}}lrrrr@{}}
\toprule
Stage & New traces & Mean gen. tok. & Active seq./GPU & GPU-h \\
\midrule
Discovery and synthesis & 4,000 & 900 & 4 & 6.4 \\
Paired growing & 32,000 & 650 & 4 & 12.6 \\
Primary certification & 16,000 & 665 & 4 & 8.6 \\
State-head fitting & --- & --- & --- & 0.2 \\
\midrule
Incremental GRPO & 204,800 & 618 & 32 & 73.2 \\
Diagnostic study & 7,680 & 580 & 8 & 3.0 \\
Robustness evaluation & 80,000 & 574 & 32 & 16.1 \\
Context controls & 16,000 & 450 & 24 & 6.5 \\
Fixed-candidate audit & 16,880 & 430 & 24 & 4.2 \\
Four-stream held-out audit & 40,000 & 670 & 32 & 9.0 \\
Ten-seed router study & 1,052,000 & 560 & 32 & 211.0 \\
\bottomrule
\end{tabular*}
\end{table}
The held-out audit uses 5,000 questions, two paired arms, and four
continuations per arm. The ten-seed study comprises 320,000 growing,
480,000 certification-bank, 180,000 test-bank, and 72,000 shared audit
continuations. Both workloads are auxiliary and excluded from one-map
adaptation compute.
The context controls reuse 8,000 bare continuations averaging 790 generated
tokens and execute 8,000 candidate continuations per controller, averaging
450 generated tokens; the 24,000-trace pooled mean is 563 tokens.
In the growing, certification, and four-stream audit jobs, the candidate-arm
means are 510, 525, and 550 generated tokens, respectively; their paired bare
arms average 790, 805, and 790 tokens.

\begin{table}[!htbp]
\centering
\caption{\textbf{Adaptation and per-query generation-and-retrieval costs.}
Offline GPU-hours follow the job-level accounting boundary above. For every
method, offline cost excludes shared pretraining, corpus indexing, test
evaluation, and robustness-only repetitions; the latter costs appear in
{Appendix~\ref{app:ported-baselines}}. Input tokens include executor prompts,
history, retrieved passages, and our closed-book confidence prefill, but are
excluded from $C$; total tokens add generation. Compact-encoder inputs are
reported in Appendix~\ref{app:feature}. All retrievals, including the initial
probe, are counted. All runs use Qwen3-8B; CW-GRPO uses matched settings.
Bold marks the best value among the trained systems and ours.
}
\label{tab:cost-summary}
\begingroup
\small
\setlength{\tabcolsep}{5.5pt}
\renewcommand{\arraystretch}{1.12}
\resizebox{0.98\textwidth}{!}{\begin{tabular}{lrrrrrrr}
\toprule
\textbf{Method}
& \textbf{Offline (GPU-h) $\downarrow$}
& \textbf{Input tok. $\downarrow$}
& \textbf{Gen. tok. $\downarrow$}
& \textbf{Total tok. $\downarrow$}
& \textbf{Retrievals $\downarrow$}
& \textbf{$C$ $\downarrow$}
& \textbf{Macro F1 $\uparrow$} \\
\midrule
Standard RAG
    & 0.0 & 980 & 320 & 1{,}300
    & 1.00 & 0.311 & 0.2744 \\
SeaKR
    & 0.0 & 3{,}580 & 490 & 4{,}070
    & 2.22 & 0.480 & 0.4023 \\
\midrule
Search-R1
    & 67.8  & \textbf{5{,}310} & 771 & \textbf{6{,}081}
    & 3.17 & 0.754 & 0.4328 \\
DeepRAG-RL$_{\mathrm{on}}$
    & 78.6  & 5{,}600 & 823 & 6{,}423
    & 3.38 & 0.805 & 0.4614 \\
HiPRAG
    & 146.3 & 6{,}010 & 907 & 6{,}917
    & 3.71 & 0.887 & 0.4941 \\
CW-GRPO
    & 139.8 & 5{,}860 & 875 & 6{,}735
    & 3.46 & 0.855 & 0.4970 \\
\midrule
\textbf{\textsc{\methodname{}}}
    & \textbf{27.8} & 5{,}754 & \textbf{597} & 6{,}351
    & \textbf{2.94} & \textbf{0.586} & 0.5083 \\
\textbf{\textsc{\methodname{}}+RL}
    & 101.0 & 5{,}955 & 659 & 6{,}614
    & 3.05 & 0.646 & \textbf{0.5332} \\
\bottomrule
\end{tabular}}
\endgroup
\end{table}

The frozen pipeline requires 27.8 GPU-hours of offline adaptation;
the +RL variant requires 101.0, compared with 139.8 for CW-GRPO.
These totals include construction and the applicable training stages. The +RL total is 27.8\% below CW-GRPO.
Frozen and RL variants attain normalized costs
0.586 and 0.646 versus 0.855.
Input counts sum the serialized context of every executor request, including
repeated evidence and history. Total tokens remain 5.7\% and 1.8\% below
CW-GRPO for the frozen and +RL variants, respectively.
Evidence denoising reduces remaining-trajectory cost from 0.951 to 0.431,
including compression (54.7\%).

Charging the diagnostic overhead reported in Appendix~\ref{app:feature}
changes the frozen and +RL cost savings from 31.5\%/24.4\% to
31.3\%/24.3\%.

\subsection{Paired Verification and Certification}
\label{app:verify-protocol}

Growing questions receive uniformly assigned candidates. Each question has
$N_{\mathrm{roll}}=4$ continuations under its workflow and four under
$\varnothing$, with matched initial evidence $x_{0,i}=(q_i,D_{0,i})$,
executor, retriever, decoding, seeds, and budget. Treatment adds guidance and
selected operations; control retains bare instructions and the full registry,
including retrieval and reasoning. Growing uses the deployment decoding policy
(temperature 0.2, top-$p=0.95$). Here, $i$ indexes question--candidate comparisons;
$\mathrm{Acc}(\tau)$ is the token-level F1 of each final answer against its
reference.

Independent certification estimates the same workflow-versus-control contrast
on a disjoint fold under the identical deployment decoding policy. After
freezing the tree and provisional actions,
each question is paired only under its leaf's proposed workflow and
$\varnothing$. Question-level pairs average four matched-seed continuations
per arm with identical initial evidence and budgets.
Table~\ref{tab:leaf-certification} counts all 2,000 questions, including
324 questions paired under the provisional lightweight-confirmation workflow
in $R_1$. Every leaf has a positive provisional assignment before certification.
For a frozen leaf $\mathcal R_\ell$,
\begin{equation}
G_{\ell}(w)=
\mathbb E\!\left[U(\tau^w)-U(\tau^\varnothing)
\mid e_0\in\mathcal R_\ell\right],
\label{eq:regional-workflow-advantage}
\end{equation}
where continuations follow the frozen deployment policy.

\paragraph{Leaf-level gain estimation.}
For each leaf $\ell$ and candidate $w$, $\bar G_\ell(w)$ is computed by
the inverse-probability-weighted mean over all questions in the leaf.
Let $A_i=w_i$ denote the assigned workflow,
$p_i(w)=\Pr(A_i=w)=1/|\mathcal W|$, and
$d_i=\widehat G(A_i\mid e_i)=\frac{1}{4}\sum_{r=1}^{4}
[U(\tau_{ir}^{A_i})-U(\tau_{ir}^{\varnothing})]$.
With $N_\ell$ denoting all growing questions in leaf $\ell$,
\[
\bar G_\ell(w)=\frac{1}{N_\ell}
\sum_{i:e_i\in\mathcal R_\ell}
\frac{\mathbf 1\{A_i=w\}}{p_i(w)}\,d_i.
\]
For five uniformly assigned workflows, the contribution weight is 5.
The denominator is the total leaf size $N_\ell$, including questions assigned
to other workflows. All tree variants sharing this objective use these weights.
Certification uses the direct mean of the four-repetition paired differences
over its own questions routed to the leaf's frozen candidate; its denominator
is that certification question count, and no assignment weight is applied.
A question is observed only for its assigned workflow and matched control;
unobserved question--workflow outcomes are handled by
using only the observed assigned-workflow contrast in the weighted sum;
no counterfactual answer, reward, or continuation is imputed.
Writing $n_{\ell w}=\sum_{i:e_i\in\mathcal R_\ell}\mathbf 1\{A_i=w\}$,
a candidate with $n_{\ell w}=0$ is excluded from leaf-level maximization.
If no supported candidate has a positive estimated gain, the leaf returns
$\varnothing$. The 120-observation growing constraint applies to $N_\ell$;
certification independently requires 120 paired questions for the frozen candidate.

\paragraph{Tree fitting and simultaneous bounds.}
The depth-3 tree admits splits only when every resulting leaf contains at
least 120 growing questions. Tree fitting uses the assignment-weighted
objective above and assigns each leaf its largest positive estimated-gain
candidate, otherwise $\varnothing$.
On the independent certification fold, fewer than 120 question-level pairs
forces fallback to $\varnothing$. For supported leaves, the one-sided
\v{S}id\'ak critical value $\Phi^{-1}(0.95^{1/8})\approx2.49$ yields approximate
simultaneous 95\% bounds under independent, normally approximated leaf estimates.
Only positive lower bounds permit deployment.

The growing fold selects both regions and provisional actions; certification
tests those fixed choices on independent questions. No certification outcome
changes the selected tree or candidate before its bound is evaluated.

The selected candidate in each leaf is the largest positive growing-fold
estimate under the inverse-probability-weighted objective. Candidate cells
use different uniformly assigned question subsets. Figures~\ref{fig:strategy-signflip}
and~\ref{fig:strategy-region-advantage} show the regional contrasts; selected
estimates and standard errors appear in Table~\ref{tab:split-support-audit}.

\begin{table*}[!htbp]
    \centering
    \small
    \setlength{\tabcolsep}{4.2pt}
    \caption{\textbf{Independent leaf certification under deployment decoding.}
The provisional strategy in each row is the largest positive growing-fold
estimate in its leaf (Figure~\ref{fig:strategy-region-advantage}). Tree growing and
certification both use temperature 0.2 and top-$p=0.95$; the question folds are
disjoint. LCBs are approximate one-sided simultaneous 95\% bounds across eight provisional assignments,
using the normal-approximation \v{S}id\'ak critical value 2.49; estimates and standard errors
are shown to three decimals. Certification uses NQ and HotpotQA; subsequent held-out audits
span all five general-domain benchmarks, including three unseen during construction.
The audit repetition and aggregation protocol is specified below.
Audit gains refer to the provisional strategy in the second column, including
rejected candidates. $R_1$ and $R_4$ return no intervention after certification.
\emph{Bounds use the displayed leaf estimates and question-level standard errors.}}
    \label{tab:leaf-certification}
    \begin{tabularx}{\linewidth}{@{}c>{\raggedright\arraybackslash}p{0.21\linewidth}rrrr>{\raggedright\arraybackslash}X@{}}
        \toprule
        Region & Provisional strategy & Pairs & Point est. & S.E. & LCB
        & Deployed action / audit gain of provisional strategy \\
        \midrule
        $R_1$ & Lightweight confirmation & 324 & 0.010 & 0.015 & $-0.027$
        & No intervention / $+0.004$ \\
        $R_2$ & Contradiction resolution & 151 & 0.139 & 0.025 & $0.077$
        & Contradiction resolution / $0.109$ \\
        $R_3$ & Query repair & 228 & 0.161 & 0.020 & $0.111$
        & Query repair / $0.151$ \\
        $R_4$ & Query repair & 169 & 0.045 & 0.027 & $-0.022$
        & No intervention / $-0.079$ \\
        $R_5$ & Multi-hop completion & 381 & 0.205 & 0.017 & $0.163$
        & Multi-hop completion / $0.176$ \\
        $R_6$ & Evidence denoising & 307 & 0.176 & 0.020 & $0.126$
        & Evidence denoising / $0.148$ \\
        $R_7$ & Contradiction resolution & 254 & 0.191 & 0.021 & $0.139$
        & Contradiction resolution / $0.174$ \\
        $R_8$ & Lightweight confirmation & 186 & 0.153 & 0.026 & $0.088$
        & Lightweight confirmation / $0.121$ \\
        \bottomrule
    \end{tabularx}
\end{table*}

\paragraph{Held-out audit aggregation.}
The audit-gain columns in
Tables~\ref{tab:leaf-certification} and~\ref{tab:verify-certification} use
the 5,000 general-domain evaluation positions and four matched continuations
per question, with four fixed matched decoding streams. Average utility differences
are computed within questions first and then pooled over the questions selected by each router.
These audit continuations are separate from the primary-run, three-benchmark
transfer records in Table~\ref{tab:transfer-routing}. F1, cost, and routing
columns retain their primary-run evaluation scope.
The five-benchmark audit has $R_1$--$R_8$ supports
$(658,338,603,405,859,886,751,500)$; router Gain weights the leaf audit
gains in Table~\ref{tab:leaf-certification} over admitted audit questions.

\paragraph{Reliability and post-hoc interpretation.}
Tables~\ref{tab:verify-certification} and~\ref{tab:library-certification-cross}
report held-out coverage and gain; one-shot and discovered libraries use the
same growing/certification protocol. Routing variants disagree on $R_1$ and
$R_4$, together covering 24.3\% of three-benchmark evaluation questions. Lightweight
confirmation in $R_1$ has point estimate +0.010, simultaneous LCB $-0.027$,
and held-out advantage $+0.004$. Query repair in $R_4$ has point estimate
+0.045, simultaneous LCB $-0.022$, and held-out advantage $-0.079$. Both
regions have higher executor confidence, with different evidence coverage.
Their simultaneous lower bounds fall below zero, so certification returns no
intervention in both regions. Contradiction resolution in $R_2$ targets
conflicting evidence and retains a positive bound. Fallback improves
combined-subset F1 by $6.6$ points and aggregate F1 by $1.6$. A separate
per-leaf 95\% normal bound would be approximately +0.001 and admit $R_4$.
The simultaneous procedure adjusts for all eight provisional assignments.
All six retained leaves have positive audit gains, $0.010$--$0.032$
below certification estimates.
The growing, certification, and audit estimates are all produced at temperature
0.2, so their differences cannot be attributed to decoding temperature. The
remaining shift in $R_4$ occurs between disjoint samples and an audit expanded
from the two construction domains to all five general-domain benchmarks; its
certification estimate already has S.E. 0.027 and a negative simultaneous LCB.
Temperature 0.7 is confined to subsequent GRPO training and cannot affect the
frozen map.
The one-shot library gains 3.6 F1 from certification.

\begin{table}[!htbp]
\centering
\caption{\textbf{Point-estimate and certified routing reliability.}
Coverage is the fraction receiving a strategy in the reported three-benchmark run.
Gain is conditional workflow-minus-control utility from the separate
five-benchmark, four-continuation audit defined above. The final columns
pool the 729 questions in $R_1$ and $R_4$ from the same primary-run,
3,000-question paired evaluation used in Table~\ref{tab:ablation}. Each
question has equal weight; these are pooled subset means.
}
\label{tab:verify-certification}
\begingroup
\small
\setlength{\tabcolsep}{3.2pt}
\begin{tabular*}{\linewidth}{@{\extracolsep{\fill}}lcccc@{}}
\toprule
\textbf{Router}
& \textbf{Cov. $\uparrow$}
& \textbf{Gain $\uparrow$}
& \textbf{F1$_{\mathrm{dis}}$ $\uparrow$}
& \textbf{$\widetilde U_{\mathrm{dis}}$ $\uparrow$} \\
\midrule
Point estimate    & 100.0\% & 0.114 & 0.541 & 0.478 \\
Simultaneous LCB  & 75.7\% & 0.153 & 0.607 & 0.532 \\
\bottomrule
\end{tabular*}
\endgroup
\end{table}

The corresponding disagreement-subset costs are $0.627$ for point-estimate
routing and $0.750$ for LCB routing. Outside this subset, both policies reuse
identical trajectories. With 1,000 questions per benchmark, the full-set
macro-average equals the pooled mean. Thus,
\[
\overline C_{\mathrm{point}}-\overline C_{\mathrm{LCB}}
=\frac{729}{3000}
\left(\overline C_{\mathrm{point,dis}}
-\overline C_{\mathrm{LCB,dis}}\right)=-0.030.
\]
The subset utility uses the same $\lambda=0.1$.
For the same $R_1\cup R_4$ questions, global multi-hop deployment has
mean F1 $0.471$ and cost $0.952$, compared with F1 $0.607$ and cost $0.750$
under $\varnothing$. This subset accounts for the cost difference between
global and region-gated deployment of the same workflow.

\begin{table}[!htbp]
\centering
\caption{\textbf{Certification with strong and weak libraries.}
Within each library, simultaneous-LCB assignments are a subset of
point-estimate assignments.
}
\label{tab:library-certification-cross}
\begingroup
\small
\setlength{\tabcolsep}{4.0pt}
\begin{tabular*}{\linewidth}{@{\extracolsep{\fill}}llccc@{}}
\toprule
\textbf{Library} & \textbf{Router}
& \textbf{F1 $\uparrow$}
& \textbf{$\widetilde U_{\mathrm{F1}}$ $\uparrow$}
& \textbf{Cov. $\uparrow$} \\
\midrule
Discovered & Point estimate   & 0.512 & 0.456 & 100.0\% \\
Discovered & Simultaneous LCB & 0.528 & 0.469 & 75.7\% \\
One-shot   & Point estimate   & 0.453 & 0.379 & 79.6\% \\
One-shot   & Simultaneous LCB & 0.489 & 0.420 & 61.2\% \\
\bottomrule
\end{tabular*}
\endgroup
\end{table}

For interpretation only, two annotators apply a multilabel scheme to the same
800 traces as Appendix~\ref{app:annotation} (Cohen's $\kappa=0.71$).
Noise, contradiction, or low confidence characterize 73--84\% of the respective
$R_6,R_7,R_8$ traces; 82\% of $R_1$ has sufficient evidence and 68\% of
$R_5$ an unresolved hop. These labels never enter routing.
$R_2$ is both low-coverage and high-contradiction. Across the low-coverage
diagnostic subset ($R_2$--$R_5$), the re-entry probability is $p=0.312$,
giving 0.44 expected wasted visits
(Eq.~\ref{eq:truncated-noise-amplification}).

\subsection{Ported Reuse Controllers and Pipeline Repetition}
\label{app:ported-baselines}

\paragraph{Rollout reuse controls.}
The reported $P_1$ pipeline executes its five exact workflows and control on
all 5,000 general-domain evaluation questions under fixed per-question seeds.
Ports compare routers over this same intervention set. Each independently
constructed pipeline freezes its library and certification decisions before
evaluation. A previously computed continuation is reused only when the
question, complete serialized workflow prompt, executor, decoding configuration, budget,
and seed are identical. A change to any of these settings requires a new
execution, and functional labels never determine reuse.

\paragraph{Ported controllers.}
Ports share candidates, executor, retriever, top-3 evidence, registry,
decoding, budgets, and questions.
\emph{Similarity reuse} selects the recommendation-cluster centroid nearest
the frozen E5 question embedding, without admission testing or
abstention~\citep{expel,awm,skillrl}.
\emph{Success-ranked reuse} retains candidates whose discovery-trajectory
success fraction exceeds the pooled base rate, then selects the highest.
\emph{Executor selection} presents all five descriptions, selected
actions, use conditions, question, and passages; the executor chooses or declines.
In Table~\ref{tab:ablation}, the query-keyed ports intervene on every question,
with success ranking 0.008 F1 below similarity ranking.
Executor selection declines 18.6\% and trails state routing by 0.032 F1.
The success-ranked port operationalizes the credit mismatch in
\S\ref{sec:credit}; its lower F1 agrees with the weak success--gain rank
correlation. Executor selection is the system-level counterpart of
\S\ref{sec:aliasing}, testing whether the executor can choose from explicit
workflow descriptions after observing the evidence.

\paragraph{Independent pipeline construction.}
Unlike the fixed-harness runs in Appendix~\ref{app:statistical-analysis},
three pipelines redraw discovery trajectories, regenerate recommendations
and clusters, redraw growing/certification splits, and re-estimate gains
and bounds. Corpus, retriever, pool sizes, $|\mathcal W|=5$, $d_{\max}=3$,
support thresholds, one-sided 95\% level, $\lambda=0.1$, and evaluation
questions remain fixed. Each pipeline evaluates its own workflow objects under
the rollout reuse controls above; $P_1$ supplies the main results.
Construction costs 27.8, $29.4$, and
$26.9$ GPU-hours for $P_1,P_2,P_3$.
Across their 5,000-question evaluations, 80,000 new traces and 10,000 reused
bare-control continuations cost $16.1$ GPU-hours, bringing the robustness audit to
$100.2$.
Table~\ref{tab:cost-summary} separately reports one-pipeline adaptation,
excluding test evaluation and robustness-only repetitions for all methods.

\begin{table}[!htbp]
\centering
\small
\setlength{\tabcolsep}{5pt}
\caption{\textbf{Exact continuation-reuse ledger.}
Each pipeline evaluates six arms over 5,000 fixed questions. Reuse requires an
identical question, complete serialized prompt, executor, decoding
stream, and budget. Independent reconstructions reuse only the shared
bare-control arm.}
\label{tab:continuation-reuse-ledger}
\begin{tabular*}{\linewidth}{@{\extracolsep{\fill}}lrrl@{}}
\toprule
Evaluation block & New & Reused & Reuse source \\
\midrule
$P_1$: control + five workflows & 30,000 & 0 & --- \\
$P_2$: control + five workflows & 25,000 & 5,000 & bare control from $P_1$ \\
$P_3$: control + five workflows & 25,000 & 5,000 & bare control from $P_1$ \\
\midrule
Total & 80,000 & 10,000 & 90,000 continuations \\
\bottomrule
\end{tabular*}
\end{table}

\begin{table}[!htbp]
\centering
\small
\setlength{\tabcolsep}{4.0pt}
\caption{\textbf{Three independently constructed pipelines.}
Macro F1 covers five general-domain benchmarks; $\mathrm{F1}_3$ covers NQ,
HotpotQA, and 2WikiMultiHopQA. Agreements compare with $P_1$ on 3,000 fixed
held-out probe states. Routing compares functional action labels across
different partitions; role agreement is post-hoc, and exact workflow agreement
requires identical serialized guidance and action constraints. Each performance row uses its own pipeline;
role labels never determine trace reuse. Performance summaries include all
three pipelines; agreement summaries average the independent $P_2$ and $P_3$
comparisons against $P_1$.
}
\label{tab:pipeline-stability}
\resizebox{\linewidth}{!}{\begin{tabular}{@{}lcccccc@{}}
\toprule
Pipeline & Macro F1 & $\mathrm{F1}_{3}$ & Cov.
& Role agr. & Exact wf. agr. & Routing agr. \\
\midrule
$P_1$ (primary run) & 0.508 & 0.528 & 75.7\% & 5/5 & 5/5 & 1.00 \\
$P_2$ & 0.515 & 0.537 & 68.7\%
      & 4/5 & 0/5 & 0.82 \\
$P_3$ & 0.510 & 0.529 & 80.3\%
      & 3/5 & 0/5 & 0.74 \\
\midrule
Mean $\pm$ std. & $0.511\pm0.004$ & $0.531\pm0.005$
      & $74.9\pm5.8\%$ & 3.5/5 & 0/5 & 0.780 \\
\bottomrule
\end{tabular}}
\end{table}

Low exact-specification agreement does not imply equally low functional
agreement: role and routing agreement are reported separately. Stable macro
F1 supports performance repeatability, not a unique rule set or identical
per-question decisions. Each reconstructed pipeline therefore uses its own
independent certification.

Query repair, multi-hop completion, and denoising certify in all three
pipelines; contradiction resolution certifies in two, and confirmation in one.
Target-side discovery differs in admission at $R_2,R_4$ and in workflow
choice at $R_7,R_8$ (Appendix~\ref{app:weak-discovery}). Holding $P_1$ gains fixed and redrawing
the 4,000/2,000 split ten times yields
$\mathrm{F1}_3=0.527\pm0.004$ and routing agreement
$0.92\pm0.05$, less variation than reconstruction.
The primary verification design uses one deployment decoding policy and spans
all 6,000 questions, five workflows plus one shared control, and four matched
continuation seeds. The complete but unmaterialized Cartesian grid would
contain $6{,}000\times6\times4=144{,}000$ possible
question--workflow--seed combinations. The primary run does not execute this
full grid. Growing materializes one uniformly assigned workflow and its matched
control per question (32,000 continuations), while certification materializes
the frozen leaf candidate and its matched control (16,000 continuations).
The separate 320-question diagnostic study below is not used to fit the tree;
it materializes 7,680 continuations and consumes 3.0 GPU-hours,
which are excluded from the primary 27.8 GPU-hour total. A redraw reuses a
previously computed continuation only when all settings specified above are
identical.
On the three-benchmark suite, every pipeline exceeds the bare protocol
by at least $8.0$ F1 points. All three obtain higher
five-benchmark macro F1 than CW-GRPO's 0.497 under the shared evaluation
setting. Mean macro F1 across independently constructed pipelines is
$0.511\pm0.004$. The paired-bootstrap comparison with CW-GRPO
uses the fixed $P_1$ map and yields a 95\% CI of
$[0.73,\,2.41]$ F1 points
(Table~\ref{tab:statistical-summary}).

\FloatBarrier

\section{Additional Experimental Results}
\label{app:additional-results}

\subsection{Statistical Significance and Run-to-Run Variability}
\label{app:statistical-analysis}

Three runs use fixed execution streams with fixed partitions, retrieval indices,
evaluation questions, and budgets. For \methodname{}, the first run's library
and region map remain fixed, so these runs measure execution variability.
The RL variant also repeats optimization. {Appendix~\ref{app:ported-baselines}}
separately repeats the complete pipeline and evaluation-bank construction.
For statistical comparisons, we average each question's score over seeds,
resample paired questions 10,000 times using identical indices for both methods,
and recompute each benchmark's F1 before taking the five-benchmark macro-average.
Table~\ref{tab:statistical-summary} reports percentile 95\% confidence intervals
and Holm-adjusted two-sided $p$-values within panel (c). CW-GRPO comparisons use matched per-question runs.

\begin{table*}[!t]
\centering
\footnotesize
\setlength{\tabcolsep}{4.2pt}
\renewcommand{\arraystretch}{1.08}
\caption{\textbf{Run-to-run variability and paired statistical tests.}
\textbf{(a)} General-domain macro scores are unweighted means over NQ,
HotpotQA, 2WikiMultiHopQA, TriviaQA, and MuSiQue.
\textbf{(b)} Direct-transfer results compare \textsc{\methodname{}} with
IRCoT on OTT-QA and MedHop, and with the corresponding bare protocol for
cross-executor transfer.
\textbf{(c)} Differences and intervals are in F1 points; positive values
favor \textsc{\methodname{}}. Means and sample SDs use displayed run scores;
differences, CIs, and $p$-values use seed-averaged per-question scores.
Main tables report Run~1.}
\label{tab:statistical-summary}

\begin{tabularx}{0.985\textwidth}{@{}ll*{4}{>{\centering\arraybackslash}X}@{}}
\toprule
\rowcolor{black!4}
\multicolumn{6}{c}{\textit{(a) General-domain run variability}} \\[0.6pt]
Method & Metric & Run 1 & Run 2 & Run 3 & Mean $\pm$ std. \\
\midrule
SeaKR & F1 & 0.4023 & 0.4056 & 0.3999 & $0.4026\pm0.0029$ \\
      & EM & 0.3622 & 0.3666 & 0.3584 & $0.3624\pm0.0041$ \\
\addlinespace
HiPRAG & F1 & 0.4941 & 0.4920 & 0.4982 & $0.4948\pm0.0032$ \\
       & EM & 0.4476 & 0.4444 & 0.4506 & $0.4475\pm0.0031$ \\
\addlinespace
CW-GRPO & F1 & 0.4970 & 0.4870 & 0.4989 & $0.4943\pm0.0064$ \\
        & EM & 0.4490 & 0.4358 & 0.4514 & $0.4454\pm0.0084$ \\
\addlinespace
\rowcolor{caseBlue!6}
\textbf{\textsc{\methodname{}}} & F1 & 0.5083 & 0.5136 & 0.5076 & $0.5098\pm0.0033$ \\
\rowcolor{caseBlue!6}
                                  & EM & 0.4632 & 0.4648 & 0.4630 & $0.4637\pm0.0010$ \\
\rowcolor{caseBlue!6}
\textbf{\textsc{\methodname{}}+RL} & F1 & 0.5332 & 0.5233 & 0.5249 & $\mathbf{0.5271\pm0.0053}$ \\
\rowcolor{caseBlue!6}
                                     & EM & 0.4860 & 0.4756 & 0.4790 & $\mathbf{0.4802\pm0.0053}$ \\
\bottomrule
\end{tabularx}

\vspace{0.45em}

\begin{tabularx}{0.985\textwidth}{@{}lXcccc@{}}
\toprule
\rowcolor{black!4}
\multicolumn{6}{c}{\textit{(b) Direct-transfer run variability (token-level F1)}} \\[0.6pt]
Target & Control & Run 1 & Run 2 & Run 3 & Mean $\pm$ std. \\
\midrule
OTT-QA & IRCoT & 0.2813 & 0.2754 & 0.2862 & $0.2810\pm0.0054$ \\
\rowcolor{caseBlue!6}
       & \textbf{\textsc{\methodname{}} (transferred map)}
       & 0.4158 & 0.4071 & 0.4115 & $\mathbf{0.4115\pm0.0044}$ \\
\addlinespace
MedHop & IRCoT & 0.2422 & 0.2506 & 0.2368 & $0.2432\pm0.0070$ \\
\rowcolor{caseBlue!6}
       & \textbf{\textsc{\methodname{}} (transferred map)}
       & 0.3513 & 0.3581 & 0.3627 & $\mathbf{0.3574\pm0.0057}$ \\
\addlinespace
Qwen3-32B & Bare protocol & 0.5122 & 0.5094 & 0.5179 & $0.5132\pm0.0043$ \\
\rowcolor{caseBlue!6}
           & \textbf{\textsc{\methodname{}} (map from 8B)}
           & 0.5738 & 0.5806 & 0.5712 & $\mathbf{0.5752\pm0.0049}$ \\
\addlinespace
GPT-5.4 & Bare protocol & 0.5478 & 0.5521 & 0.5587 & $0.5529\pm0.0055$ \\
\rowcolor{caseBlue!6}
        & \textbf{\textsc{\methodname{}} (map from 8B)}
        & 0.6012 & 0.5944 & 0.6065 & $\mathbf{0.6007\pm0.0061}$ \\
\bottomrule
\end{tabularx}

\vspace{0.45em}

\begin{tabularx}{0.985\textwidth}{@{}Xlccc@{}}
\toprule
\rowcolor{black!4}
\multicolumn{5}{c}{\textit{(c) Paired-bootstrap significance tests}} \\[0.6pt]
Comparison & Evaluation & $\Delta$F1 & 95\% CI & Holm-adjusted $p$ \\
\midrule
\textsc{\methodname{}} vs. SeaKR
    & General Macro & $\mathbf{+10.73}$ & $[9.84,\,11.61]$ & $<0.001$ \\
\textsc{\methodname{}} vs. HiPRAG
    & General Macro & $\mathbf{+1.51}$ & $[0.66,\,2.38]$ & $<0.001$ \\
\textsc{\methodname{}}+RL vs. HiPRAG
    & General Macro & $\mathbf{+3.24}$ & $[2.39,\,4.08]$ & $<0.001$ \\
\textsc{\methodname{}} vs. CW-GRPO
    & General Macro & $\mathbf{+1.56}$ & $[0.73,\,2.41]$ & $<0.001$ \\
\textsc{\methodname{}}+RL vs. CW-GRPO
    & General Macro & $\mathbf{+3.28}$ & $[2.46,\,4.11]$ & $<0.001$ \\
\addlinespace
\textsc{\methodname{}} vs. IRCoT
    & OTT-QA & $\mathbf{+13.05}$ & $[10.23,\,15.92]$ & $<0.001$ \\
\textsc{\methodname{}} vs. IRCoT
    & MedHop & $\mathbf{+11.42}$ & $[8.32,\,14.63]$ & $<0.001$ \\
\textsc{\methodname{}} (map from 8B) vs. bare protocol
    & Qwen3-32B & $\mathbf{+6.20}$ & $[5.28,\,7.15]$ & $<0.001$ \\
\textsc{\methodname{}} (map from 8B) vs. bare protocol
    & GPT-5.4 & $\mathbf{+4.78}$ & $[3.92,\,5.66]$ & $<0.001$ \\
\bottomrule
\end{tabularx}
\end{table*}

\subsection{Extended Motivation Study}
\label{app:motivation}
\label{app:motivation-details}

\subsubsection{Matched Diagnostic Audit and Annotation}
\label{app:annotation}

All diagnostic arms branch from the same $x_0=(q,D_0)$. Single-operation
comparisons change only the forced next action under a fixed registry and
measure $\Delta(a\mid e)=\mathbb E[Y_a-Y_\varnothing\mid e]$.
Here, $Y_a=U(\tau^a)$ and $Y_\varnothing=U(\tau^\varnothing)$ denote
final trajectory utilities after forcing the next operation $a$ and
under the matched bare continuation, respectively.
Workflow comparisons measure
$G(w\mid e)=\mathbb E[U(\tau^w)-U(\tau^\varnothing)\mid e]$:
executor, retriever, evidence, budget, and seeds are matched, while guidance
and the exposed registry change jointly.

Two annotators independently label 800 post-retrieval traces by the deficiency
blocking the answer; pre-adjudication Cohen's $\kappa=0.79$.
The two-class analysis retains agreed traces with one dominant deficiency:
$\mathcal D_{\mathrm{hop}}$ ($n=312$) resolves an intermediate relation but
omits the requested relation, whereas $\mathcal D_{\mathrm{noise}}$ ($n=289$)
contains answer-bearing evidence outranked by same-pattern passages about
another entity. Other, multiple, or disputed deficiencies are excluded.
These post-hoc labels are unavailable to the deployed router and executor
and are not pointwise optimal-workflow labels.
\begin{table}[!htbp]
\centering
\small
\setlength{\tabcolsep}{4.0pt}
\caption{\textbf{Opposite class-average repair effects in the annotated
diagnostic audit.} Values are class-conditional mean paired utilities relative
to the matched no-intervention control. The reported contrast is a difference
of class means, not a lower bound on the loss at every state.}
\label{tab:aliasing-margins}
\begin{tabular*}{\linewidth}{@{\extracolsep{\fill}}lrrrr@{}}
\toprule
Deficiency class & $n$ & Targeted retrieval & Denoising & Mean contrast \\
\midrule
$\mathcal D_{\mathrm{hop}}$  & 312 & $+0.186$ & $-0.204$ & $0.390$ \\
$\mathcal D_{\mathrm{noise}}$ & 289 & $-0.147$ & $+0.171$ & $0.318$ \\
\bottomrule
\end{tabular*}
\end{table}
The classes favor opposite repairs on average. Acquiring a missing relation
helps $\mathcal D_{\mathrm{hop}}$, while suppressing retrieved distractors
helps $\mathcal D_{\mathrm{noise}}$. Applying both still incurs cost and
intervention risk where a repair is unnecessary. Class means allow local
effect reversals within either class.

\subsubsection{Executor-Derived Signal and Capacity Audit}
\label{app:internal-signals}

The executor-derived vector $u$ contains answer confidence, predictive entropy
over eight sampled answers, verbalized confidence, sufficiency self-report,
and a hidden-state eigenscore. We compare it with the evidence coordinates
$(\mathrm{SNR},\mathrm{Cov},\mathrm{Con})$, reserving Conf for closed-book
parametric confidence. All probes use the same question-level out-of-fold
evaluation splits. The baseline comparisons match the probe family for
deficiency and correctness prediction.
\begin{table}[!htbp]
\centering
\small
\setlength{\tabcolsep}{4.2pt}
\caption{\textbf{What executor- and evidence-derived signals make readable.}
Values are baseline-readout, question-level out-of-fold AUCs and correspond
to Figure~\ref{fig:aliasing}.}
\label{tab:internal-signal-audit}
\begin{tabular*}{\linewidth}{@{\extracolsep{\fill}}lcc}
\toprule
Readout & Deficiency AUC $\uparrow$ & Correctness AUC $\uparrow$ \\
\midrule
Executor-derived $u$, Qwen3-8B & 0.601 & 0.746 \\
Evidence state $(\mathrm{SNR},\mathrm{Cov},\mathrm{Con})$       & 0.861 & 0.665 \\
Frozen encoder on $(q,D_0)$    & 0.812 & 0.627 \\
Executor-derived $u$, Qwen3-32B & 0.617 & 0.768 \\
\bottomrule
\end{tabular*}
\end{table}
The ordering reverses between the two targets: $u$ better predicts correctness,
whereas evidence features better discriminate the annotated deficiencies.
For Qwen3-8B, gradient boosting on the same $u$ reaches deficiency AUC
$0.612$, an increase of $0.011$ over the baseline readout. A three-layer
head additionally given final-layer hidden states reaches $0.620$, an
increase of $0.019$.
Qwen3-32B reaches correctness AUC $0.768$ but deficiency AUC $0.617$.
Direct self-report reaches $41.3\%$ three-way accuracy versus a $39.0\%$
majority baseline, with $\kappa=0.09$ against the human audit. These results
concern the tested readouts; task-directed encoder teachers are specified in
Appendix~\ref{app:feature}.

\paragraph{Five-way workflow-choice readout.}
For questions evaluated under all five candidates, the candidate with the
largest measured paired gain supplies an empirical proxy for the theoretical
optimal-workflow label. Internal signals reach $28.1\%$ accuracy versus a
$24.7\%$ majority baseline; the evidence coordinates reach $47.2\%$.
Adding Conf changes deficiency discrimination only marginally: its role is
whether to intervene rather than which evidence deficiency is present.
This readout uses a separate 320-question held-out diagnostic bank, not the
4,000-question tree-growing fold.
It contains 40 question-disjoint examples from each of the eight leaves and
evaluates all five candidates plus one shared bare control at temperature 0.2
and top-$p=0.95$, with four matched continuation seeds. The resulting 7,680
full continuations consume 3.0 GPU-hours and are excluded from the primary
adaptation total. Labels and probe predictions are constructed out of fold at
the question level. Exact gain ties are resolved by lower mean cost and then by
the fixed candidate order.

\subsubsection{Noise Amplification Loop: Dynamics and Controls}
\label{app:noise-amplification-details}

After each state-changing operation, we recompute the same frozen
$\operatorname{State}$. Additional retrieval under the bare protocol raises
coverage in low-coverage states but lowers SNR and increases contradiction in
noise-dominated states (Table~\ref{tab:noise-amplification-transitions}).
\begin{table}[!htbp]
\centering
\small
\setlength{\tabcolsep}{4.0pt}
\caption{\textbf{Mean state change after one additional retrieval.}
$\Delta\mathrm{SNR}$ is measured in percentile-rank units; after each operation, $\operatorname{State}$
reuses the same frozen $\widehat F_{\mathrm{disc}}$.}
\label{tab:noise-amplification-transitions}
\begin{tabular*}{\linewidth}{@{\extracolsep{\fill}}lrrr}
\toprule
Starting state & $\Delta\mathrm{SNR}$ & $\Delta\mathrm{Cov}$ & $\Delta\mathrm{Con}$ \\
\midrule
Low coverage ($R_2$--$R_5$) & $+0.041$ & $+0.213$ & $+0.011$ \\
Noise dominated ($R_6$) & $-0.079$ & $+0.008$ & $+0.062$ \\
\bottomrule
\end{tabular*}
\end{table}
\begin{figure}[!htbp]
\centering
\includegraphics[width=\linewidth]
{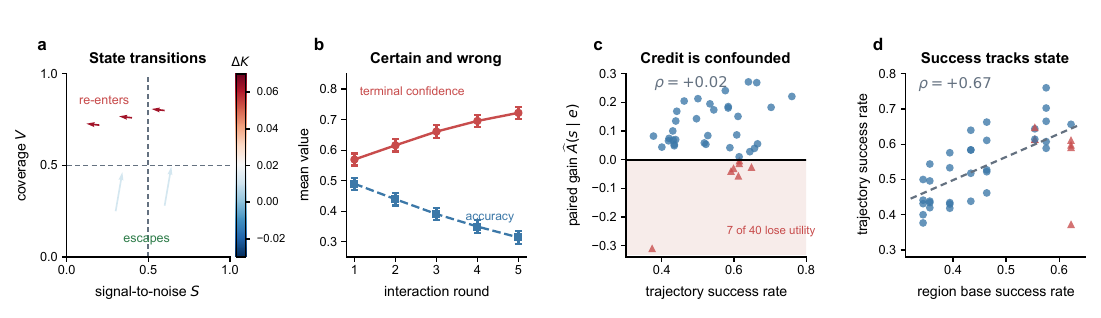}
\caption{\textbf{A closed loop and confounded workflow credit.}
\textbf{(a)} Mean state changes after an additional retrieval operation.
\textbf{(b)} Terminal confidence and accuracy across five interaction rounds;
error bars show 95\% intervals.
\textbf{(c)} Trajectory success versus paired gain across the 40
candidate--region cells ($\rho=0.02$).
\textbf{(d)} The same cells show the stronger association between trajectory
success and regional base success ($\rho=0.67$).}
\label{fig:loop}
\end{figure}
Let $F$ count re-entries before the first exit from a region. The two-state
abstraction in Proposition~\ref{prop:noise-amplification} gives
$\Pr(F\geq j)=p^j$; with cap $L$,
\begin{equation}
\label{eq:truncated-noise-amplification}
\mathbb E[\min(F,L)]
=\sum_{j=1}^{L}p^j
=\frac{p(1-p^L)}{1-p}.
\end{equation}
For noise-dominated states, the first-opportunity rate $p_1=0.684$ predicts
$1.47$ wasted visits under the homogeneous model with three retrievals
remaining after the probe. The measured conditional rates rise to
$p_2=0.900$ and $p_3=0.950$, giving
$p_1+p_1p_2+p_1p_2p_3=1.88$, or $1.9$ observed visits after rounding.
Low-coverage states ($p=0.312$) give $0.44$ under the homogeneous model.

In noise-dominated states, terminal confidence rises from $0.57$ to $0.72$
while accuracy falls from $0.49$ to $0.31$ (Figure~\ref{fig:loop}b).
A terminal-reward-trained policy reduces retrieval frequency from $0.76$ to
$0.61$ across the measured confidence range, whereas the matched-state optimum
falls from $0.96$ to $0.03$. The tested policy therefore responds weakly to
the evidence property governing retrieval value.

\subsubsection{Workflow Credit and Counterfactual Controls}
\label{app:credit-details}

Trajectory success is the fraction of correct completions in a candidate--region
cell; paired gain contrasts that workflow with a matched no-guidance,
full-registry continuation. Across 40 discovered-library cells, their Spearman
correlation is weak at $0.02$ (95\% CI $[-0.34,0.59]$). Success correlates
more strongly with regional base success at $0.67$ (95\% CI $[0.25,0.84]$);
gain's correlation with that base rate is $-0.45$. Regional base success is
the matched no-guidance exact-match completion rate on the same growing leaf.
Paired gain instead uses token-level F1 and logged normalized cost, so binary
success differences are not substituted for utility. The success--gain estimate
is therefore weak and imprecise rather than evidence of zero association.
The eight growing-fold leaf totals are
$(623,329,471,351,774,598,493,361)$, which sum to 4,000. Uniform candidate
assignment yields 55--164 unique questions per candidate--leaf cell, with four
workflow and four matched bare continuations per question. Success is computed
from the resulting integer completion counts; paired gain uses the
inverse-probability-weighted question-level differences in
Eq.~\ref{eq:regional-workflow-advantage}. The reported 95\% intervals use
20,000 region-cluster bootstrap resamples (seed 20270915), resampling the eight
leaves and retaining all five candidates within each sampled leaf.
\begin{figure}[!htbp]
\centering
\includegraphics[width=0.68\linewidth]{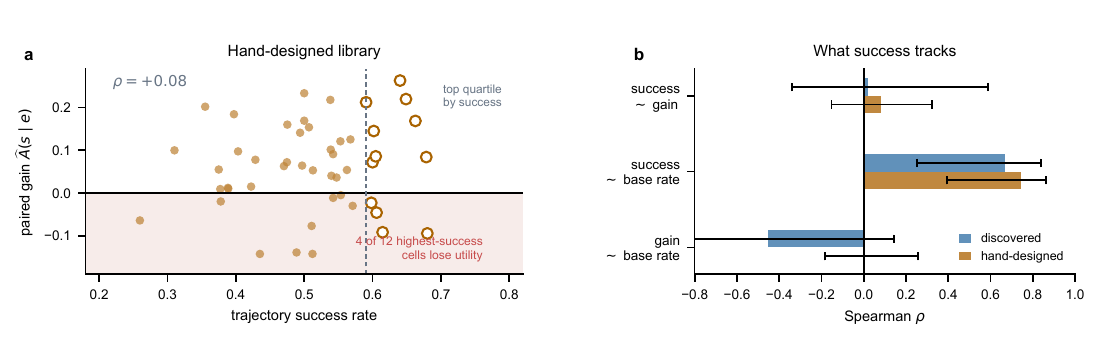}
\caption{\textbf{Success does not rank workflow utility.}
\textbf{(a)} Success versus paired gain for the independently hand-designed
library; open markers denote the top quartile by trajectory success.
\textbf{(b)} Correlation summaries for both the discovered and hand-designed
libraries. Bars report Spearman correlations, and error bars show 95\%
intervals from 20,000 region-cluster bootstrap resamples.}
\label{fig:credit-controls}
\end{figure}
An author outside the discovery pipeline constructs six workflows under the
same registry. Across these 48 cells, success--gain correlation remains weak:
$0.08$ (95\% CI $[-0.15,0.32]$). Success correlates with regional base success
at $0.75$ (95\% CI $[0.39,0.86]$), while paired gain and base success
have a near-zero point estimate ($\rho\approx0.00$). Changing library construction
thus preserves the dissociation and supports admission by paired improvement
over absence, rather than trajectory success alone.

\subsection{Strategy-Level Verification}
\label{app:strategy}

The figures and split estimates in this section use the same question-level
growing, certification, and test ledgers.
Independent certification bounds in Table~\ref{tab:leaf-certification}
determine deployment. Region definitions are given in
Table~\ref{tab:strategy-region-definitions}.
\begin{figure}[!htbp]
\centering
\includegraphics[width=0.98\linewidth]{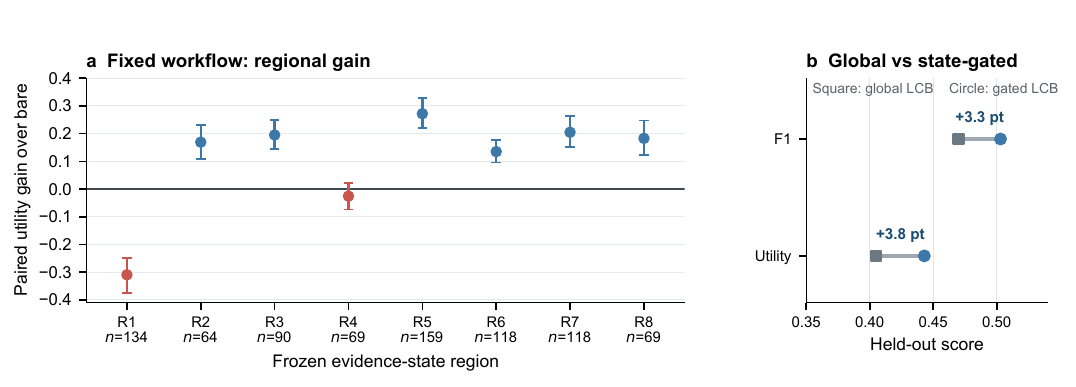}
\caption{\textbf{Evidence-state admission improves deployment of a fixed workflow.}
\textbf{(a)} The globally selected multi-hop-completion workflow has
inverse-probability-weighted paired utility advantage over bare in each
frozen region of the 4,000-question growing fold. Labels give assigned
question counts; error bars are percentile 95\% question-bootstrap intervals.
These are the multi-hop cells in Figure~\ref{fig:strategy-region-advantage}.
\textbf{(b)} On held-out NQ, HotpotQA, and 2Wiki questions, the same workflow
under global LCB deployment versus region-gated single-workflow deployment
achieves F1 $0.470\rightarrow0.503$ and utility $0.405\rightarrow0.443$
(Table~\ref{tab:ablation}).}
\label{fig:strategy-signflip}
\end{figure}

\begin{figure}[!htbp]
\centering
\includegraphics[width=0.82\linewidth]{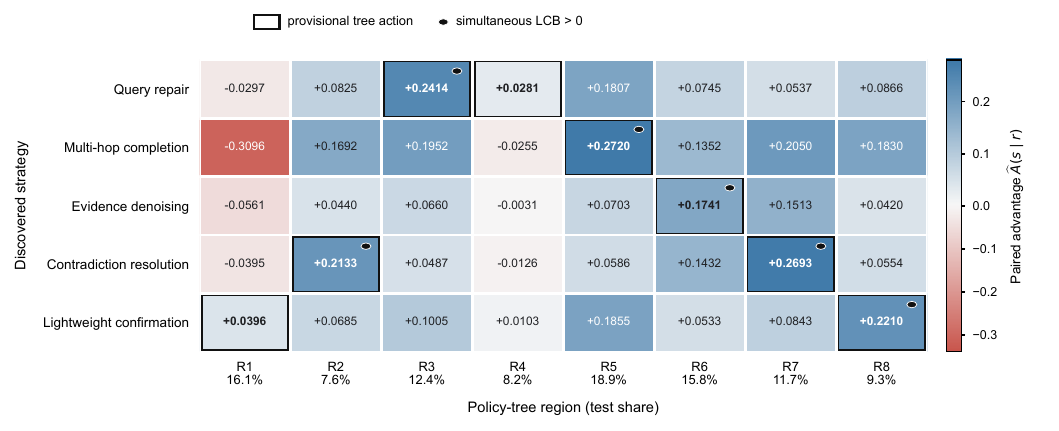}
\caption{\textbf{Growing-fold workflow advantage by region.}
Cells show inverse-probability-weighted paired utility advantage over bare
under deployment decoding for five candidates and eight frozen regions.
The 40 cells use the same 4,000 growing questions as
Figure~\ref{fig:strategy-signflip}, with one uniformly assigned candidate
per question and 55--164 assigned questions per cell. The outline marks the
largest positive growing estimate in each region; dots indicate which frozen
provisional assignments subsequently pass independent simultaneous-LCB
certification (Table~\ref{tab:leaf-certification}). Percentages below regions
are held-out test shares, not growing-fold cell supports.}
\label{fig:strategy-region-advantage}
\end{figure}

The fixed workflow is harmful in $R_1$ ($-0.310$ growing-fold utility gain)
and has little estimated gain in $R_4$ ($-0.025$), while its gains in the
other six regions range from $0.135$ to $0.272$. On held-out questions,
state-gated admission of that same workflow improves F1 by 3.3 points and
utility by 3.8 points over global deployment (Figure~\ref{fig:strategy-signflip}b).
Figure~\ref{fig:strategy-region-advantage} extends the comparison to all five
candidate workflows and shows the independently certified assignments.
Weighted by the held-out region shares, the growing-fold advantage of the
selected workflows over the fixed multi-hop workflow in the five regions
where they differ is approximately 0.026 utility.

\begin{table}[!htbp]
\centering
\small
\setlength{\tabcolsep}{4.0pt}
\caption{\textbf{Independent split supports and selected-action estimates.}
Growing, certification, and test sets are question-disjoint. Growing
standard errors use assignment-weighted question-level variation. Certification
estimates and bounds appear in Table~\ref{tab:leaf-certification}.}
\label{tab:split-support-audit}
\begin{tabular*}{\linewidth}{@{\extracolsep{\fill}}crrrrrr@{}}
\toprule
Region & Growing $n$ & Grow est. & Grow S.E. & Cert. $n$ & Cert. est. & Test $n$ \\
\midrule
$R_1$ & 623 & 0.040 & 0.019 & 324 & 0.010 & 484 \\
$R_2$ & 329 & 0.213 & 0.035 & 151 & 0.139 & 228 \\
$R_3$ & 471 & 0.241 & 0.030 & 228 & 0.161 & 373 \\
$R_4$ & 351 & 0.028 & 0.021 & 169 & 0.045 & 245 \\
$R_5$ & 774 & 0.272 & 0.028 & 381 & 0.205 & 568 \\
$R_6$ & 598 & 0.174 & 0.026 & 307 & 0.176 & 473 \\
$R_7$ & 493 & 0.269 & 0.032 & 254 & 0.191 & 351 \\
$R_8$ & 361 & 0.221 & 0.037 & 186 & 0.153 & 278 \\
\bottomrule
\end{tabular*}
\end{table}
The selected growing estimate exceeds its independent certification estimate
in six of eight leaves, while $R_4$ and $R_6$ move in the opposite direction.
The mean growing-minus-certification shift is 0.047, with leafwise shifts from
$-0.017$ to $+0.080$.

\subsection{Sensitivity of the Verified Map}
\label{app:sensitivity}

We vary candidate-pool size $|\mathcal W|$ and maximum tree depth
$d_{\max}$, rerunning Discover, Verify, tree
construction, and certification. Discovery trajectories, total verification
budget, growing/certification folds, support thresholds, and the one-sided
95\% simultaneous confidence level remain fixed. Growing and certification
both use deployment decoding (temperature 0.2, top-$p=0.95$).
This is configuration sensitivity; {Appendix~\ref{app:ported-baselines}}
measures variability of pipeline construction. The cost-weight analysis
below is reported separately.

The table reports aggregate scores, coverage, and changes in matched leaf
labels. An unchanged leaf label does not imply unchanged per-question routing
when thresholds are refitted.
\begin{table*}[!htbp]
    \centering
    \small
    \setlength{\tabcolsep}{3pt}
    \caption{\textbf{Sensitivity to candidate-pool size and tree depth.}
    Each empirical row re-runs the
    full pipeline. ``Deployed candidates'' counts candidates occupying at
    least 1 certified region; ``Leaf labels changed'' counts matched leaves whose
    deployed action differs from the default configuration, relative to the eight default
    regions (Table~\ref{tab:strategy-region-definitions}); refitted thresholds
    may change per-question routing even when labels agree. Depth variants use
    maximum-overlap matching between refitted and default regions. Results are
    macro-averaged over NQ, HotpotQA, and 2WikiMultiHopQA with $\lambda=0.1$.
}
    \label{tab:sensitivity}
    \begin{tabular*}{\linewidth}{@{\extracolsep{\fill}}llccccccc@{}}
        \toprule
        Factor & Setting & Leaves & Deployed & Cov.
        & $\overline C$ & \shortstack{Leaf labels\\changed} & F1 & $\widetilde U_{\mathrm{F1}}$ \\
        \midrule
        \multirow{3}{*}{Pool size $|\mathcal W|$}
        & 3            & 8 & 3 & 64.9\% & 0.638 & 3 & 0.509 & 0.445 \\
        & 5 (default)  & 8 & 5 & 75.7\% & 0.589 & 0 & 0.528 & 0.469 \\
        & 8            & 8 & 6 & 78.1\% & 0.581 & 1 & 0.531 & 0.473 \\
        \addlinespace
        \multirow{3}{*}{Tree depth $d_{\max}$}
        & 2            & 4 & 3 & 71.5\% & 0.610 & 2 & 0.507 & 0.446 \\
        & 3 (default)  & 8 & 5 & 75.7\% & 0.589 & 0 & 0.528 & 0.469 \\
        & 4            & 16 & 5 & 74.8\% & 0.595 & 3 & 0.524 & 0.465 \\
        \bottomrule
    \end{tabular*}
\end{table*}
\paragraph{Candidate pool and tree depth.}
With three candidates, two default functional roles have no counterpart:
three leaves change to another strategy or $\varnothing$, costing 1.9 F1 points.
Eight candidates add 0.3 F1 points, within the reported seed variation, and change
one leaf; six candidates are deployed and two occupy no certified region.
The default five-candidate library covers all five recurring roles.

Under maximum-overlap matching, depth two changes two labels and merges
low-coverage regions $R_3,R_4,R_5$ with different deployment decisions,
leaves one of four regions at $\varnothing$, and loses 2.1 F1 points despite larger
per-leaf samples. Depth four changes three matched labels, yields 16 leaves,
loses 0.4 F1 points, and lowers
coverage: roughly 125 certification pairs per leaf leave three leaves below
the 120-pair threshold despite positive point estimates. Depth three is the
largest tested partition reliably supported by this budget.

\paragraph{Accuracy--cost weight.}
The cost term rewards efficiency at matched answer accuracy. For a fixed
region and workflow,
\[
G_\lambda(w)=\Delta\mathrm{F1}-\lambda\Delta\overline C.
\]
When expected accuracy is equal and the workflow reduces cost,
$\Delta\mathrm{F1}=0$ and $\Delta\overline C<0$, every $\lambda>0$
assigns positive expected utility to the cost saving. Deployment requires
a positive lower bound on the paired utility gain.

Table~\ref{tab:cost-weight} presents the sensitivity results for the
frozen Qwen3-8B setting on NQ, HotpotQA, and 2WikiMultiHopQA in
Table~\ref{tab:ablation}.
The default row repeats the F1, cost, and utility at $\lambda=0.1$;
the alternative rows report the corresponding results at other weights.
The analysis uses five workflows and eight fixed regions, with
independent growing, certification, and evaluation records.
Regional assignments are reselected and independently certified as the
weight changes. The reported default's regional certification results
appear in Table~\ref{tab:leaf-certification}.

\begin{table}[!htbp]
\centering
\small
\setlength{\tabcolsep}{5pt}
\caption{\textbf{Accuracy--cost sensitivity.}
The default row reproduces the three-benchmark results in
Tables~\ref{tab:ablation} and~\ref{tab:sensitivity}.
Utility uses the weight in each row.}
\label{tab:cost-weight}
\begin{tabular*}{\linewidth}{@{\extracolsep{\fill}}lccc@{}}
\toprule
$\lambda$ & F1 $\uparrow$ & $\overline C$ $\downarrow$
& $\widetilde U_{\mathrm{F1}}$ \\
\midrule
0 & 0.523 & 0.666 & 0.523 \\
0.05 & 0.526 & 0.602 & 0.496 \\
0.1 (default) & \textbf{0.528} & \textbf{0.589} & \textbf{0.469} \\
0.2 & 0.527 & 0.583 & 0.410 \\
0.4 & 0.523 & 0.575 & 0.293 \\
\bottomrule
\end{tabular*}
\end{table}

In this comparison, including the cost term at $\lambda=0.1$
reduces normalized cost from $0.666$ to $0.589$ (11.6\%),
with F1 increasing from $0.523$ to $0.528$.
Across positive weights, F1 ranges from $0.523$ to $0.528$
and cost from $0.575$ to $0.602$.
The results show that including efficiency in verification favors
lower-cost deployment while preserving similar accuracy across positive
weights.

\subsection{Additional Workflow-Structure Analysis}
\label{app:workflow-structure}

\subsubsection{Detailed Component and Routing Ablations}
\label{app:ablation-details}

Table~\ref{tab:ablation} uses NQ, HotpotQA, and 2WikiMultiHopQA with frozen
Qwen3-8B unless stated otherwise. All variants receive and are charged for
the same probe, five candidates, and verification budget.

\paragraph{Action access and discovery.}
The bare protocol keeps probe context and the full registry but removes the
map and workflow assignment, losing 8.0 F1 and 0.099 utility.
The format-only control retains the bare protocol and eight-operation registry,
adds demonstrations of the action-call schema and response fields, and omits
workflow-specific instructions, region routing, and action masks.
Format-only demonstrations recover 1.0 F1, leaving 7.0 F1 and 0.088 utility
gaps. They control interface formatting; Table~\ref{tab:guidance-mask-factorial}
separates action masking from guidance.
At the same candidate and verification budgets, a one-shot library reaches
0.489 F1 and 0.420 utility, 3.9 and 4.9 points below Discover. Only three
candidates survive and cover 61.2\% of questions, versus five and 75.7\%.

Point-estimate and simultaneous-LCB routing differ in $R_1$ and $R_4$;
Appendix~\ref{app:verify-protocol} and
Tables~\ref{tab:verify-certification} and~\ref{tab:library-certification-cross}
report the corresponding coverage and gains.

\paragraph{Global verification and conditional deployment.}
Independent global certification retains the fixed single workflow
because its global mean utility gain has a positive lower confidence bound.

The matched control separates verifying whether a workflow is
useful on average from learning the evidence conditions under which it
should be deployed. A single candidate $w^\star$ is selected by mean paired
utility on the growing fold and frozen before certification. The global and
region-gated single-workflow controls must use this same exact candidate,
including its guidance, action mask, and stopping rules. The global control
compares $w^\star$ with the bare protocol on 2,000 independent
certification questions, using four matched continuations per arm and the
same executor, initial evidence, deployment decoding, and execution budgets
as regional certification. A positive one-sided 95\% lower bound on the
global mean gain permits deployment on every question; otherwise, the
control uses no intervention everywhere. Its certificate therefore
tests one global assignment, whereas Region-gated single tests conditional
assignments of the same workflow.

The globally certified strategy scores 0.470 F1, 0.650 normalized cost, and
0.405 balanced utility. Relative to this global baseline, the Region-gated
single scores of
0.503 F1 and 0.443 utility correspond to gains of 3.3 F1 points and
approximately 0.038 utility while holding workflow content fixed. Allowing
different regions to select different workflows then reaches the reported
full-method scores of 0.528 F1 and 0.469 utility, adding 2.5 F1 points and
approximately 0.026 utility under regional certification.

\paragraph{Query-side realizability.}
Replacing $e_0$ with a four-dimensional frozen E5 query projection, under
the same tree depth, folds, paired data, and simultaneous test, gives
0.491 F1, 0.428 utility, and 70.8\% coverage: gaps of 3.7 F1 and 4.1 utility
points. With deterministic retrieval, this comparison evaluates the tested
query representations and routing models. Stronger controls follow below.

\subsubsection{Guidance and Masking with Fixed Deployment}
\label{app:guidance-mask}

The certified workflow contrast jointly changes guidance and the registry:
\textsc{Guidance + Mask} versus \textsc{No Guidance + No Mask}.
Guidance supplies routed action advice and the workflow description; masking
exposes only selected registry entries. Their absence removes that advice or
restores the full registry, respectively. All four cells use the Full method's
frozen per-question route and admission decision, as well as the same executor,
context, decoding, and budget. The guidance-only and mask-only variants are not
re-certified. This isolates execution-time guidance and masking conditional on
the deployed policy rather than mixing component removal with a changed
admission set.
\begin{table}[!htbp]
    \centering
    \small
    \setlength{\tabcolsep}{14pt}
    \renewcommand{\arraystretch}{1.08}
    \caption{\textbf{Guidance and masking under fixed deployment.}
    Entries report observed macro token-level F1 over NQ, HotpotQA, and
    2WikiMultiHopQA. All cells use the same 75.7\% intervention coverage and
    the same per-question assignments.}
    \label{tab:guidance-mask-factorial}
    \begin{tabular}{@{}lcc@{}}
        \toprule
        & \textbf{No Guidance} & \textbf{Guidance} \\
        \midrule
        No Mask & 0.448 & 0.503 \\
        Mask    & 0.481 & \textbf{0.528} \\
        \bottomrule
    \end{tabular}
\end{table}
Guidance adds $5.5$ F1 points without masking
(95\% CI $[4.24,6.79]$) and
$4.7$ with masking ($[3.40,6.02]$). Masking adds $3.3$ without
guidance ($[2.00,4.62]$) and $2.5$ with guidance
($[1.23,3.81]$).
The combined gain is $8.0$ ($[6.72,9.32]$); the F1-scale
interaction is $-0.8$ ($[-2.64,1.04]$). Intervals use 10,000 dataset-stratified paired
resamples of 3,000 questions. Neither component alone matches the complete
workflow.

\subsubsection{Capacity-Strengthened Query-Only Controls}
\label{app:strong-query-only}

Beyond E5-4D, \textsc{E5-MLP} uses a three-layer nonlinear classifier on
the full frozen embedding; \textsc{Query-to-State} predicts $\widehat e(q)$
for the frozen tree $M$; \textsc{Qwen-Query} predicts $M(e)$ through a small
head on frozen Qwen3-8B question representations. All share the library,
executor, downstream top-3 evidence, budgets, decoding, and test questions.
Routers receive no retrieved passages or retrieval-derived features; no
predictor is fitted on certification or test questions.
\begin{table}[!htbp]
\centering
\small
\setlength{\tabcolsep}{4pt}
\renewcommand{\arraystretch}{1.08}
\caption{\textbf{Query-only routing comparisons.}
Results use the same primary run as Table~\ref{tab:workflow-structure-seeds}.
Differences are Full \methodname{} minus each control, with paired 95\%
bootstrap intervals in brackets.}
\label{tab:strong-query-only}
\begin{tabularx}{\linewidth}{@{}Xccccc@{}}
\toprule
Router & F1 $\uparrow$ & $\overline C$ $\downarrow$
& $\widetilde U_{\mathrm{F1}}$ $\uparrow$
& \shortstack{$\Delta\mathrm{F1}$\\(95\% CI)}
& \shortstack{$\Delta\widetilde U$\\(95\% CI)} \\
\midrule
Query-only: E5-4D
& 0.491 & 0.632 & 0.428 & \shortstack{0.037\\$[0.030,0.045]$} & \shortstack{0.041\\$[0.033,0.050]$} \\
Query-only: full E5 + MLP
& 0.500 & 0.630 & 0.437 & \shortstack{0.028\\$[0.020,0.035]$} & \shortstack{0.032\\$[0.024,0.040]$} \\
Query-only: E5 $\rightarrow\widehat e\rightarrow M$
& 0.505 & 0.618 & 0.443 & \shortstack{0.023\\$[0.016,0.031]$} & \shortstack{0.026\\$[0.018,0.033]$} \\
Query-only: frozen Qwen3-8B
& 0.508 & 0.612 & 0.447 & \shortstack{0.020\\$[0.013,0.026]$} & \shortstack{0.022\\$[0.015,0.030]$} \\
\midrule
Full \methodname{}
& 0.528 & 0.589 & 0.469 & --- & --- \\
\bottomrule
\end{tabularx}
\end{table}
\paragraph{Results.}
With the shared workflow library and verification protocol, evidence-state
routing reaches 52.8 F1, compared with 50.0 for the query-only E5-MLP.
The paired gain is 2.8 F1 points
(95\% CI $[2.02,3.51]$). Normalized
cost decreases from 0.630 to 0.589, a 6.5\% reduction, while balanced utility
increases from 0.4370 to 0.4695. The paired utility gain is 0.0325
(95\% CI $[0.0236,0.0404]$).

Greater query-only capacity improves F1 from 49.1 for E5-4D to 50.0 for
E5-MLP and 50.8 for the frozen Qwen3-8B query controller. The latter still
trails evidence-state routing by 2.0 points
(95\% CI $[1.34,2.62]$).
These comparisons support making the retrieved evidence explicit in the
tested deployment representations. They connect workflow selection to the
evidence available after retrieval, beyond what the tested query-only
controllers recover from question representations.

\subsubsection{Joint Accuracy and Cost Decomposition of Certified Advantages}
\label{app:advantage-decomposition}

Table~\ref{tab:advantage-decomposition} separates accuracy and cost on the
deployment-policy certification fold. Accuracy gain is positive in every
deployed region and contributes 0.1133 of the 0.1334 coverage-weighted
advantage (about 85\%); none has a positive mean solely from saving cost.
Held-out audit gains are reported separately in
Table~\ref{tab:leaf-certification}.
\begin{table*}[!htbp]
    \centering
    \small
    \setlength{\tabcolsep}{5.0pt}
    \caption{\textbf{Decomposition of certified regional advantages.}
    $\Delta\mathrm{acc}$ is the paired change in token-level F1 and
    $-\lambda\Delta\overline C$ is the contribution from trajectory cost,
    so their sum is the certification-fold paired workflow advantage
    $\widehat G_r$. Shares are certification-fold leaf proportions.}
    \label{tab:advantage-decomposition}
    \begin{tabular*}{\linewidth}{@{\extracolsep{\fill}}clrrrr@{}}
        \toprule
        Region & Assigned strategy & Share
        & $\Delta\mathrm{acc}$
        & $-\lambda\Delta\overline C$
        & $\widehat G_r$ \\
        \midrule
        $R_2$ & Contradiction resolution & 7.55\% & 0.113 & 0.026 & 0.139 \\
        $R_3$ & Query repair             & 11.40\% & 0.136 & 0.025 & 0.161 \\
        $R_5$ & Multi-hop completion     & 19.05\% & 0.178 & 0.027 & 0.205 \\
        $R_6$ & Evidence denoising       & 15.35\% & 0.146 & 0.030 & 0.176 \\
        $R_7$ & Contradiction resolution & 12.70\% & 0.165 & 0.026 & 0.191 \\
        $R_8$ & Lightweight confirmation &  9.30\% & 0.129 & 0.024 & 0.153 \\
        \midrule
        \multicolumn{2}{@{}l}{Coverage-weighted contribution}
        & 75.35\% & 0.1133 & 0.0201 & 0.1334 \\
        \multicolumn{5}{@{}l}{\quad Certification-fold mean among intervened questions}
        & 0.1770 \\
        \bottomrule
    \end{tabular*}
\end{table*}

\subsubsection{Frequency-Matched Counterfactual Control}
\label{app:frequency-matched-control}

Held-out validation traces estimate each verified region's operation
marginals $p_{\mathrm{val}}(o\mid r)$ and trace-length distribution.
At test time, a scheduler receives the same probe state and region as the
full method and samples valid operations from these distributions.
It preserves regional preferences and expected length in expectation while
removing learned transition dependencies, evidence-dependent ordering, and
adaptive stopping. Executor, retriever, interface, probe, and budget are
matched across three fixed execution streams. Only accepted post-probe actions estimate
these distributions. Requested,
rejected, and initial-probe actions have separate log fields; a hard assertion
checks every executed action against its workflow mask.
\begin{table}[!htbp]
    \centering
    \small
    \setlength{\tabcolsep}{4.0pt}
    \caption{\textbf{Frequency-matched counterfactual analysis.}
    All three rows average the same three fixed execution streams on the same test
    questions. Each run first macro-averages NQ, HotpotQA, and 2WikiMultiHopQA
    equally; the table then averages those run scores. Utility uses
    $\lambda=0.1$. Main-table reference results
    retain the primary run. The counterfactual preserves the region-conditioned marginal operation and
    trace-length distributions estimated from held-out validation traces;
    learned workflow structure is removed.}
    \label{tab:workflow-structure}
    \begin{tabular*}{\linewidth}{@{\extracolsep{\fill}}lccc@{}}
        \toprule
        Method
        & F1 $\uparrow$
        & $\overline{C}$ $\downarrow$
        & $\widetilde U_{\mathrm{F1}}$ $\uparrow$ \\
        \midrule
        Bare action protocol
        & 0.4477 & 0.7740 & 0.3703 \\
        Frequency-matched control
        & 0.4826 & 0.6152 & 0.4211 \\
        \midrule
        \textbf{Full method}
        & \textbf{0.5307} & \textbf{0.5941} & \textbf{0.4713} \\
        \bottomrule
    \end{tabular*}
\end{table}
Matching marginals improves mean F1 from 0.4477 to 0.4826 and utility from
0.3703 to 0.4211. The full method retains advantages of 4.8 F1 and 5.0 utility
points while reducing mean cost from 0.6152
to 0.5941 (3.43\%). Higher F1 and utility, together with lower cost,
hold in all three seeds (Table~\ref{tab:workflow-structure-seeds}). This supports the contribution of workflow structure collectively.

\begin{table}[!htbp]
    \centering
    \small
    \setlength{\tabcolsep}{4.0pt}
    \caption{\textbf{Frequency-matched counterfactual analysis by seed.}
    Each row macro-averages the same 1,000 test questions per dataset across
    NQ, HotpotQA, and 2WikiMultiHopQA. Utility is
    $\widetilde U_{\mathrm{F1}}=\mathrm{F1}-0.1\overline C$.
    Utility and the three-seed means appear in
    Table~\ref{tab:workflow-structure}. Utilities are calculated before
    rounding the displayed F1 and cost.}
    \label{tab:workflow-structure-seeds}
    \begin{tabular*}{\linewidth}{@{\extracolsep{\fill}}rlrrr@{}}
        \toprule
        Run & Method & F1 $\uparrow$ & $\overline C$ $\downarrow$
        & $\widetilde U_{\mathrm{F1}}$ $\uparrow$ \\
        \midrule
        1 & Bare action protocol & 0.4481 & 0.7740 & 0.3707 \\
        1 & Frequency-matched control & 0.4840 & 0.6090 & 0.4231 \\
        1 & Full method & 0.5284 & 0.5890 & 0.4695 \\
        \midrule
        2 & Bare action protocol & 0.4437 & 0.7718 & 0.3665 \\
        2 & Frequency-matched control & 0.4790 & 0.6143 & 0.4176 \\
        2 & Full method & 0.5315 & 0.5925 & 0.4722 \\
        \midrule
        3 & Bare action protocol & 0.4513 & 0.7763 & 0.3737 \\
        3 & Frequency-matched control & 0.4849 & 0.6225 & 0.4226 \\
        3 & Full method & 0.5322 & 0.6008 & 0.4721 \\
        \bottomrule
\end{tabular*}
\end{table}

Across these three runs, the bare-protocol cost mean is 0.7740 and its sample
SD is 0.0023. Every row uses the same 3,000 question IDs, parser, token limits,
timeout, retry policy, and treatment of failed or truncated requests. The
question-level cost ledger stores generated-token count, retrieval count,
terminal status, and retry count before any run mean is formed; failed
attempts are charged through the recorded stopping point rather than dropped.

\subsubsection{Context-Augmented Routing under Matched Supervision}
\label{app:context-augmented-routing}

\paragraph{Inputs and scope.}
The empirical comparison evaluates the $P_1$ state router against Context-Tree
and Context-MLP.
Both controls receive
$z=[h(q,D_0);e_0]$, where
$e_0=(\mathrm{SNR},\mathrm{Cov},\mathrm{Con},\mathrm{Conf})$.
We reuse the frozen 184M encoder and its original 2,000-question
discovery-stage distillation. We mean-pool the final hidden states over
non-padding, non-special tokens in the coverage sequence and three
contradiction-pair sequences, then concatenate the four vectors. Sequence order
is coverage, $(1,2)$, $(1,3)$, $(2,3)$; tokenization, passage order, and
truncation match the original extractor. Both controls augment $e_0$ with
frozen-encoder representations of the same truncated inputs.
Encoder-visible inputs follow the original extractor specification in
Appendix~\ref{app:feature}; reused continuations follow the controls in
Appendix~\ref{app:ported-baselines}.

\paragraph{Training.}
The five workflows, frozen Qwen3-8B executor, utility, and 4,000 growing
questions are shared. Each question has four paired continuations for one
uniformly assigned workflow $w_i$ and the bare, full-registry control. Their
mean utility difference is the observed target $\widehat g_i$. Context-Tree
uses $z$ with the original fitting objective and split procedure, maximum depth
three, and minimum leaf size 120. Context-MLP has one 128-unit GELU hidden
layer, dropout 0.1, and five linear outputs. It minimizes
\[
\mathcal L(\phi)=\frac{1}{n}\sum_{i=1}^{n}
\left(f_{\phi,w_i}(z_i)-\widehat g_i\right)^2.
\]
Only the observed workflow contributes to each question's loss. We use AdamW, learning rate $10^{-3}$, weight decay $10^{-2}$, batch size 128, and
a fixed initialization stream, for at most 200 epochs. Five-fold validation within growing is
stratified by dataset and assigned workflow. Training-fold statistics
standardize features, with a standard-deviation floor of $10^{-6}$; all
continuations of a question remain together. Architecture and optimization
settings are fixed before validation. The epoch minimizing pooled out-of-fold
observed-arm squared error is selected, with earlier epochs preferred in ties;
we then refit on all growing questions. No additional development,
certification, or test outcomes enter fitting. The proposed action maximizes
predicted gain, with no intervention assigned zero gain; ties favor no
intervention, then a fixed workflow order.

\paragraph{Independent admission.}
Both controls are frozen before evaluation on a new 2,000-question
certification set, comprising 1,000 NQ and 1,000 HotpotQA questions. This set is
shared by the two controls and disjoint from all previously used construction,
development, RL, and evaluation sets. It provides the same
certification sample budget as the original $P_1$ protocol; $P_1$ and its
original decisions remain unchanged. Context-Tree certifies its own provisional
leaf assignments. Context-MLP certifies its frozen proposal groups
$A_w=\{X:\widehat w(X)=w\}$. Each nonempty proposal is paired with the bare
control using four matched continuations per arm, temperature 0.2,
top-$p=0.95$, and the original execution limits. Groups with fewer than 120
paired questions return no intervention. For supported groups, 2,000
dataset-stratified, question-level studentized max-$t$ bootstrap resamples yield
one-sided simultaneous 95\% lower bounds. Each controller uses its own group
family and critical value; only groups with positive bounds retain their
proposed workflows. Certification does not refit the controller or change its
proposed workflow. Bounds concern group-average utility gains. The MLP has at most five proposal groups; a
depth-three tree has at most eight leaves.

\paragraph{Empirical evaluation protocol and accounting.}
After admission decisions are fixed, we evaluate on the same NQ, HotpotQA, and
2WikiMultiHopQA questions and fixed per-question seeds as
Table~\ref{tab:ablation}. Missing selected-workflow or bare-control outcomes are
executed; previously computed outcomes are reused only when all settings in
Appendix~\ref{app:ported-baselines} match exactly. Test outcomes never enter
training, controller selection, or certification. We evaluate both prespecified
controls using balanced utility
$\widetilde U_{\mathrm{F1}}=\mathrm{F1}-0.1C$.
Empirical paired differences are defined as Full \methodname{} minus each
control. Their percentile 95\% CIs require 10,000 question-level resamples
within each benchmark, with identical sampled indices for both methods,
followed by equal-weight benchmark averaging. Those intervals condition on
the fixed library, fitted controllers, and evaluation seed. For each benchmark, the
evaluation additionally records intervention coverage before and after
certification. Group counts,
support, and certification outcomes are recorded separately. The two controls
share 2,000 additional certification questions outside the primary
25,600-question pool. Four matched continuations per question provide 8,000
shared bare traces and 8,000 candidate traces for each controller.
Fitting both controllers uses 0.2 GPU-hours, and their additional
evaluations use 6.3 GPU-hours, for 6.5 in total.
These costs are excluded from the
primary totals of 27.8 and 101.0 GPU-hours.
Normalized $C$ measures generation and retrieval work.

\paragraph{Results.}
Under matched paired-gain supervision, the compact state router reaches
52.8 F1, compared with 51.0 for Context-Tree and 51.6 for Context-MLP.
The paired gains are 1.8 points
(95\% CI $[1.02,2.53]$) and 1.2 points
($[0.47,1.97]$), respectively. Normalized cost is 0.589, versus 0.625 and
0.618, corresponding to reductions of 5.8\% and 4.7\%. At $\lambda=0.1$,
the paired utility gains are 0.0216
(95\% CI $[0.0128,0.0301]$) and 0.0149
($[0.0071,0.0227]$), respectively.

Under the matched supervision budget, the compact state router outperforms
both context-augmented controls in F1 and normalized cost.

\begin{table}[!htbp]
\centering
\small
\setlength{\tabcolsep}{4pt}
\caption{\textbf{Context-augmented routing under matched supervision.}
Differences are Full \methodname{} minus each control, with paired 95\%
bootstrap intervals in brackets.}
\label{tab:context-augmented-routing}
\begin{tabularx}{\linewidth}{@{}Xccccc@{}}
\toprule
Controller & F1 $\uparrow$ & $C$ $\downarrow$
& $\widetilde U_{\mathrm{F1}}$ $\uparrow$
& \shortstack{$\Delta\mathrm{F1}$\\(95\% CI)}
& \shortstack{$\Delta\widetilde U$\\(95\% CI)} \\
\midrule
Context-Tree
& 0.510 & 0.625 & 0.448 & \shortstack{0.018\\$[0.010,0.025]$} & \shortstack{0.022\\$[0.013,0.030]$} \\
Context-MLP
& 0.516 & 0.618 & 0.454 & \shortstack{0.012\\$[0.005,0.020]$} & \shortstack{0.015\\$[0.007,0.023]$} \\
Full \methodname{}
& 0.528 & 0.589 & 0.469 & --- & --- \\
\bottomrule
\end{tabularx}
\end{table}

\subsubsection{Held-Out Reliability Audit under Joint Coverage and Downside Constraints}
\label{app:joint-reliability-audit}

The independent reliability audit $N_1$ compares certification rules under
joint coverage and downside requirements. It uses 3,000 held-out
benchmark questions---1,000 each from NQ, HotpotQA,
and 2WikiMultiHopQA---selected from the remaining official validation
pools by the answer-independent rule in Appendix~\ref{app:exp-details}.
The audit preserves the naturally observed evidence-state proportions of
these questions; it does not reweight states or generate question text.
Workflow and no-intervention utilities come from the same paired
execution protocol under matched decoding streams, and no final-test
utility enters question selection or policy fitting.

\paragraph{Query-level regression and lower-tail metrics.}
For a frozen deployment rule $a$ and evaluation question $i$, let $K_i$ be the
number of matched decoding streams available in the analysis and define
\begin{align}
\Delta_i^{\mathrm{F1}}(a)
&=\frac{1}{K_i}\sum_{r=1}^{K_i}
\left[
\mathrm{F1}(\tau_{ir}^{a})
-\mathrm{F1}(\tau_{ir}^{\varnothing})
\right],\label{eq:query-regression-difference}\\
\Delta_i^{U}(a)
&=\frac{1}{K_i}\sum_{r=1}^{K_i}
\left[
U(\tau_{ir}^{a})
-U(\tau_{ir}^{\varnothing})
\right].
\label{eq:query-utility-difference}
\end{align}
We first average matched streams within a question and then give every question
equal weight. A regression is $\Delta_i^{\mathrm{F1}}(a)<0$; a severe
regression is $\Delta_i^{\mathrm{F1}}(a)\leq-0.25$. Rates use all $n$ final-test
questions as the denominator, including rejected or unsupported questions. A
fallback executes $\varnothing$ in both arms and therefore contributes exactly
zero to both differences and neither indicator. With
$m=\lceil0.05n\rceil$ and ordered utility differences
$\Delta_{(1)}^U\leq\cdots\leq\Delta_{(n)}^U$, lower-tail loss is
\begin{equation}
L_{0.05}(a)
=-\frac{100}{m}\sum_{j=1}^{m}\Delta_{(j)}^U(a).
\label{eq:query-tail-loss}
\end{equation}
All indicators and order statistics use unrounded question-level values.
Bootstrap intervals resample question IDs and keep all streams and paired arms
for a question together; continuation streams are never treated as independent
test observations.

\paragraph{Mutually exclusive splits.}
Within each dataset, the precommitted ordering assigns 200 questions to
development, 400 to certification, and 400 to final testing. The resulting
600/1,200/1,200 splits are question-disjoint after normalized-duplicate
removal. Development selects thresholds and freezes provisional candidate
assignments; certification computes simultaneous bounds for those frozen
assignments; the final test is opened once for the reported coverage, utility,
harmful-admission, and tail metrics.

\paragraph{Operational reliability criterion.}
The execution protocol fixes three independent requirements before collecting
the $N_1$ final-test outcomes: harmful admission at most 1\% of admitted test
questions, 5\% lower-tail loss at most 10 utility points, and intervention
coverage at least two thirds. The first limits routing to regions with negative
final-test mean gain, the second measures question-level downside even inside
positive-mean regions, and the third prevents a reject-most policy. The
harmful-admission cap is evaluated after routing with admitted questions as its
denominator: a controller covering 75.9\% of the 1,200-item test may therefore
route at most 9 of its 911 admitted questions to harmful regions. The remaining
requirements limit worst-tail loss to one tenth of the F1 scale and require
service on at least two of every three questions. Harmful-region count is
reported only as a diagnostic and is not a fourth constraint.

We compare global deployment, a development-selected mean gate, mean
ranking matched to the LCB policy's coverage, point-estimate tree routing,
a regional LCB gate for one workflow, and the full simultaneous-LCB map.
All controllers use the same candidate library and split roles. Each
paired record shares its initial evidence, executor budget, and decoding
stream across the workflow and no-intervention arms.

\begin{table}[!htbp]
\centering
\small
\setlength{\tabcolsep}{4.5pt}
\caption{\textbf{Reliability under joint coverage and downside constraints in the independent $N_1$ audit.}
Utility gain is the mean improvement among admitted questions; tail loss
uses all final-test questions. Harmful admission
is the fraction of admitted test questions routed to a region with negative
final-test mean gain. Query-level regression and severe regression follow
Eq.~\ref{eq:query-regression-difference}; tail loss follows
Eq.~\ref{eq:query-tail-loss}.
Reliability uses the three independent operational requirements in the text.}
\label{tab:joint-reliability-audit}
\begin{tabular*}{\linewidth}{@{\extracolsep{\fill}}lrrrrrc@{}}
\toprule
Admission rule & Coverage & \shortstack{Utility gain\\admitted} & Tail loss &
\shortstack{Harmful\\regions} &
\shortstack{Harmful\\admission} & Reliable \\
\midrule
Global workflow & 100.0\% & 3.42 & 17.86 & 3 & 29.6\% & No \\
Development mean gate & 80.8\% & 11.18 & 14.35 & 2 & 11.8\% & No \\
Matched mean ranking & 75.9\% & 11.05 & 13.41 & 2 & 9.7\% & No \\
Policy tree, point estimate & 85.5\% & 11.85 & 12.38 & 2 & 8.2\% & No \\
Single workflow + regional LCB & 58.4\% & 9.91 & 3.88 & 0 & 0.0\% & No \\
Full simultaneous LCB & 75.9\% & \textbf{14.72} &
\textbf{4.71} & \textbf{0} & \textbf{0.0\%} & Yes \\
\bottomrule
\end{tabular*}
\end{table}

Mean-gain and point-estimate admission improve average utility but exceed both
the harmful-admission and lower-tail budgets. At matched coverage, the full map
adds 3.67 conditional utility points over mean ranking, or about 2.8 points
when averaged over all final-test questions. Its overall gain is about 11.2
points, compared with about 8.4 for matched mean ranking. It reduces all query-level regressions
from 3.8\% to 0.7\%, reduces severe regressions from 1.5\% to 0.1\%, and lowers
tail loss from 13.41 to 4.71 points. The single-workflow LCB controls downside
but misses the coverage floor by 8.3 points. Among the evaluated controllers,
only the full simultaneous-LCB map satisfies all three prespecified coverage
and downside requirements in the $N_1$ audit.
The design deliberately separates the admission target from deployment safety:
simultaneous bounds certify regional expected utility, while held-out regression
and tail metrics independently audit question-level downside.

\subsubsection{Paired Information for Admission and Sample Efficiency}
\label{app:paired-supervision}

\paragraph{Data and execution.}
We examined paired supervision and admission in an auxiliary evaluation with
the frozen Qwen3-8B executor. The five workflows, evidence encoder, eight-region
$P_1$ tree, E5 index, prompts, and execution limits were held fixed.
We used the dataset versions and question-normalization rules in
Appendix~\ref{app:exp-details}. From the remaining NQ and HotpotQA official
training splits, we selected 3,000 questions per dataset. We excluded all
primary construction, development, GRPO, DeepRAG, and Context-Tree/MLP
certification IDs and their normalized-question duplicates. The fixed
answer-independent ordering ranked the eligible IDs. The first 2,000 per
dataset formed growing; the next 1,000
formed certification, giving 4,000 and 2,000 questions, respectively.

We selected separate test and audit sets from the NQ, HotpotQA, and
2WikiMultiHopQA official validation splits. After excluding all main
evaluation IDs and normalized duplicates across the allocated sets, we ranked
the remaining IDs with the same precommitted selection rule. Within each
dataset, ranks 1--1,000 formed test and 1,001--2,000 formed audit,
giving two disjoint 3,000-question sets. All assignments were fixed before
execution and remained unchanged across seeds. These auxiliary sets neither
replace the main evaluation questions nor update the deployed $P_1$ map.

Growing questions exposed one uniformly assigned workflow and bare, with four
matched continuations per arm. Assignment and question ordering were seeded
within each dataset. Growing, certification, audit, and test all used
temperature 0.2 and top-$p=0.95$.
Each pair shared initial evidence, decoding seed, and execution budget.
Final answers were scored against benchmark references using the original
normalization, aliases, and token-level F1 scorer. Actual generated-token
and retrieval counts gave $C$ under Eq.~\ref{eq:cost}, and
$U=\mathrm{F1}-0.1C$. All phases therefore share the deployment decoding
distribution; the comparison tests learning from growing traces followed by
independent admission on a disjoint fold.

\paragraph{Matched router learning.}
The outcome and paired-gain routers received identical growing observations,
four state scores, and network initialization. Both used a
$4$--$128$--$6$ State-MLP, including a bare head. For averaged arm utilities
$Y_{i,A_i}$ and $Y_{i,0}$, outcome regression fitted
$Y_{i,A_i}-0.42$ and $Y_{i,0}-0.42$. Gain regression fitted
$d_i=Y_{i,A_i}-Y_{i,0}$ and a zero bare-head target. The two head losses
received equal weight. Workflow scores were $f_w(e)-f_0(e)$ and $g_w(e)$,
respectively, with bare scored zero and preferred in ties.

Both networks used AdamW, learning rate $10^{-3}$, weight decay $10^{-2}$,
batch size 128, dropout 0.1, and at most 200 epochs. Training-fold statistics
standardized features, with a standard-deviation floor of $10^{-6}$.
Five-fold validation, stratified by dataset and assigned workflow, selected
the epoch minimizing pooled held-out contrast MSE. Ties favored earlier
epochs, followed by refitting on the entire growing subset.

We used ten fixed training/execution seeds. Per-question continuation seeds
were deterministically derived from the question ID, master seed, and
continuation index and shared across arms.
Growing and deployment records were cached separately.
For each seed, the six-arm certification bank and single-continuation
six-arm test bank were materialized once and reused across router fits and
growing budgets; the four-continuation audit bank was shared across seeds.
For each master seed, growing budgets
$250,500,750,1000,1500,2000,3000,4000$ used nested, dataset-balanced subsets
of the same ordered growing pool. The two routers shared assignments,
continuations, validation folds, and held-out banks within each seed.

\paragraph{Independent admission and audit.}
We froze each fitted router before grouping certification questions by its
proposed workflow. Groups with fewer than 120 questions returned bare.
For supported groups, 2,000 dataset-stratified, question-level studentized
max-$t$ resamples provided simultaneous one-sided 95\% lower bounds over
at most five non-bare proposal groups. The bootstrap seed was $1000s+n$
for master seed $s$ and growing budget $n$. A nonpositive bound rejected
the proposal without selecting another workflow. Test evaluation then used
one continuation per arm and equal-weight averaging over the three datasets.
Contrast MSE used the same uniformly assigned held-out workflow for both
routers, selected without reference to their predictions or test outcomes.

The independent audit bank contained four deployment continuations for all
five workflows and bare, with a fixed master stream. Within each fixed
region, we estimated $\widehat G^{\mathrm{audit}}_\ell(w)$ as the mean
paired utility difference, setting the bare gain to zero. Audit outcomes
were withheld from training, epoch selection, candidate selection, and
certification. Empirical conditional-oracle regret was
\[
\widehat{\mathcal R}_{\mathrm{audit}}
=\frac{100}{n}\sum_{i=1}^{n}
\left[\max_{w\in\mathcal W\cup\{\varnothing\}}
\widehat G^{\mathrm{audit}}_{\ell(i)}(w)
-\widehat G^{\mathrm{audit}}_{\ell(i)}(\widehat w_i)\right].
\]
Here $\widehat w_i$ is the router's pre-admission proposal. The same
independently estimated regional gains defined negative assignments in
Appendix~\ref{app:fixed-library-control}.

\begin{table}[!htbp]
\centering\small
\setlength{\tabcolsep}{5pt}
\caption{\textbf{Matched learning and admission diagnostics.}
One utility point equals $0.01U$. Learning entries are mean $\pm$ SD over
ten matched training/execution seeds. Bound margins are mean $\pm$ SD over
120 outer question-level bootstrap repetitions of the augmented fixed-candidate
certification bank, each using 2,000 inner max-$t$ resamples. Positive-region admission
uses the six regions with positive means in the independent audit bank.
Both learning controls use paired admission.}
\label{tab:paired-compact}
\begin{tabularx}{\linewidth}{@{}Xcc@{}}
\toprule
\multicolumn{3}{l}{\textit{(a) Final-policy utility gain over bare}}\\
Growing questions & Outcome router & Paired-gain router\\
\midrule
1,500 & $7.10\pm0.62$ & $8.92\pm0.42$\\
4,000 & $8.77\pm0.46$ & $9.62\pm0.34$\\
\addlinespace[3pt]
\multicolumn{3}{l}{\textit{(b) Fixed-region inference, 2,000 certification questions}}\\
Metric & Covariance ignored & Covariance retained\\
\midrule
Estimate-to-LCB margin (points) & $3.98\pm0.10$ & $1.53\pm0.05$\\
Positive-region admission (\%) & 30.7 & 99.4\\
\bottomrule
\end{tabularx}
\end{table}

\begin{figure}[!htbp]
\centering
\includegraphics[width=\linewidth]{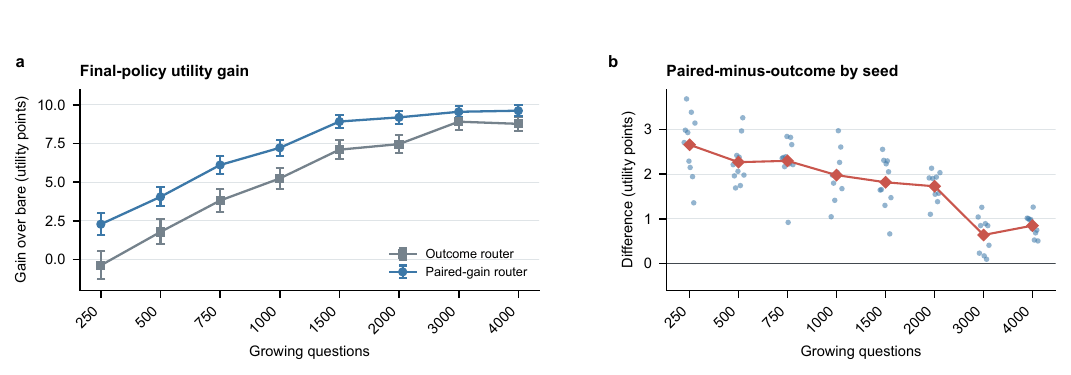}
\caption{\textbf{Sample efficiency under paired admission.}
The same ten training/execution seeds and nested growing budgets are used for
both routers. (a) Final-policy utility gain over bare; markers show seed means
and error bars show sample SD across ten seeds. (b) Each dot is a matched-seed
paired-minus-outcome utility difference at the indicated budget; diamonds
show the mean. Lines connect budget summaries without smoothing. The 1,500-
and 4,000-question summaries are reported in Table~\ref{tab:paired-compact}a.}
\label{fig:paired-sample-efficiency}
\end{figure}

At 4,000 growing questions, outcome regression retained 91.2\% of the paired
router's mean utility improvement (Table~\ref{tab:paired-compact}a).
The paired router's mean gain at 1,500 questions exceeded the outcome router's
mean at 4,000. This comparison used 62.5\% fewer growing questions, while
holding the 2,000-question certification budget fixed.
Across all eight growing budgets, paired-gain routing has higher mean
post-admission utility (Figure~\ref{fig:paired-sample-efficiency}). At 1,500
and 4,000 questions, its advantages over outcome regression are 1.82 and
0.85 utility points, respectively.

\paragraph{Admission precision.}
We next compared uncertainty estimates while holding the eight regions and
one candidate fixed. The candidate minimized the support-weighted root mean
square of the eight growing-fold gain estimates, with ties resolved by the
fixed library order. It was selected before certification or audit outcomes
were accessed. This selected a near-boundary contrast for the precision study.
The fixed candidate is evidence denoising. This auxiliary analysis augments
the primary certification and test question IDs with that candidate under the
same four matched streams. Bare outcomes and the existing $R_6$ candidate
outcomes are reused; 6,772 certification and 10,108 test candidate
continuations are additional. The fixed-candidate certification comparison
therefore contains 16,000 candidate/control continuations, but these are not
the primary map-certification ledger. The additional executions are excluded
from the one-pipeline adaptation total.

We drew 120 outer bootstrap samples, preserving dataset-by-region counts and
keeping all continuations of a question together. Each outer sample used
2,000 inner studentized max-$t$ resamples for simultaneous one-sided 95\%
lower bounds; regions with fewer than 120 distinct original questions
remained unsupported. For outer repetition $r=0,\ldots,119$, the outer
and inner seeds were $2026092100+r$ and $2026100100+r$.
The paired procedure resampled workflow and bare together. The
covariance-ignored control resampled arms separately and used the sum of
their marginal variances, leaving point estimates unchanged.

Margins were averaged across supported regions within each repetition.
Positive-region admission measured the fraction of the six supported regions
with positive independent-audit mean gain that received a positive bound.
Retaining covariance reduced the mean margin by 61.6\% and increased
admission from 30.7\% to 99.4\% (Table~\ref{tab:paired-compact}b).
Covariance-aware outcome inference gave the same bounds as paired inference
on the same observations.

\subsubsection{Certification Beyond Reduced Intervention}
\label{app:admission-control}

We then compared admission rules at matched intervention counts using the
same frozen regions, candidate, and augmented fixed-candidate certification
and test banks.
Each of 1,000 outer paired-bootstrap repetitions resampled certification
questions within dataset-by-region strata and test questions within datasets.
All arm outcomes and continuation replicates remained attached to their
question. These repetitions measured resampling variability conditional on
the fixed executor, library, regions, and recorded outputs.

Independent deterministic streams were used for certification, test, and
inner bootstrap resampling. Each certification sample used 2,000 studentized
max-$t$ resamples, retaining the original 120-question support rule.
The same inner draws supplied 90\%, 95\%, and 99\% simultaneous bounds
over the supported frozen regions. Candidates were never reselected.

The mean-gain control intervened on exactly the same number of test questions
as the 95\% rule within each repetition. It ranked questions by decreasing
certification-fold regional mean gain. A precommitted random ordering resolved
ties. Matching used test states without test outcomes.

\begin{table}[!htbp]
\centering
\small
\setlength{\tabcolsep}{4pt}
\caption{\textbf{Admission at matched intervention counts.}
Means over 1,000 paired-bootstrap repetitions of the augmented fixed-candidate
certification and test banks. Utility is reported relative to mean-gain
admission. Query-level regression and severe regression follow
Eq.~\ref{eq:query-regression-difference}; tail loss follows
Eq.~\ref{eq:query-tail-loss}; all rates
use the full test set as the denominator and include zero-valued fallback.}
\label{tab:admission-control}
\begin{tabularx}{\linewidth}{@{}Xrrrrr@{}}
\toprule
Rule & Intervene (\%) & $\Delta U$ vs. mean & Regress (\%) & Severe (\%) & Tail loss \\
\midrule
Mean-gain threshold
& 75.31 & 0.00 & 1.58 & 0.72 & 9.04 \\
Simultaneous LCB, 95\%
& 75.31 & $+0.64$ & 0.74 & 0.21 & 5.85 \\
\bottomrule
\end{tabularx}
\end{table}

At matched intervention counts, the 95\% rule improves both mean utility and
query-level downside relative to the mean-gain threshold
(Table~\ref{tab:admission-control}). It reduces all regressions by 53.2\%,
severe regressions by 70.8\%, and 5\% tail loss by 35.3\%. The rule repairs
2.16\% of test answers and regresses 0.74\%; repairs
change $\mathrm{F1}<1$ to $\mathrm{F1}=1$. Both percentages use all test
questions as the denominator. Using shared outer-bootstrap indices, the
LCB-minus-mean differences are $+0.64$ utility points (95\% CI
$[0.39,0.89]$), $-0.84$ percentage points for regression
($[-1.08,-0.61]$), $-0.51$ points for severe regression
($[-0.67,-0.35]$), and $-3.19$ tail-loss points ($[-3.86,-2.52]$).

We assessed null calibration separately by centering the certification paired
differences within each dataset-by-region stratum. The centered bank defined
an empirical null with zero stratum means. We drew 1,000 further outer
bootstrap samples from this bank using independent deterministic streams and
reapplied the LCB admission rule. No-admission rates were 89.4\%,
95.3\%, and 98.8\% at nominal levels of 90\%, 95\%, and 99\%.
The 95\% rule admitted at least one region in 47 of 1,000 null resamples,
or 4.7\% (95\% Wilson interval, 3.6--6.2\%). The calibration summarized
rejection under the centered empirical null, conditional on the recorded
certification sample.

\subsubsection{Fixed-Library Deployment Components}
\label{app:fixed-library-control}

Finally, we held the five workflows, four state scores, and eight regions
fixed while varying the deployment rule. This comparison reused the auxiliary
4,000/2,000/3,000 growing, certification, and test questions from
Appendix~\ref{app:paired-supervision}, with the same ten training/execution
seeds. Growing exposed one uniformly assigned candidate and bare per question.
We selected global or regional candidates using the inverse-probability-weighted
growing-fold gains in Appendix~\ref{app:verify-protocol}, then froze those
choices before certification.

Following SkillGen's paired net-gain gate~\citep{skillgen}, we first evaluated
a utility-adapted positive-mean rule for one globally selected workflow.
It admitted that workflow everywhere when its overall certification mean was
positive. Regional gating retained the same workflow only in regions with
positive certification means. After regional workflow selection, a
development-threshold control chose a cutoff from
$\{0,0.002,0.004,0.008,0.016\}$ before test evaluation. A second mean-based
control ranked the frozen assignments by certification-fold regional mean gain
and retained assignments until matching the simultaneous-LCB policy's
intervention count. The final control instead admitted assignments with
positive simultaneous one-sided 95\% lower bounds, using 2,000 max-$t$
resamples from a deterministic stream.
Coverage matching used only frozen test-state frequencies and certification
scores; no test outcome entered ranking or count matching.
Unsupported or rejected assignments returned bare.

Each controller accessed only its frozen candidate and bare during
certification. Four continuations per arm gave 32,000 exposed growing
continuations and 16,000 certification continuations per controller and seed.
The shared certification bank recorded all six actions, totaling 48,000
continuations, without exposing unselected outcomes to a controller.
Test recorded one continuation per action; the separate audit bank recorded
four. Thus, matching controller access did not equate total collection cost
with one controller's budget. Auxiliary collection and fitting were accounted
separately from the primary 27.8 and 101.0 GPU-hour totals. No target-executor
data entered this Qwen3-8B comparison or updated the main transfer map.

\begin{table}[!htbp]
\centering
\small
\setlength{\tabcolsep}{4pt}
\caption{\textbf{Deployment controls sharing the candidate library.}
Means over the same ten training/execution seeds as the paired-learning
comparison; gain is in utility points. Negative assignments are the percentage
of all test questions assigned a workflow with negative independent-audit mean
gain in its region. The denominator includes fallback questions, whose assigned
gain is zero. Regression and severe regression are query-level outcomes defined
in Eq.~\ref{eq:query-regression-difference}; tail loss follows
Eq.~\ref{eq:query-tail-loss}.}
\label{tab:fixed-library-control}
\begin{tabularx}{\linewidth}{@{}Xrrr@{}}
\toprule
Deployment rule & Intervene (\%) & $\Delta U$ & Negative (\%) \\
\midrule
Global net-gain gate
& 100.00 & 3.35 & 23.83 \\
Same candidate + regional gate
& 76.17 & 7.15 & 0.00 \\
Regional selection + dev. mean threshold
& 77.21 & 9.58 & 1.24 \\
Regional selection + matched mean ranking
& 75.93 & 9.14 & 2.43 \\
Regional selection + simultaneous LCB
& 75.93 & 9.92 & 0.00 \\
\bottomrule
\end{tabularx}
\end{table}

Regional gating increased mean gain from 3.35 to 7.15 points while retaining
the same workflow. Regional selection with the development-selected mean
threshold increased it to 9.58 points. At the same 75.93\% intervention
coverage, simultaneous-LCB admission increases utility from 9.14 to 9.92
points and reduces negative assignments from 2.43\% to zero
(Table~\ref{tab:fixed-library-control}). The paired utility difference is
$+0.78$ points (95\% CI $[0.51,1.05]$). The two rules differ in two boundary
regions: matched mean ranking retains weakly supported assignments, whereas
the simultaneous bound replaces them with better-supported assignments at the
same test-set intervention count. On the same paired records, query-level
regressions fall from 1.61\% to 0.68\%, severe regressions from 0.73\% to
0.18\%, and 5\% tail loss from 8.37 to 5.15 points. The corresponding paired
reductions are 0.93 percentage points ($[0.69,1.17]$), 0.55 percentage points
($[0.38,0.72]$), and 3.22 tail-loss points ($[2.56,3.88]$). This $P_1$
contribution is included in the $P_1$ cluster of the cross-map analysis below.
The fixed-library comparison separated regional gating from candidate
selection, while Appendix~\ref{app:admission-control} examined admission
uncertainty at matched intervention counts. These adapted controls are
distinct from the native SkillGen comparison in
Table~\ref{tab:recent-skill-methods}.

\subsubsection{Cross-Map Split-Sensitivity Analysis}
\label{app:cross-map-admission}

The fixed $P_1$ map shows a clear LCB advantage over matched regional mean
ranking. We test whether that difference persists by repeating the
matched-coverage comparison on thirteen fitted maps: the three end-to-end
reconstructions $P_1$--$P_3$ and ten redraws of the growing/certification
partition. The three reconstructions use independently built libraries and
execution ledgers. The ten redraws share the $P_1$ workflow library and
held-out paired execution ledger and therefore quantify split sensitivity
rather than independent pipeline reconstruction. Each fitted map freezes its
assignments before evaluation; matched mean ranking is constrained to the LCB
policy's intervention count.

\begin{table}[!htbp]
\centering
\scriptsize
\setlength{\tabcolsep}{2.5pt}
\caption{\textbf{Cross-map certification results with nested dependence.}
Differences are LCB minus matched mean ranking. Utility is in points; positive
regression and tail reductions mean lower query-level downside under LCB.
Regression uses Eq.~\ref{eq:query-regression-difference}; tail loss uses
Eq.~\ref{eq:query-tail-loss}.
Bracketed values are paired 95\% intervals for the fixed $P_1$ map. Counts
indicate favorable end-to-end reconstructions, and the all-fitted row reports
the signs of the hierarchical cluster-weighted estimates. The hierarchical
block bootstrap treats $P_1$--$P_3$ as top-level clusters, samples redraws only
within the $P_1$ cluster, and resamples question IDs within their execution
ledgers; redraws do not count as independent replications.}
\label{tab:cross-map-admission}
\begin{tabularx}{\linewidth}{@{}Xccccc@{}}
\toprule
Scope & Maps & $\Delta U$ & Regress. reduction & Severe reduction & Tail-loss reduction \\
\midrule
Fixed $P_1$ map & 1 & $+0.780\ [0.510,1.050]$ &
$0.93\ [0.69,1.17]$ & $0.55\ [0.38,0.72]$ & $3.22\ [2.56,3.88]$ \\
End-to-end reconstructions & 3 & $+0.783$ (3/3) & 3/3 & 3/3 & 3/3 \\
All fitted maps (cluster weighted) & 13 & Positive & Positive & Positive & Positive \\
\bottomrule
\end{tabularx}
\end{table}

LCB and matched ranking differ on all three end-to-end reconstructions and on
nine of the ten partition redraws. Every end-to-end reconstruction favors LCB
in mean utility, regression rate, severe-regression rate, and 5\% tail loss.
Across all fitted maps, the hierarchical analysis gives positive
cluster-weighted improvements on all four outcomes
(Table~\ref{tab:cross-map-admission}). The agreement between regional-mean and
query-level metrics shows that the certification advantage is not produced by
regional averaging alone. The end-to-end row supplies the independent
replication evidence; the ten $P_1$ redraws establish split sensitivity without
inflating the independent-replication count.

\subsection{Learned Strategy Profiles}
\label{sec:learned-workflow-analysis}

\begin{figure}[!htbp]
    \centering
    \includegraphics[width=\textwidth]{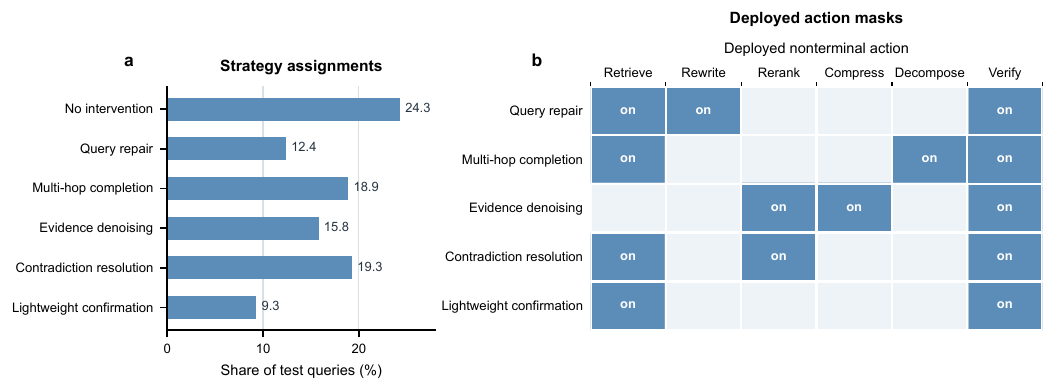}
    \caption{\textbf{Learned strategy profiles.}
    \textbf{(a)} Assignment proportions of no intervention and the five verified strategies.
    \textbf{(b)} Deployed nonterminal action masks. Each marked cell denotes
    one operation exposed to that workflow. The common initial probe and
    terminal actions are excluded. Assignment proportions are macro-averaged
    over NQ, HotpotQA, and 2WikiMultiHopQA.
}
    \label{fig:learned-workflow-structure}
\end{figure}

All five default candidates occupy certified regions. Their post-hoc labels
describe targeted deficiencies and observed operations, and are neither
discovery inputs nor router classes. At eight candidates, two are pruned
because they occupy no certified region.
Figure~\ref{fig:learned-workflow-structure} reports routing proportions and
deployed action masks; Table~\ref{tab:workflow-json} gives the corresponding
guidance. The frequency-matched control above tests the contribution beyond
the marginal assignment proportions.

\subsection{RL Execution under Verified Strategies}
\label{app:rl-execution}

We freeze the library, tree, certified assignments, and per-question routing,
and train only the executor. Development-trace diagnostics are excluded from
rewards, tree construction, and certification.
\begin{table}[!htbp]
    \centering
    \small
    \setlength{\tabcolsep}{4.0pt}
    \caption{\textbf{Execution quality under fixed verified assignments.}
    Action and termination statistics are macro-averaged over NQ and HotpotQA
    development traces. F1 is the mean over NQ, HotpotQA, and
    2WikiMultiHopQA test questions.}
    \label{tab:rl-execution-quality}
    \begin{tabularx}{\linewidth}{@{}Xrr@{}}
        \toprule
        Metric & Frozen & +RL \\
        \midrule
        Strategy adherence $\uparrow$       & 91.4\% & 96.8\% \\
        Evidence-responsive actions $\uparrow$ & 74.8\% & 82.6\% \\
        Evidence-dependent termination $\uparrow$ & 79.6\% & 87.1\% \\
        Test F1 $\uparrow$                  & 0.528 & 0.551 \\
        \bottomrule
    \end{tabularx}
\end{table}
An episode adheres if it uses only exposed actions and satisfies at least one
assigned dependency. An evidence-responsive action reduces its targeted
deficiency by at least 0.05 in the next measured state or directly produces a
supported terminal answer. Termination is evidence-dependent if the executor answers after the last
useful evidence update or abstains when no available operation improves the
audited continuation return.
GRPO improves adherence by 5.4 points, evidence responsiveness by 7.8 points,
and appropriate termination by 7.5 points. F1 rises from 0.528 to 0.551 under
fixed routing.

\subsection{Additional Cross-Model Transfer Details}
\label{app:backbone-robustness}

The Qwen3-8B library, evidence encoder, E5 index, tree, thresholds, and leaf
actions are frozen when the executor changes; only Conf is recomputed.
Discovery and verification both use the frozen Qwen3-8B checkpoint; the
resulting workflows and assignments are reused directly in the transfer rows.
Qwen3-32B tests transfer to a larger executor within the same family, while
GPT-5.4 tests cross-family transfer. Neither target executor contributes to
construction of the transferred map. GPT-5.4 exposes first-token log
probabilities for the same closed-book confidence computation.

These rows measure gains over each target executor's bare protocol. They
establish empirical reuse benefits, without establishing superiority over
external methods on those executors or transferring source certificates. The deployment rule therefore separates transferable workflow
structure from admission validity: material executor or domain changes retain
the workflow library and recertify its assignments on the target distribution.

\paragraph{Common evaluation and aggregation.}
Tables~\ref{tab:backbone-robustness} and~\ref{tab:transfer-routing}
use the same 3,000 fixed evaluation IDs, comprising 1,000 questions each from
NQ, HotpotQA, and 2WikiMultiHopQA. They use the primary run,
the frozen $P_1$ map, and one matched continuation per arm and question
under temperature 0.2 and top-$p=0.95$. A no-intervention decision reuses
the identical bare-control trajectory, so its paired utility difference is zero.
Scores and costs are first averaged within each benchmark and then equally
across benchmarks. Routing shares and conditional gains use the same weights.
These are single-run summaries; Table~\ref{tab:statistical-summary}'s
seed-averaged tests retain their separate three-seed protocol.

For a fixed executor, let $a_i=\mathbf 1\{M(e_i)\ne\varnothing\}$,
$\omega_i=1/(3n_{d(i)})$, and
$\delta u_i=\mathrm{F1}^{M}_i-\mathrm{F1}^{\varnothing}_i
-0.1(C^{M}_i-C^{\varnothing}_i)$, where $n_{d(i)}=1{,}000$.
For the paired question records,
\begin{equation}
\rho=\sum_i\omega_i a_i,\qquad
g_{+}=\frac{\sum_i\omega_i a_i\delta u_i}{\rho},\qquad
\Delta\overline U=\sum_i\omega_i\delta u_i=\rho g_{+}.
\label{eq:transfer-gain-accounting}
\end{equation}

\begin{table}[!htbp]
\centering
\small
\setlength{\tabcolsep}{3.8pt}
\caption{\textbf{Cross-executor transfer of a source-certified workflow map.}
The library, encoder, tree, thresholds, and certified leaf actions are frozen
from the Qwen3-8B construction; only $\mathrm{Conf}_0$ is recomputed. Results are
macro-averaged over NQ, HotpotQA, and 2WikiMultiHopQA under matched budgets.
Every target-executor row uses the 8B-derived map; no row uses RL. $\Delta$ is
measured against the same backbone's bare protocol. Scores, costs, routing
shares, and conditional gains follow Eq.~\ref{eq:transfer-gain-accounting}.}
\label{tab:backbone-robustness}
\begin{tabular*}{\textwidth}{@{\extracolsep{\fill}}llccccc@{}}
\toprule
Executor & Control & F1 $\uparrow$ & $\overline C$ $\downarrow$
& $\widetilde U_{\mathrm{F1}}$ $\uparrow$ & $\Delta$F1 & $\Delta\overline C$ \\
\midrule
Qwen3-8B
& Bare protocol & 0.4481 & 0.7740 & 0.3707 & $0.0$ & $0.0\%$ \\
& \textsc{\methodname{}} (in-domain) & 0.5284 & 0.5890 & 0.4695 & $+8.0$ & $-23.9\%$ \\
\addlinespace
Qwen3-32B
& Bare protocol & 0.5122 & 0.8614 & 0.4261 & $0.0$ & $0.0\%$ \\
& \textsc{\methodname{}} (map from 8B) & 0.5738 & 0.6086 & 0.5129 & $+6.2$ & $-29.3\%$ \\
\addlinespace
GPT-5.4
& Bare protocol & 0.5478 & 0.8257 & 0.4652 & $0.0$ & $0.0\%$ \\
& \textsc{\methodname{}} (map from 8B) & 0.6012 & 0.5375 & 0.5474 & $+5.3$ & $-34.9\%$ \\
\bottomrule
\end{tabular*}
\end{table}
For Qwen3-8B, the primary-run bare and mapped means are
$(0.4481,0.7740)$ and $(0.5284,0.5890)$ for (F1,cost). They give utilities
0.3707 and 0.4695, and an overall utility gain of 0.0988,
matching Table~\ref{tab:transfer-routing}.
F1 gains are 8.0, 6.2, and 5.3 points on Qwen3-8B, Qwen3-32B, and GPT-5.4;
cost reductions range from 23.9\% to 34.9\%. As mean Conf rises from 0.41 to
0.60, no-intervention routing rises from 24.3\% to 34.0\% through
Conf-gated regions. Evidence-gated share stays at 47.5\%, because SNR, Cov,
and Con remain fixed (Table~\ref{tab:transfer-routing}).

Qwen3 provides next-token \texttt{Yes}/\texttt{No} logits without token generation;
GPT-5.4 uses the one-token diagnostic in Appendix~\ref{app:feature}.
The Qwen3-8B timing conversion applies only to that local serving configuration.
GPT-5.4 accounting includes the diagnostic request, its full input prompt,
and its output token in both matched arms; the bare arm does not use the score.
\begin{table}[!htbp]
\centering
\small
\setlength{\tabcolsep}{3.2pt}
\caption{\textbf{Routing under the frozen 8B-derived map.}
Intervened $\mathrm{Conf}_0$-gated regions are $R_5$ and $R_8$; evidence-gated regions are
$R_2$, $R_3$, $R_6$, and $R_7$. The final column is conditional mean
paired utility gain $g_+$ from Eq.~\ref{eq:transfer-gain-accounting}, using
the same primary-run outputs as Table~\ref{tab:backbone-robustness}.
Overall and conditional gains are aggregated from the same paired records and
reported to four decimals.}

\label{tab:transfer-routing}
\begin{tabular*}{\linewidth}{@{\extracolsep{\fill}}lcccccc@{}}
\toprule
Executor
& $\varnothing$
& $\mathrm{Conf}_0$-gated
& Evidence-gated
& Mean $\mathrm{Conf}_0$
& $\Delta\overline U$ & \shortstack{Conditional\\gain $g_+$} \\
\midrule
Qwen3-8B & 24.3\% & 28.2\% & 47.5\% & 0.41 & 0.0988 & 0.1305 \\
Qwen3-32B & 30.0\% & 22.5\% & 47.5\% & 0.53 & 0.0869 & 0.1241 \\
GPT-5.4 & 34.0\% & 18.5\% & 47.5\% & 0.60 & 0.0822 & 0.1246 \\
\bottomrule
\end{tabular*}
\end{table}

\subsubsection{GPT-5.4 Cost Accounting}
\label{app:gpt54-serving}

\paragraph{Cost accounting.}
At standard uncached prices of US\$2.50/M input and US\$15/M output tokens\footnote{\url{https://developers.openai.com/api/docs/models/gpt-5.4}},
$B_{\mathrm{api}}=(2.5N_{\mathrm{in}}+15N_{\mathrm{gen}})/10^6$ and
$C_{\mathrm{bill}}=B_{\mathrm{api}}/B_{\mathrm{bare}}$.
The bare/map means are 6,200/5,465 input tokens, 846/549 generated
tokens, 3.18/2.44 retrievals, and 5.2/4.1 API requests.
Input totals sum the complete serialized prompt of every request, including
repeated evidence and history.
Each arm's totals already include one confidence request and one diagnostic
output token per query. Thus continuation-only means are 845/548 output tokens
and 4.2/3.1 requests. The diagnostic is charged once per arm, including when a routed
policy returns no intervention; no separate confidence surcharge is added.
These totals give US\$28.19/21.90 per 1,000 queries.
Component-based latency is computed from the reported resource counts.
The displayed model uses $\alpha_{\mathrm{model}}=0.32$ seconds/request
and $\beta_{\mathrm{model}}=0.016$ seconds/token. Calibration fits
$T_i=\widehat\alpha+\widehat\beta N_{\mathrm{gen},i}$ jointly by nonnegative
least squares. The reporting convention is
$\alpha_{\mathrm{model}}=\operatorname{round}(\widehat\alpha,2)$ and
$\beta_{\mathrm{model}}=\operatorname{round}(\widehat\beta,3)$.
All modeled times, including $T_{\mathrm{ref}}$, use these displayed coefficients.

\paragraph{Calibration record and protocol.}
Joint fitting over 660 timed requests gives
$\widehat\alpha=0.32365428$ seconds/request and
$\widehat\beta=0.01632580$ seconds/token, with residual RMSE 0.18843 seconds.
Rounding to two and three decimal places, respectively, gives the 0.32 and
0.016 coefficients used in every latency calculation below.

We used \texttt{/v1/chat/completions}, snapshot \texttt{gpt-5.4-2026-03-05},
standard service tier, \texttt{reasoning\_effort=none}, temperature 0.2,
and top-$p=0.95$. The first 30 questions in each fixed NQ/HotpotQA development
set provided 60 questions. Bare and map prompts at output caps
$\{32,64,128,256,512\}$ provided 600 task requests; one confidence request per
question added 60 under Appendix~\ref{app:feature}'s diagnostic settings.
The fitting sample comprises 660 successful timed requests and excludes
all 50 warm-up requests. Timing used a persistent client, concurrency 1,
streaming, and returned usage enabled. Failed attempts were recorded separately.
We fitted dispatch-to-final-content time against actual output-token counts, with
equal weight per successful request. The per-request output-token counts and
timings form the calibration record.

The request term represents transport, queueing, and prefill; generation,
retrieval, and encoder time are counted separately. Client-side idle time is
excluded. The following component model computes end-to-end latency:

\[
T_{\mathrm{e2e}}=0.32N_{\mathrm{req}}+0.016N_{\mathrm{gen}}
             +0.041N_{\mathrm{ret}}+0.0061I_{\mathrm{enc}}\quad\text{seconds}.
\]
Here $I_{\mathrm{enc}}=0$ for the bare comparator and 1 for routed policies,
including routed no-intervention decisions. Thus the bare/map latencies are
15.33038/10.20214 seconds, respectively.
\begin{table}[!htbp]
\centering\small
\setlength{\tabcolsep}{3.5pt}
\caption{\textbf{Reported GPT-5.4 reference results and accounting.}
F1 is retained from Table~\ref{tab:backbone-robustness}; costs use the reported
mean counts and standard uncached text-token rates. Latency is computed
from the displayed component coefficients and resource counts.}
\label{tab:gpt54-serving}
\begin{tabular*}{\linewidth}{@{\extracolsep{\fill}}lrrrrr@{}}
\toprule
System & F1 & $\overline C$ & $C_{\mathrm{bill}}$ & API US\$/1k & E2E latency (s) \\
\midrule
Bare protocol & 0.548 & 0.826 & 1.000 & 28.19 & 15.330 \\
\textsc{\methodname{}} & 0.601 & 0.538 & 0.777 & 21.90 & 10.202 \\
\bottomrule
\end{tabular*}
\end{table}
The accounting gives 22.3\% lower API expenditure and 33.5\% lower
latency under the stated component-based model. The reported
three-benchmark test contains 3,000 questions, while
Table~\ref{tab:statistical-summary} reports the seed-averaged GPT-5.4 gain
of 4.78 F1 points with 95\% CI $[3.92,5.66]$ points.

\subsubsection{Routing-Matched Evaluation of Certification Criteria}
\label{app:criterion-comparison}

\paragraph{Experimental setup.}
We compare three admission rules on 4,000 growing and 2,000 certification
records from two datasets, and 3,000 test records from three datasets. The test records are the
fixed evaluation questions in Table~\ref{tab:evaluation-sets}: 1,000 each from
NQ, HotpotQA, and 2WikiMultiHopQA. They retain the main evaluation's dataset
revisions, exclusions, deterministic ID ordering, and answer-independent
selection rule. For the GPT-5.4 criterion evaluation, we hold SNR, Cov, Con,
and the tree fixed and recompute only Conf. Applying the frozen thresholds therefore
preserves membership in the evidence-only regions $R_2,R_3,R_6,R_7$ and the
totals of the two confidence-split branches, while allowing assignments to
change only within $(R_1,R_8)$ and $(R_4,R_5)$. The resulting leaf counts yield
the reference routing proportions in Table~\ref{tab:transfer-routing}; no
answer or criterion outcome is used to select or reweight test records.
The eight-leaf tree and five-workflow library remain fixed during the comparison.
The auxiliary growing and certification folds use, respectively, 2,000/1,000
unused NQ training IDs and 2,000/1,000 unused HotpotQA training IDs. A fixed
answer-independent permutation is applied after excluding every primary
discovery, growing, certification, GRPO, development, and evaluation ID and
every normalized-question duplicate. These 6,000 auxiliary question IDs are
therefore disjoint from all source-map construction folds.
Within the auxiliary study, all criteria share the same question IDs, initial
evidence, and frozen evidence-only features; target-executor confidence is
computed once before applying the three admission rules.
Growing selects one candidate per leaf; all three rules certify that candidate,
with no candidate reselection from certification outcomes.
Here $\mathrm{Acc}$ uses the token-level F1 definition in
Appendix~\ref{app:verify-protocol}; the test score is the equally weighted
mean of the NQ, HotpotQA, and 2WikiMultiHopQA stratum means. Resource costs are
calculated from logged integer counts.
The auxiliary analysis uses separate target-side continuations for growing,
certification, and criterion testing. Its test positions and routing states
match the main evaluation, while its outcome records and admission policies
are separate. It neither updates the transferred 8B map nor contributes to
Table~\ref{tab:backbone-robustness}. Certification averages paired question-level
gains within each leaf over its NQ and HotpotQA questions.

\paragraph{Criterion comparison.}
The first alternative replaces normalized
generation-and-retrieval cost with normalized end-to-end latency,
\begin{equation}
C_{\mathrm{lat}}(\tau)
=\frac{T_{\mathrm{e2e}}(\tau)}{T_{\mathrm{ref}}},
\qquad
U_{\mathrm{lat}}(\tau)
=\mathrm{Acc}(\tau)-\lambda_{\mathrm{lat}}C_{\mathrm{lat}}(\tau),
\qquad \lambda_{\mathrm{lat}}=0.1.
\label{eq:latency-utility}
\end{equation}
Regional deployment again requires a positive lower confidence bound on the
paired gain in $U_{\mathrm{lat}}$. This criterion preserves the original linear
accuracy--resource trade-off while expressing resource use in seconds rather
than generated-token and retrieval units.

The second alternative removes scalar utility altogether. For workflow $w$ at
evidence state $e$, define the paired improvement vector
\begin{equation}
\mathbf g(w\mid e)=
\begin{bmatrix}
\mathbb E[\mathrm{Acc}(\tau^w)-\mathrm{Acc}(\tau^\varnothing)\mid e]\\
\mathbb E[(B_{\mathrm{api}}(\tau^\varnothing)-B_{\mathrm{api}}(\tau^w))
/B_{\mathrm{api}}(\tau^\varnothing)\mid e]\\
\mathbb E[(T_{\mathrm{e2e}}(\tau^\varnothing)-T_{\mathrm{e2e}}(\tau^w))
/T_{\mathrm{e2e}}(\tau^\varnothing)\mid e]
\end{bmatrix}.
\label{eq:pareto-gain}
\end{equation}
The resource components average per-record relative reductions.
Let $L_j(w\mid e)$ be the
component-wise lower confidence bounds and prespecify
$\boldsymbol\epsilon=(0.005,0.02,0.02)$. The Pareto-safe set is
\begin{equation}
\mathcal W_{\mathrm{safe}}(e)=
\left\{w\in\{w^*(e)\}:
L_j(w\mid e)\geq-\epsilon_j\ \forall j,
\quad \max_j L_j(w\mid e)>0\right\}.
\label{eq:pareto-safe}
\end{equation}
The Pareto rule admits the frozen candidate only when it belongs to the
safe set; otherwise it returns no intervention:
\begin{equation}
\pi_{\mathrm{P}}(e)=
\begin{cases}
w^*(e), & w^*(e)\in\mathcal W_{\mathrm{safe}}(e),\\[5pt]
\varnothing, & \text{otherwise}.
\end{cases}
\label{eq:pareto-policy}
\end{equation}
Unlike either scalar utility, this rule requires component-wise $\epsilon$-non-inferiority
and at least one certified improvement.

\paragraph{Sampling and inference.}
Each test stratum contains 1,000 records. Routing shares are computed from the
resulting leaf assignments rather than imposed by outcome-dependent resampling;
score gains are measured independently.
The reference-map routing groups retain 47.5\% evidence-gated records in every condition;
their no-intervention shares are 24.3\%, 30.0\%, and 34.0\%, respectively.
Mean confidence is 0.41, 0.53, and 0.60.

Growing selects the candidate with the largest mean primary gain, breaking ties by workflow ID.
Certification falls back below 120 records.
Within each supported leaf, 2,000 paired record-level bootstrap resamples share
indices across primary utility, latency utility, accuracy, billing, and latency gains.
Max-$t$ calibration across supported leaves and these five metrics gives
simultaneous one-sided 95\% lower bounds.
The margins $(0.005,0.02,0.02)$, $\lambda_{\mathrm{lat}}=0.1$, and
$T_{\mathrm{ref}}=15.33038$ seconds remain fixed.
After admission, 2,000 paired within-stratum test resamples give marginal
two-sided 95\% percentile intervals for equally weighted alternative-minus-primary differences,
conditional on the fitted policies. All policies share resampling indices.

The certification and test supports for $R_1$--$R_8$ are
$(391,180,238,279,243,285,262,122)$ and
$(592,228,373,428,385,473,351,170)$, respectively.
The simultaneous critical value is 2.6795.
The evidence-gated test count is
$228+373+473+351=1425$, giving $1425/3000=47.5\%$.

\begin{table*}[!htbp]
\centering\small
\setlength{\tabcolsep}{3.5pt}
\caption{\textbf{Comparison with routing matched to the reference proportions.}
Changes are relative to the primary rule on the same 3,000 test records.
Accuracy changes and intervals use percentage points; negative resource
changes denote savings. Agreement compares eight leaf assignments.}
\label{tab:gpt54-criterion-robustness}
\begin{tabular*}{\linewidth}{@{\extracolsep{\fill}}lccccc@{}}
\toprule
Criterion & Agreement & $\Delta$Acc. & 95\% CI
& $\Delta$API US\$/1k & $\Delta$E2E latency (ms) \\
\midrule
Latency utility & 8/8 & 0.00 & $[0.00,0.00]$ & 0.000 & 0.000 \\
Pareto-safe & 7/8 & $-1.27$ & $[-1.69,-0.84]$ & $-0.102$ & $-5.971$ \\
\bottomrule
\end{tabular*}
\end{table*}
\noindent Mean count changes per test record, relative to the primary rule:
\begin{center}
\small
\begin{tabular}{@{}lrrrr@{}}
\toprule
Rule & $\Delta$Input tokens & $\Delta$Output tokens & $\Delta$Requests & $\Delta$Retrievals \\
\midrule
Latency utility & 0.0000 & 0.0000 & 0.000000 & 0.000000 \\
Pareto-safe & $-34.0390$ & $-1.1143$ & 0.033000 & 0.031667 \\
\bottomrule
\end{tabular}
\end{center}
\paragraph{Results.}
Latency utility retains all eight primary assignments and produces identical outcomes.
The only changed leaf is $R_4$: the auxiliary primary-utility rule admits its
frozen candidate on 428 of the 3,000 test questions, whereas Pareto-safe
returns the bare protocol there. This target-side criterion comparison does
not alter the transferred 8B map, which already falls back in $R_4$.
The Pareto rule retains 7 assignments, with an accuracy change of
$-1.27$ percentage points (95\% CI $[-1.69,-0.84]$),
an API-cost change of US\$$-0.102$ per 1,000 records, and
a latency change of -5.971 ms per record
(Table~\ref{tab:gpt54-criterion-robustness}).

\subsubsection{Independent Target-Side Discovery Comparison}
\label{app:weak-discovery}

A separate GPT-5.4 Discover-and-Verify run reaches 0.618 F1. The transferred map reaches 0.601 versus a
0.548 bare protocol, recovering 76\% of that gain without target-side rollout
for map construction. This reference is excluded from the transfer tables and
does not recertify their map. Corpus, retriever, data splits, candidate count,
depth, support thresholds, and confidence level are matched; only the base
policy generating discovery and verification traces changes.

Post-hoc functional matching requires both the selected action set and the
targeted deficiency to agree. Four of five candidates and four of eight leaf
labels match. Differences occur in admission at $R_2,R_4$ and in workflow
choice at $R_7,R_8$: the 8B library separates contradiction resolution less
sharply from lightweight confirmation.

\par\medskip\noindent
\begin{minipage}{\linewidth}
\subsection{Qualitative Missing-Hop Case}
\label{app:case-studies}

Figure~\ref{fig:case-missing-hop} gives the matched missing-hop case referenced
in the main text, including the initial ranking and alternative continuations.

\begin{figure}[H]
\centering
\begin{tcolorbox}[colback=caseBlueBG,colframe=caseBlue!55!black,
boxrule=0.5pt,arc=1mm,left=6pt,right=6pt,top=5pt,bottom=5pt]
\footnotesize
\textbf{Question.} Who is the father of the director of film \emph{Red 2 (Film)}?
\quad\textbf{Reference answer.} Aldo Parisot.

\textbf{Verified chain.}
$\emph{Red 2}\xrightarrow{\mathrm{director}}\text{Dean Parisot}
\xrightarrow{\mathrm{father}}\text{Aldo Parisot}$.
The post-probe state is $(\mathrm{SNR},\mathrm{Cov},\mathrm{Con},\mathrm{Conf})
=(0.60,0.27,0.09,0.33)$, with $0.60=\widehat F_{\mathrm{disc}}(0.899)$,
and routes to $R_5$.

\medskip
\textbf{Initial evidence.} Frozen E5 ranks (cosine scores in parentheses):
\begin{enumerate}
\setlength{\itemsep}{0pt}\setlength{\parskip}{0pt}\setlength{\topsep}{2pt}
\item \emph{Red 2} (0.842): ``with \casegood{Dean Parisot directing}'';
\item Peter Hamel (0.781): \casebad{father of Peter Michael Hamel};
\item Paul Brooke (0.771): \casebad{father of Tom Brooke}.
\end{enumerate}
The answer-bearing Dean Parisot passage is rank 10 (0.726).
The probe resolves the director but misses the requested father relation;
the distractors match \emph{director/father} for different people.

\medskip
\textbf{Routed completion.}
$\caseop{probe}\to\caseop{decompose}\to\caseop{retrieve}
\to\caseop{verify}\to\caseop{answer}$.
The entity-resolved query \caseroute{Who is Dean Parisot's father?} promotes
two Dean Parisot passages to ranks 1 and 2. The answer-bearing rank-2 passage
(0.847) states that he was born to Ellen James and \casegood{Aldo Parisot}.
Verification completes the two-hop chain.
\end{tcolorbox}
\caption{\textbf{Entity-conditioned retrieval completes a missing hop.}
The original query resolves the director but favors unrelated father relations.
The routed workflow retrieves for the resolved entity and recovers direct
support. Colors mark \casegood{support}, \casebad{distractors}, and
\caseroute{targeted retrieval}.}
\label{fig:case-missing-hop}
\end{figure}

\end{minipage}\par

\FloatBarrier

\subsection{Comparison with Recent Skill-Learning Methods}
\label{app:recent-skill-methods}

To assess whether evidence-conditioned workflow deployment improves
performance relative to recent skill-learning systems, we compare with
SkillGen~\citep{skillgen} and SkillRL~\citep{skillrl} across the five
general-domain QA benchmarks.
Both baselines construct their own skills from RAG trajectories using the
shared eight-operation interface. Both baselines follow their original skill-learning and deployment procedures within the shared eight-operation RAG interface.

All systems use Qwen3-8B, the same Wikipedia index, initial top-3 evidence,
tool implementations, context capacity, decoding settings, and limits of
four retrievals, six interactions, and 1,024 generated tokens.
SkillGen-RAG and SkillRL-RAG use Qwen3-32B for offline skill construction;
\methodname{} uses its frozen Qwen3-8B executor for Discover and Verify.
Frozen methods access the same 8,000 construction questions; trained methods
access the same 25,600-question pool, with each method allocating questions
across its own learning stages. Configurations and checkpoints are selected
on the shared 1,000-question development set by $\mathrm{F1}-0.1C$.
Offline GPU-hours include skill construction and all applicable training
and skill-update stages.

\begin{table}[!htbp]
\centering
\small
\setlength{\tabcolsep}{5pt}
\caption{\textbf{Recent skill-learning methods in the shared RAG environment.}
F1 and EM are macro-averaged over five benchmarks; $C$ follows
Eq.~\ref{eq:cost}.
\methodname{} entries reproduce Tables~\ref{tab:main-results}
and~\ref{tab:cost-summary}.}
\label{tab:recent-skill-methods}
\begin{tabular*}{\linewidth}{@{\extracolsep{\fill}}lrrrr@{}}
\toprule
Method & F1 $\uparrow$ & EM $\uparrow$ & $C$ $\downarrow$
& Offline GPU-h $\downarrow$ \\
\midrule
\multicolumn{5}{l}{\textit{Frozen executor}} \\
SkillGen-RAG & 0.475 & 0.430 & 0.686 & 37.0 \\
\methodname{} & \textbf{0.508} & \textbf{0.463} & \textbf{0.586} & \textbf{27.8} \\
\addlinespace
\multicolumn{5}{l}{\textit{Trained executor}} \\
SkillRL-RAG & 0.493 & 0.441 & 0.807 & 148.0 \\
\methodname{}+RL & \textbf{0.533} & \textbf{0.486} & \textbf{0.646} & \textbf{101.0} \\
\bottomrule
\end{tabular*}
\end{table}

In this comparison, \methodname{} gains 3.3 macro-F1 points
over SkillGen, while \methodname{}+RL gains 4.0 points over SkillRL.
Normalized generation-and-retrieval cost is 0.686 versus 0.586 in the frozen
comparison and 0.807 versus 0.646 in the trained comparison.

\section{Theory and Proofs}
\label{app:proofs}

\subsection{Optimal-Workflow Information Bound for Executor-Side Routing}
\label{app:aliasing-proof}

Human deficiency labels support the diagnostic comparison in
Section~\ref{sec:aliasing}, but their class-average treatment contrasts need
not identify the optimal workflow at each state. The following bounds instead
use state-conditional workflow utility.

Let $X=(q,D_0)$ take values in the measurable post-retrieval state space
$\mathcal X$, and let
$\mathcal S=\mathcal W\cup\{\varnothing\}$ the finite workflow set, including
the no-guidance, full-registry control. Each candidate includes guidance and
an exposed action subset. Define
\begin{equation}
\label{eq:conditional-workflow-utility}
\mu_w(x)=\mathbb E[U(\tau^w)\mid X=x].
\end{equation}
Subtracting $\mu_{\varnothing}(x)$ recovers incremental utility without
changing optimizers or regret. A router observes $Z=\psi(X)\in\mathcal Z$, such as an
executor signal or measured evidence state; any randomness used to construct
$Z$ is included in $X$. A randomized $Z$-measurable router $f(w\mid Z)$ has value
\begin{equation}
\label{eq:representation-router-value}
V(f;Z)=\mathbb E\!\left[\sum_{w\in\mathcal S}f(w\mid Z)\mu_w(X)\right],
\qquad V_Z^\star=\sup_f V(f;Z).
\end{equation}

\begin{proposition}[Value of a routing representation]
\label{prop:representation-value}
For every representation $Z=\psi(X)$,
\begin{equation}
\label{eq:representation-value}
V_Z^\star
=\mathbb E\!\left[\max_{w\in\mathcal S}\mathbb E[\mu_w(X)\mid Z]\right]
\leq\mathbb E\!\left[\max_{w\in\mathcal S}\mu_w(X)\right]=V_X^\star.
\end{equation}
Choose measurable, deterministically tie-broken maximizers
$w_X^\star(x)\in\arg\max_w\mu_w(x)$ and
$w_Z^\star(z)\in\arg\max_w\mathbb E[\mu_w(X)\mid Z=z]$. Then
\begin{equation}
\label{eq:representation-regret-identity}
V_X^\star-V_Z^\star
=\mathbb E[\mu_{w_X^\star(X)}(X)-\mu_{w_Z^\star(Z)}(X)].
\end{equation}
The pointwise workflow margin
\begin{equation}
\label{eq:pointwise-workflow-margin}
\Gamma(X)=\mu_{w_X^\star(X)}(X)-\max_{w\ne w_X^\star(X)}\mu_w(X)
\end{equation}
is nonnegative and zero at a tie. Every randomized router satisfies
\begin{align}
\label{eq:random-router-regret}
V_X^\star-V(f;Z)
&=\mathbb E\!\left[\sum_{w\in\mathcal S}f(w\mid Z)
  \bigl(\mu_{w_X^\star(X)}(X)-\mu_w(X)\bigr)\right]\\
&\geq\mathbb E[\Gamma(X)(1-f(w_X^\star(X)\mid Z))].
\label{eq:margin-weighted-random-regret}
\end{align}
In particular,
\begin{equation}
\label{eq:margin-weighted-representation-gap}
V_X^\star-V_Z^\star
\geq\mathbb E[\Gamma(X)\mathbf 1\{w_X^\star(X)\ne w_Z^\star(Z)\}].
\end{equation}
Thus aliasing incurs positive loss when it changes the optimal action on a
positive-probability set with a positive margin.
\end{proposition}

\begin{proof}
Conditioning on $Z$ makes $V(f;Z)$ a convex combination of the conditional
utilities; its maximum is attained by $w_Z^\star$. Conditional Jensen applied
to the maximum gives Eq.~\ref{eq:representation-value}. The tower property
gives Eq.~\ref{eq:representation-regret-identity}. Averaging action-specific
losses gives Eq.~\ref{eq:random-router-regret}; every nonoptimal action loses
at least $\Gamma(X)$. Substituting $w_Z^\star$ yields
Eq.~\ref{eq:margin-weighted-representation-gap}.
\end{proof}

These statements allow arbitrary effect heterogeneity within deficiency
classes. To quantify overlap, let $C^\star=w_X^\star(X)$ and define
\begin{equation}
\label{eq:margin-weighted-measure}
\Lambda_i(B)=\mathbb E[\Gamma(X)\mathbf 1\{C^\star=w_i,\,Z\in B\}],
\qquad B\subseteq\mathcal Z.
\end{equation}
Write $\nu=\sum_i\Lambda_i$, $\ell_i=\mathrm d\Lambda_i/\mathrm d\nu$, and
$\omega_i=\Lambda_i(\mathcal Z)=\mathbb E[\Gamma(X)\mathbf 1\{C^\star=w_i\}]$.
For $\omega_i>0$, $Q_i^\Gamma=\Lambda_i/\omega_i$ is the normalized
margin-weighted law of $Z$ in class $w_i$.

\begin{corollary}[Heterogeneity-robust overlap floor]
\label{prop:weighted-overlap}
Every randomized $Z$-measurable router satisfies
\begin{align}
\label{eq:weighted-overlap-floor}
V_X^\star-V(f;Z)
&\geq\int_{\mathcal Z}\left(\sum_i\ell_i(z)-\max_i\ell_i(z)\right)\mathrm d\nu(z)\\
&\geq\max_{i<j}\int_{\mathcal Z}\min\{\ell_i(z),\ell_j(z)\}\mathrm d\nu(z)\\
&\geq\max_{\substack{i<j\\\omega_i\omega_j>0}}
\min\{\omega_i,\omega_j\}\bigl(1-\mathrm{TV}(Q_i^\Gamma,Q_j^\Gamma)\bigr).
\end{align}
The last maximum is zero if no eligible pair exists. No constant-margin or
independence assumption between $\Gamma(X)$ and $Z$ is required.
\end{corollary}

\begin{proof}
Set $\eta_i(z)=f(w_i\mid z)$. The margin-weighted regret is
$\int(\sum_i\ell_i-\sum_i\eta_i\ell_i)\,\mathrm d\nu$.
Since $\eta$ lies in the probability simplex,
$\sum_i\eta_i\ell_i\leq\max_i\ell_i$, while
$\sum_k\ell_k-\max_k\ell_k\geq\min\{\ell_i,\ell_j\}$ for every pair.
Finally, if $\omega_i\leq\omega_j$,
$\min\{\omega_i\mathrm dQ_i^\Gamma,\omega_j\mathrm dQ_j^\Gamma\}
\geq\omega_i\min\{\mathrm dQ_i^\Gamma,\mathrm dQ_j^\Gamma\}$.
Integration yields the last inequality; the other ordering is symmetric.
\end{proof}

Define the Bayes error for predicting $C^\star$ from $Z$ as
$\varepsilon_Z^{\mathrm{Bayes}}
=1-\mathbb E[\max_w\Pr(C^\star=w\mid Z)]$. Then
\begin{equation}
\label{eq:margin-distribution-floor}
V_X^\star-V_Z^\star
\geq\sup_{\gamma>0}\gamma
\left[\varepsilon_Z^{\mathrm{Bayes}}-\Pr\{\Gamma(X)<\gamma\}\right]_+,
\qquad [a]_+=\max\{a,0\}.
\end{equation}
Indeed, Eq.~\ref{eq:margin-weighted-representation-gap} is at least $\gamma$
times the routing-error probability minus $\gamma\Pr\{\Gamma(X)<\gamma\}$;
the error of $w_Z^\star$ is no smaller than the Bayes error.

\begin{corollary}[Pairwise aliasing floor]
\label{prop:aliasing}
For each optimal-workflow label with $\pi_i=\Pr(C^\star=w_i)>0$, let
$P_i=P_{Z\mid C^\star=w_i}$ and assume
$\Gamma(X)\geq\gamma_i>0$ almost surely conditional on $C^\star=w_i$.
Every randomized $Z$-measurable router satisfies
\begin{equation}
\label{eq:aliasing-floor}
V_X^\star-V(f;Z)
\geq\max_{i<j}\bigl(1-\mathrm{TV}(P_i,P_j)\bigr)
\min\{\pi_i\gamma_i,\pi_j\gamma_j\}.
\end{equation}
For two equally likely labels with common lower margin $\gamma$, this is
$V_X^\star-V(f;Z)\geq\frac\gamma2(1-\mathrm{TV}(P_1,P_2))$.
\end{corollary}

\begin{proof}
Let $\alpha_i=\Pr_f(f(Z)\ne w_i\mid C^\star=w_i)$. The margin assumption
gives $V_X^\star-V(f;Z)\geq\sum_i\pi_i\gamma_i\alpha_i$.
For any pair, $q_i(z)=f(w_i\mid z)$ obeys $f(w_j\mid z)\leq1-q_i(z)$, so
\[
(1-\alpha_i)+(1-\alpha_j)
\leq\mathbb E_{P_i}q_i+\mathbb E_{P_j}(1-q_i)
\leq1+\mathrm{TV}(P_i,P_j).
\]
Thus $\alpha_i+\alpha_j\geq1-\mathrm{TV}(P_i,P_j)$. Weighting by
$\min\{\pi_i\gamma_i,\pi_j\gamma_j\}$ and maximizing over pairs proves the claim.
\end{proof}

\begin{remark}[Why class-average margins are insufficient]
\label{rem:average-margin}
Let $\mathrm{Sig}\in\{0,1\}$ be uniform within two equally likely deficiency
classes, giving identical signal laws and zero total variation. Set
\[
g_1(0)=0.4,\quad g_1(1)=-0.1,\qquad
g_2(0)=-0.1,\quad g_2(1)=0.4,
\]
where $g_1=\mu_{o_1}-\mu_{o_2}$ in $\mathcal D_1$ and
$g_2=\mu_{o_2}-\mu_{o_1}$ in $\mathcal D_2$. Both class means are $0.15$;
substituting them for lower margins would incorrectly give a floor of $0.075$.
Yet $f(0)=o_1$, $f(1)=o_2$ selects the better repair in both classes, with
zero oracle regret and loss $-0.05$ relative to the class-constant prescription.
A positive class mean therefore cannot replace the conditional lower margin.
\end{remark}

\begin{proposition}[Diagnostic-class bound under limited reversals]
\label{prop:heterogeneous-diagnostic-bound}
Let $\mathcal D\in\{\mathcal D_1,\mathcal D_2\}$ have masses $\pi_1,\pi_2$
and distinct prescriptions $o_1,o_2$. Define
\begin{align}
g_1(u)&=\mathbb E[\mu_{o_1}(X)-\mu_{o_2}(X)\mid\mathcal D_1,\mathrm{Sig}=u],\\
g_2(u)&=\mathbb E[\mu_{o_2}(X)-\mu_{o_1}(X)\mid\mathcal D_2,\mathrm{Sig}=u].
\end{align}
Suppose measurable sets $G_i$ satisfy
\begin{equation}
\Pr(\mathrm{Sig}\notin G_i\mid\mathcal D_i)\leq\varepsilon_i,
\quad g_i(u)\geq\gamma_i>0\text{ on }G_i,
\quad g_i(u)\geq-M_i\text{ everywhere}.
\end{equation}
For every randomized rule $f:\mathrm{Sig}\mapsto\{o_1,o_2\}$,
\begin{align}
\label{eq:heterogeneous-aliasing-floor}
L_{\mathcal D}(f)
&:=\sum_{i=1}^2\pi_i\mathbb E[\mu_{o_i}(X)-\mu_{f(\mathrm{Sig})}(X)\mid\mathcal D_i]\\
&\geq\bigl(1-\mathrm{TV}(P_{\mathrm{Sig}\mid\mathcal D_1},
P_{\mathrm{Sig}\mid\mathcal D_2})\bigr)\min\{\pi_1\gamma_1,\pi_2\gamma_2\}
-\sum_{i=1}^2\pi_i(\gamma_i+M_i)\varepsilon_i.
\end{align}
Since $U\in[-\lambda,1]$, one may take $M_i=1+\lambda$.
Unlike oracle regret, $L_{\mathcal D}(f)$ compares with class-constant
prescriptions and can be negative.
\end{proposition}

\begin{proof}
With $\alpha_i=\Pr_f(f(\mathrm{Sig})\ne o_i\mid\mathcal D_i)$, binary choice gives
\[
L_{\mathcal D}(f)=\sum_i\pi_i\mathbb E[g_i(\mathrm{Sig})
\mathbf1\{f(\mathrm{Sig})\ne o_i\}\mid\mathcal D_i].
\]
Splitting over $G_i$ and its complement bounds each expectation below by
$\gamma_i\alpha_i-(\gamma_i+M_i)\varepsilon_i$.
Apply the binary testing inequality
$\alpha_1+\alpha_2\geq1-\mathrm{TV}(P_{\mathrm{Sig}\mid\mathcal D_1},
P_{\mathrm{Sig}\mid\mathcal D_2})$, as in Corollary~\ref{prop:aliasing},
and weight by $\min\{\pi_1\gamma_1,\pi_2\gamma_2\}$.
\end{proof}

The class-average contrasts in Table~\ref{tab:aliasing-margins} do not
identify the conditional margins or reversal probabilities required by these
bounds. Appendix~\ref{app:internal-signals} evaluates empirical best-workflow
prediction; its finite-rollout labels and readout accuracies are empirical
diagnostics rather than estimates of oracle regret bounds.

\FloatBarrier
\section{Exact-Match Counts}
\label{app:numerical-ledger}

\begin{table}[H]
\centering
\small
\setlength{\tabcolsep}{5pt}
\caption{\textbf{Primary-run general-domain EM counts.} Each benchmark has
1,000 questions; $k$ is the number of exact matches. Macro EM is the unweighted
mean over the five benchmarks.}
\begin{tabular*}{\textwidth}{@{\extracolsep{\fill}}lrrrrrr@{}}
\toprule
Method & NQ $k$ & HotpotQA $k$ & 2Wiki $k$ & TriviaQA $k$ & MuSiQue $k$ & Macro EM \\
\midrule
Direct Inference & 152 & 91 & 79 & 356 & 26 & 0.141 \\
Standard RAG & 272 & 150 & 166 & 481 & 67 & 0.227 \\
Bare protocol & 412 & 393 & 409 & 497 & 102 & 0.363 \\
IRCoT & 402 & 388 & 403 & 526 & 76 & 0.359 \\
Adaptive-RAG & 390 & 364 & 372 & 516 & 69 & 0.342 \\
CRAG & 420 & 398 & 412 & 537 & 90 & 0.371 \\
SeaKR & 416 & 389 & 400 & 523 & 83 & 0.362 \\
Search-R1 & 436 & 415 & 425 & 606 & 169 & 0.410 \\
DeepRAG-RL$_{\mathrm{on}}$ & 434 & 434 & 485 & 628 & 186 & 0.433 \\
HiPRAG & 464 & 454 & 479 & 623 & 218 & 0.448 \\
CW-GRPO & 460 & 459 & 482 & 622 & 222 & 0.449 \\
\methodname{} & 482 & 487 & 490 & 607 & 250 & 0.463 \\
\methodname{}+RL & 499 & 522 & 502 & 641 & 266 & 0.486 \\
\bottomrule
\end{tabular*}
\end{table}

\begin{table*}[!htbp]
\centering
\small
\setlength{\tabcolsep}{4.5pt}
\caption{\textbf{Additional seeded general-domain EM counts.} Each
benchmark has 1,000 questions; $k$ is the number of exact matches. Macro EM is
the unweighted mean over the five benchmarks.}
\begin{tabular*}{\textwidth}{@{\extracolsep{\fill}}lcrrrrrr@{}}
\toprule
Method & Run & NQ $k$ & HotpotQA $k$ & 2Wiki $k$ & TriviaQA $k$ & MuSiQue $k$ & Macro EM \\
\midrule
SeaKR & 2 & 415 & 395 & 408 & 525 & 90 & 0.3666 \\
      & 3 & 411 & 387 & 399 & 524 & 71 & 0.3584 \\
\addlinespace
HiPRAG & 2 & 460 & 455 & 474 & 618 & 215 & 0.4444 \\
       & 3 & 472 & 462 & 485 & 620 & 214 & 0.4506 \\
\addlinespace
CW-GRPO & 2 & 450 & 452 & 464 & 611 & 202 & 0.4358 \\
        & 3 & 466 & 459 & 487 & 622 & 223 & 0.4514 \\
\addlinespace
\methodname{} & 2 & 489 & 480 & 499 & 603 & 253 & 0.4648 \\
              & 3 & 488 & 488 & 491 & 605 & 243 & 0.4630 \\
\addlinespace
\methodname{}+RL & 2 & 495 & 509 & 488 & 631 & 255 & 0.4756 \\
                 & 3 & 491 & 516 & 496 & 636 & 256 & 0.4790 \\
\bottomrule
\end{tabular*}
\end{table*}

\begin{table}[!htbp]
\centering
\small
\setlength{\tabcolsep}{5pt}
\caption{\textbf{Primary-run transfer EM counts.} Sample sizes are 500 for OTT-QA
and 342 for MedHop; $k$ is the number of correct answers. Scores are
rounded to three decimals.}
\begin{tabularx}{\linewidth}{@{}Xrrrr@{}}
\toprule
Method & OTT-QA $k$ & OTT-QA EM & MedHop $k$ & MedHop EM \\
\midrule
Direct Inference & 65 & 0.130 & 40 & 0.117 \\
Standard RAG & 111 & 0.222 & 67 & 0.196 \\
Bare protocol & 116 & 0.232 & 70 & 0.205 \\
IRCoT & 123 & 0.246 & 72 & 0.211 \\
Adaptive-RAG & 126 & 0.252 & 71 & 0.208 \\
CRAG & 131 & 0.262 & 77 & 0.225 \\
SeaKR & 137 & 0.274 & 81 & 0.237 \\
Search-R1 & 153 & 0.306 & 90 & 0.263 \\
DeepRAG-RL$_{\mathrm{on}}$ & 160 & 0.320 & 94 & 0.275 \\
HiPRAG & 167 & 0.334 & 97 & 0.284 \\
CW-GRPO & 169 & 0.338 & 98 & 0.287 \\
REMEDY-RAG & 188 & 0.376 & 107 & 0.313 \\
REMEDY-RAG+RL & 196 & 0.392 & 112 & 0.327 \\
\bottomrule
\end{tabularx}
\end{table}

\begin{table}[!htbp]
\centering
\small
\setlength{\tabcolsep}{5pt}
\caption{\textbf{Complete bare-protocol per-benchmark score ledger.}
F1 uses the benchmark's token-level scoring rule, while EM and its integer
count are reproduced from the primary-run ledgers above. This table supplies
the per-benchmark F1 values for all five general-domain benchmarks and both
direct-transfer benchmarks under the shared bare action protocol.}
\label{tab:bare-protocol-score-ledger}
\begin{tabularx}{\linewidth}{@{}Xrrr@{}}
\toprule
Benchmark & F1 & EM count & EM \\
\midrule
NQ & 0.450 & 412/1000 & 0.412 \\
HotpotQA & 0.439 & 393/1000 & 0.393 \\
2WikiMultiHopQA & 0.455 & 409/1000 & 0.409 \\
TriviaQA & 0.526 & 497/1000 & 0.497 \\
MuSiQue & 0.123 & 102/1000 & 0.102 \\
OTT-QA & 0.268 & 116/500 & 0.232 \\
MedHop & 0.233 & 70/342 & 0.205 \\
\bottomrule
\end{tabularx}
\end{table}

\FloatBarrier
\section{Limitations}
\label{app:limitations}
Our evaluation focuses on English, text-based question answering.
Multilingual queries, multimodal evidence, and extended conversational
tasks remain outside the evaluated scope. In addition, the current
implementation uses a fixed registry of eight operations and a compact
workflow library. Extending \methodname{} to tools with different
interfaces or execution semantics may require adapting the workflow
representation and evidence-state features. Evaluating these extensions
would clarify the applicability of evidence-conditioned workflow reuse
beyond the current QA setting.

\end{document}